\documentclass[a4paper, 11pt]{article}

\usepackage[dvipsnames]{xcolor}
\usepackage{jheppub}

\usepackage{orcidlink}

\usepackage[skip=.25\baselineskip]{parskip}
\usepackage{indentfirst}
\usepackage{enumitem}
\usepackage[nottoc]{tocbibind}
\usepackage{booktabs}
\usepackage{changepage}
\usepackage[T1]{fontenc}
\usepackage{lmodern}

\usepackage{hyperref}
\hypersetup{
	colorlinks=true,
	urlcolor=BrickRed,
	linkcolor=RoyalBlue,
	citecolor=BrickRed,
	pdftitle={On-shell Reorganization of Scalar EFT Renormalization},
	pdfauthor={Wayne Ariston, Mathieu Giroux, Daniel McLoughlin, Sebastian Mizera, John Staunton},
	pdfdisplaydoctitle=true,
	pdfstartview=FitH
}

\numberwithin{equation}{section}
\def\equationautorefname~#1\null{Eq.~(#1)\null}

\usepackage{enumitem}
\newlist{assumptions}{enumerate}{1}
\makeatletter
\setlist[assumptions]{label=(A\arabic*), ref=A\arabic*, resume,
                      before=\let\item\H@item}
\makeatother

\makeatletter
\renewcommand*{\eqref}[1]{\hyperref[{#1}]{\textup{\tagform@{\ref*{#1}}}}}
\makeatother

\usepackage{amsmath, amssymb, mathtools}
\usepackage{physics}
\usepackage{dsfont}
\usepackage[mathscr]{eucal}

\usepackage{graphicx}
\usepackage{tikz}
\usepackage{pgfplots}

\usetikzlibrary{
    arrows.meta,             % For customizable arrow tips
    decorations.pathmorphing,  % For the zigzag cutoff line
    decorations.pathreplacing, % For the curly braces
    decorations.markings, 
    positioning,             % For easy node placement
    calc,                     % For coordinate calculations
    patterns,
    matrix, 
    angles,                 % For angles
    quotes,                  % Can provide string commands tikz
intersections, shapes.arrows, shapes.misc, angles, fadings, tikzmark
}

\pgfplotsset{compat=newest}

\def \be {\begin{equation}}
\def \ee {\end{equation}}

\def \d {\mathrm{d}}
\def \leq {\leqslant}
\def \geq {\geqslant}

\def \M {\mathcal{M}}
\def \e {\mathrm{e}}

\def \Re {\operatorname{Re}}
\def \Im {\operatorname{Im}}

\DeclareMathOperator*{\sumint}{\mathchoice
  {\ooalign{$\displaystyle\sum$\cr\hidewidth$\displaystyle\int$\hidewidth\cr}}
  {\ooalign{\raisebox{.14\height}{\scalebox{.7}{$\textstyle\sum$}}\cr\hidewidth$\textstyle\int$\hidewidth\cr}}
  {\ooalign{\raisebox{.2\height}{\scalebox{.6}{$\scriptstyle\sum$}}\cr$\scriptstyle\int$\cr}}
  {\ooalign{\raisebox{.2\height}{\scalebox{.6}{$\scriptstyle\sum$}}\cr$\scriptstyle\int$\cr}}}

\newcommand{\Sigt}{\tilde{\Sigma}}
\newcommand{\Gfour}{\mathcal{G}}
\newcommand{\Gtwo}{\sigma}
\newcommand{\KLm}{m}
\newcommand{\inmom}{\mathrm{i}}
\newcommand{\perms}{\text{perms.}}
\newcommand{\Step}{\Theta}
\DeclarePairedDelimiter\floor{\lfloor}{\rfloor}

\ExplSyntaxOn
\NewDocumentCommand \z  {m} { \__z:nnn {-} {}  {#1} }
\NewDocumentCommand \zb {m} { \__z:nnn {}  {-} {#1} }
\cs_new:Npn \__z:nnn #1#2#3
  {
    z \sb { \str_case:nnF {#3}
      {
        {s}{#1#3} {t}{#1#3} {u}{#1#3} {c}{#1#3}
        {q}{#2#3^2} {p}{#2#3^2} {l}{#2#3^2}
        {m}{#1#3^2} {\KLm}{#1#3^2}
      } {#3} }
  }
\ExplSyntaxOff
\newcommand{\DressedPropagator}{[line width = 0.5mm, line cap = round]}

\newcommand{\Cut}{[orange, line width=0.5mm, dash pattern = on 6 pt off 3pt, line cap = round]}

\makeatletter
\newenvironment{sqcases}{
  \matrix@check\sqcases\env@sqcases
}{
  \endarray\right.
}
\def\env@sqcases{
  \let\@ifnextchar\new@ifnextchar
  \left\lbrack
  \def\arraystretch{1.2}
  \array{@{}l@{\quad}l@{}}
}
\makeatother

\title{On-shell Reorganization\\ of Scalar EFT Renormalization}

\author[1]{Nathan Wayne Ariston \orcidlink{0009-0007-6787-2857},}
\author[1,2]{Mathieu Giroux \orcidlink{0000-0002-2672-634X},}
\author[3]{Daniel McLoughlin \orcidlink{0009-0005-3535-2334},}
\author[1]{\\ Sebastian Mizera \orcidlink{0000-0002-8066-5891},}
\author[4]{John Staunton \orcidlink{0009-0004-1661-9577}\,}

\affiliation[1]{
Department of Physics, Columbia University, 538 West 120th Street, New York, NY 10027, USA}
\affiliation[2]{
Institute for Advanced Study, Einstein Drive, Princeton, NJ 08540, USA}
\affiliation[3]{Mani L. Bhaumik Institute for Theoretical Physics, Department of Physics and Astronomy,\\ University of California, Los Angeles, CA 90095, USA}
\affiliation[4]{Center for Particle Cosmology, Department of Physics and Astronomy,\\ University of Pennsylvania, 209 South 33rd St, Philadelphia, PA 19104, USA}

\emailAdd{wayne.ariston@columbia.edu}
\emailAdd{m.giroux@columbia.edu}
\emailAdd{dmcloughlin@physics.ucla.edu}
\emailAdd{sebastian.mizera@columbia.edu}
\emailAdd{jstaunto@sas.upenn.edu}

\abstract{
We continue investigating the interplay between unitarity and renormalization, focusing on scalar effective field theories (EFTs). We demonstrate that the Callan--Symanzik equations can be \emph{derived} from unitarity through at least subleading logarithmic order. This result is achieved with the use of \emph{Unitarity Flow Equations}, which state that derivatives of scattering amplitudes are equal to polynomial functions of these same amplitudes. We put these insights into practice by studying renormalization flow of generic couplings in scalar EFTs, including the non-linear sigma model. We combine these techniques with positivity constraints, giving novel sharp bounds on their Wilson coefficients.
}

\begin{document}

\setcounter{tocdepth}{2}
\maketitle
\setcounter{page}{2}

\newpage

\section{Introduction}
\label{s:Introduction}
\paragraph{Background.} The central tenet of effective field theory (EFT) is that physics at a given energy scale is largely insensitive to the details of physics at much higher energy scales. Instead, that high energy information is reshuffled into a set of EFT parameters fixed by low-energy measurements, such as masses and couplings \cite{Cohen:2019wxr, Burgess:2020tbq}. As a consequence, these low energy parameters depend on the cutoff separating low and high energy physics, a phenomenon called \textit{running}, the details of which are encoded in the renormalization group (RG) flow \cite{Collins:1984xc}.  

The standard derivation of the RG functions is intrinsically off-shell \cite{Srednicki:2007qs, Schwartz:2014sze}. One computes divergent off-shell Green's functions and absorbs the divergences into Lagrangian counterterms, extracting, for example, the $\beta$ function, which governs the running of the coupling, and the field anomalous dimension, $\gamma$. In turn, these RG functions fix the scale dependence, $\mu$, of on-shell amplitudes, and hence their logarithms, in terms of lower-order data. This is encoded in the \textit{Callan--Symanzik} or \textit{renormalization group equations} (RGEs) \cite{Callan:1970yg, Symanzik:1970rt, Symanzik:1971vw}, which in $\lambda \phi^4$ theory is given by
\begin{equation}
    \label{eq:Introduction Callan-Symanzik}
    \left[\mu \partial_\mu + \beta\left(\lambda\right) \partial_\lambda - n \gamma \left(\lambda\right)\right] \mathcal{M}_n\left(\lambda, \mu\right) = 0\,,
\end{equation}
where $\mathcal{M}_n$ is the $n$-particle on-shell scattering amplitude. 

On the other hand, modern approaches to computing scattering amplitudes are explicitly \textit{on-shell}, extracting as much information as possible from fundamental requirements such as unitarity, locality, and causality \cite{Elvang:2015rqa, Kruczenski:2022lot}. A natural question, then, is how RG flow fits into the on-shell program. In recent years, a growing body of work has moved in this direction by exploring the relationship between renormalization and unitarity. In Ref.~\cite{Koschinski:2010mr}, it was demonstrated that unitarity, analyticity, and crossing are sufficient to compute the leading logarithms of the partial wave amplitude, normally done using the one-loop $\beta$ function. Later, Ref.~\cite{Cheung:2015aba} explained the vanishing of certain one-loop anomalous dimensions in the Standard Model, using unitarity and tree-level Ward identities. Relatedly, Ref.~\cite{Caron-Huot:2016cwu} showed how to use the RGEs to compute $\beta$ functions directly from unitarity cuts, using the intuition that the imaginary part of the amplitude can be related to a derivative with respect to $\mu$ \cite{Fadin:1995xg}. This method was then applied to a wide variety of cases, such as the Standard Model EFT \cite{EliasMiro:2020tdv, Baratella:2020lzz, Jiang:2020mhe, Bern:2020ikv}, operator mixing with mass effects \cite{Bresciani:2023jsu}, axion-like particles \cite{Bresciani:2024shu}, and infrared divergences \cite{Baratella:2022nog, Rothstein:2023dgb}.  Refs.~\cite{Chavda:2025aqm, Chavda:2025awr} set up a bootstrap problem for renormalization and computed the leading and subleading logarithms in $\lambda \phi^4$ theory without the need for counterterms. Finally, unitarity and analyticity also constrain the direction of running, as shown by Refs.~\cite{Chala:2023jyx, Chala:2023xjy} in the Standard Model EFT and Ref.~\cite{Liao:2025npz} at one-loop order in the forward limit for a broad class of EFTs.

\paragraph{Motivation.} Incorporating RG flow into the on-shell program is not only of theoretical interest, but is also practically beneficial. Historically, on-shell techniques have revealed the simplicity of the amplitude hidden within the Feynman diagram expansion. Perhaps the most famous example of this is the Parke--Taylor formula for tree-level $n$-gluon scattering amplitudes \cite{Parke:1986gb}. Its derivation from on-shell recursion relations circumvents millions of gauge-redundant Feynman diagrams that ultimately cancel \cite{Britto:2005fq}. In the case of renormalized perturbation theory, Bogoliubov, Parasiuk, Hepp, and Zimmermann showed that the sub-divergences at each loop order are cancelled by counterterms fixed at lower orders, so that only the overall, local divergence of each diagram is new \cite{Bogoliubov:1957gp, Hepp:1966eg, Zimmermann:1969jj}. It is therefore reasonable to expect that an on-shell reorganization of renormalization would help simplify calculations of these logarithms. 

One such reorganization, put forward in Ref.~\cite{Chavda:2025aqm}, is by the number of exchanged particles that go on-shell. In $\lambda \phi^4$ theory, where all odd-multiplicity amplitudes vanish on-shell due to $\mathbb{Z}_2$ symmetry, unitarity of the $S$-matrix, $\hat{S} \hat{S}^\dagger = \mathds{1}$, implies that the scattering amplitude satisfies 
\begin{equation}
\label{eq:Reorganization Renormalization}
2\, \operatorname{Im}\left[ \:\:
\begin{tikzpicture}[scale=0.6, baseline={([yshift=-0.5ex]0,0)}]
\draw\DressedPropagator (-1.25, 1.25) -- (-0.707*0.75, 0.707*0.75);
\draw\DressedPropagator (-1.25, -1.25) -- (-0.707*0.75, -0.707*0.75);
\draw\DressedPropagator (0.707*0.75, 0.707*0.75) -- (1.25, 1.25);
\draw\DressedPropagator (0.707*0.75, -0.707*0.75) -- (1.25, -1.25);
\filldraw[RoyalBlue!10] (0, 0) circle (0.75cm);
\draw[RoyalBlue!75!black, line width=0.3mm] (0, 0) circle (0.75cm);
\node at (0, 0) {$\mathcal{M}_4$};
\end{tikzpicture}
\:\: \right] = \: \:
\begin{tikzpicture}[scale=0.6, baseline={([yshift=-0.5ex]0,0)}]
%%First amplitude
\draw\DressedPropagator (-1.25, 1.25) -- (-0.707*0.75, 0.707*0.75);
\draw\DressedPropagator (-1.25, -1.25) -- (-0.707*0.75, -0.707*0.75);
\draw\DressedPropagator (0.707*0.75 + 3, 0.707*0.75) -- (1.25 + 3, 1.25);
\draw\DressedPropagator (0.707*0.75 + 3, -0.707*0.75) -- (1.25 + 3, -1.25);
\draw\DressedPropagator (0.25, 0) arc(180:-180:1.25cm and 0.65cm);
\filldraw[RoyalBlue!10] (0, 0) circle (0.75cm);
\draw[RoyalBlue!75!black, line width=0.3mm] (0, 0) circle (0.75cm);
\node at (0, 0) {$\mathcal{M}_4$};
\filldraw[RoyalBlue!10] (3, 0) circle (0.75cm);
\draw[RoyalBlue!75!black, line width=0.3mm] (3, 0) circle (0.75cm);
\node at (3, 0) {$\mathcal{M}_4^{\ast}$};
\filldraw[orange!10, opacity=0.4] (1.5, 1.75) rectangle (4.5, -1.75);
\draw[line width=0.5mm, dashed, orange, line cap = round] (1.5, 1.75) -- (1.5, -1.75);
%% Plus sign
\node at (5.25, 0) {$+$};
%% Second amplitude
\draw\DressedPropagator (-1.25 + 7.25, 1.25) -- (-0.707*0.75 + 7.25, 0.707*0.75);
\draw\DressedPropagator (-1.25 + 7.25, -1.25) -- (-0.707*0.75 + 7.25, -0.707*0.75);
\draw\DressedPropagator (0.707*0.75 + 3 + 7.25, 0.707*0.75) -- (1.25 + 3 + 7.25, 1.25);
\draw\DressedPropagator (0.707*0.75 + 3 + 7.25, -0.707*0.75) -- (1.25 + 3 + 7.25, -1.25);
\draw\DressedPropagator (0.25 + 7.25, 0) arc(180:-180:1.25cm and 0.65cm);
\draw\DressedPropagator (7.7, 0) arc(180:-180:1.1cm and 0.25cm);
\filldraw[RoyalBlue!10] (0 + 7.25, 0) circle (0.75cm);
\draw[RoyalBlue!75!black, line width=0.3mm] (0 + 7.25, 0) circle (0.75cm);
\node at (0 + 7.25, 0) {$\mathcal{M}_6$};
\filldraw[RoyalBlue!10] (3 + 7.25, 0) circle (0.75cm);
\draw[RoyalBlue!75!black, line width=0.3mm] (3 + 7.25, 0) circle (0.75cm);
\node at (3 + 7.25, 0) {$\mathcal{M}_6^{\ast}$};
\filldraw[orange!10, opacity=0.4] (1.5 + 7.25, 1.75) rectangle (4.5 + 7.25, -1.75);
\draw[line width=0.5mm, dashed, orange, line cap = round] (1.5 + 7.25, 1.75) -- (1.5 + 7.25, -1.75);
%% Braces
\draw[decorate, decoration={brace, amplitude=5pt, mirror, raise=4ex}]
  (-1.25, -1) -- (4.25, -1) node[midway, yshift=-3em] {$\text{LL} + \text{SLL} + \text{SSLL} + \dots$};
\draw[decorate, decoration={brace, amplitude=5pt, mirror, raise=4ex}]
  (-1.25 + 7.25, -1) -- (4.25 + 7.25, -1) node[midway, yshift=-3em] {$\text{SSLL} + \dots$};
\end{tikzpicture}
\:\: + \cdots \, .
\end{equation}
Solid lines denote fully dressed propagators, blue blobs denote full amplitudes, orange dashed lines denote cuts that put the propagators they cross on shell, and orange shading denotes complex conjugation. Then, LL refers to leading logarithmic order in the large-momentum expansion usually generated by the one-loop $\beta$ function, SLL refers to subleading logarithms usually generated by the two-loop $\beta$ function, etc. As we will explain in \autoref{s:Unitarity Flow Equations}, two-particle cuts contain all the information necessary to fix the LL and SLL order, while the four-particle cuts contribute starting at SSLL order. As a practical benefit, one does not need to go through counterterms and divergences in the unrenormalized amplitude to compute these logarithmic orders in the renormalized amplitude \cite{Chavda:2025awr}.

Traditional RG methods become especially cumbersome in non-renormalizable EFTs, where each new loop order generates divergences that require counterterms at higher order in the power counting. Renormalizing the theory order by order therefore demands an ever-growing basis of local operators, many of which are redundant on-shell \cite{Cohen:2019wxr}. We will therefore explore whether the reorganization in terms of unitarity cuts more easily yields solutions to the RGEs.

Unitarity not only computes the RG flow but has also been shown to help bound the numerical values of EFT coefficients. In Ref.~\cite{Adams:2006sv}, it was shown that causality and unitarity of an EFT's UV completion enforce positivity of certain EFT coefficients. These bounds were then made numerically stringent using dispersion relations in Refs.~\cite{Caron-Huot:2020cmc, Bellazzini:2020cot, Tolley:2020gtv, Arkani-Hamed:2020blm, Sinha:2020win}. Bounds from dispersion relations have since been used for other EFTs, for example with gravity \cite{Alberte:2020jsk, Tokuda:2020mlf, Caron-Huot:2021rmr, Bern:2021ppb, Caron-Huot:2022ugt} and loops \cite{Bellazzini:2021oaj, Beadle:2024hqg, Ye:2024rzr, Chang:2025cxc, Tokareva:2025rta, Peng:2025klv}. However, these loop-level bounds are computed at fixed order, typically one loop, where the logarithms of the EFT amplitude are not resummed. Hence, it is worthwhile to investigate how the bounds behave beyond one loop so as to elucidate the connection between IR and UV unitarity in the EFT.

\paragraph{Summary of Assumptions and Results.} In this paper, we extend the bootstrap program developed in Refs.~\cite{Chavda:2025aqm, Chavda:2025awr} to more general scalar EFTs, with cutoff $M$. The EFT couplings will be defined at a scale $\mu$. For concreteness, we restrict ourselves to the case of a massless scalar field. In addition, we assume:
\begin{assumptions}[label=\textit{\arabic*.},ref=\arabic*,leftmargin=*]
\item\label{Assumption:Z2 Symmetry} \textit{$\mathds{Z}_2$ Symmetry.} The amplitude is invariant under sign flips of one-particle states, $$\ket{p_i} \mapsto -\ket{p_i}\,,$$ which implies that all odd-multiplicity amplitudes vanish.
\item\label{Assumption:Large Scale Separation} \textit{Large Scale Separation.} In the limit where the scales become widely separated, all amplitudes admit an expansion in terms of polynomials, logarithms, and square roots of kinematic quantities --- for arguments based on Feynman integrals see Refs.~\cite{Kawai:1981fs,Kashiwara:1977nf,Chestnov:2023kww}. For Mandelstam variables $s_{ij} \equiv - \left(p_i + p_j\right)^2$, this limit is given by
\begin{equation}
\mu^2 \ll \abs{s_{ij}} \ll M^2\,.
\end{equation}
In other words, we take the hard scattering limit compared to the scale at which the couplings are defined, $\mu$, but work below the cutoff of the EFT, $M$.
\item\label{Assumption:No IR Divergences} \textit{No IR Divergences.} The amplitude is not divergent in the collinear or soft limits. Each loop then contributes at most one UV pole, so the $L$-loop unrenormalized amplitude has poles of order at most $1/\epsilon^L$ (instead of $1/\epsilon^{2L}$) in the dimensional-regularization parameter $\epsilon$.
For the renormalized amplitude, this then implies that the leading logarithm at $L$-loop order has $L$ powers. The subleading logarithms, on the other hand, will have $L-1$ powers at the $L$-loop order and so on.
\item\label{Assumption:Permutation Symmetry} \textit{Permutation Symmetry.} The amplitude is invariant under the relabeling of external particles. This implies that it is invariant under the interchange of its Mandelstam variables, e.g., $s$, $t$, and $u$ for the four-particle amplitude.
\end{assumptions}

With these assumptions, the first main result is the computation of the amplitude at all loops and any order in power counting to LL and SLL order, shown in \autoref{s:Unitarity Flow Equations}. We demonstrate that the unitarity equation, through subleading order, is equivalent to a nonlinear differential equation for the amplitude. As an example, \autoref{eq:Reorganization Renormalization} is equivalent through SLL order to 
\begin{equation}
\label{eq:Introduction UFEs}
\mu\partial_\mu \mathcal{M}_4 = c_1 \frac{\mathcal{M}_4^2}{\mathcal{M}_2^2} + c_2 \frac{\mathcal{M}_6^2}{\mathcal{M}_2^4} + \cdots \,,
\end{equation}
where the ellipsis contains further subleading terms. We refer to these differential equations as the \textit{Unitarity Flow Equations} (UFEs). The phase space integration then determines the coefficients $c_1$ and $c_2$. As an added benefit, as we demonstrate in \autoref{s:Equivalence to Renormalization}, these coefficients are scheme-independent since the UFEs relate physical amplitudes, so no couplings, and hence no scheme, enter. We then demonstrate that these UFEs imply the RGEs in \autoref{eq:Introduction Callan-Symanzik}.

Second, we use these all-loop amplitudes to derive loop-corrected bounds on the EFT couplings. For simplicity, we restrict to a shift-symmetric theory in \autoref{s:Implications of UV Unitarity} and use the linear program developed in Ref.~\cite{Caron-Huot:2021rmr}, which importantly avoids singularities in the forward limit, to bound EFT couplings in the four-particle amplitude. We find that the inclusion of loops means the numerical bounds no longer depend solely on ratios of couplings. As a consequence, the resulting exclusion region becomes non-convex. We further argue that at LL order, the bounds will be invariant under the running in $\mu$, while at further SLL order the bounds will change due to the presence of the wave function anomalous dimension, $\gamma$. Relatedly, Ref.~\cite{Ye:2025zhs} found in scalar QED at one loop that the tree-level positivity bounds are robust under running. 

The final main result is an extension of the constraints on logarithms to theories involving more than one scalar, in particular the non-linear sigma model (NLSM). The all-order result for leading logarithms in the partial wave basis was given in Ref.~\cite{Koschinski:2010mr}. Here, we extend this to SL order in the $s$ and $t$ basis in \autoref{s:NLSM}. Several technical details are then relegated to the appendices, with a discussion of our results and outlook on future work contained in \autoref{s:Discussion}.

\paragraph{Comparison to Previous Literature.} Our results complement previous on-shell approaches to renormalization in three ways. First, while Ref.~\cite{Koschinski:2010mr} computes the amplitude to LL order, our organization by the number of particles cut allows us to extend their results to SLL order. Second, in contrast with Ref.~\cite{Caron-Huot:2016cwu}, which derives RG functions from the RGEs, we derive the RGEs directly from unitarity. This further represents an improvement on Refs.~\cite{Chavda:2025aqm, Chavda:2025awr} which solely match the results for log coefficients, imposing unitarity on the RGEs separately. Third, while others have imposed positivity constraints on RG functions based on unitarity and analyticity, as in Ref.~\cite{Liao:2025npz}, we also compute the numerical values of the RG functions directly from the UFEs. We then check overlapping results where they exist.

The interplay of the running of the EFT couplings with the numerical bounds imposed by UV unitarity was encountered already in the study of one-loop effects, such as in Ref.~\cite{Peng:2025klv}. There, the authors show that a linear combination of sum rules tames the divergent forward limit. Here, we instead adopt the linear program of Ref.~\cite{Caron-Huot:2021rmr}, which allows us to include higher loop effects, although we restrict ourselves to the leading log accuracy. We moreover notice, just as in Ref.~\cite{Ye:2024rzr}, that the couplings of lower dimension operators continue to contribute to the bounds of higher dimension operators. We build on this observation by extending the computation to arbitrary order in power counting. 

\paragraph{Notations and Conventions.} We will work in four spacetime dimensions in the mostly plus signature, $\left(-, +, +, +\right)$. The $S$-matrix operator is decomposed as 
\begin{equation}
\label{eq:S=1+iT}
\hat{S} \equiv \mathds{1} + i \,\hat{T}\,,
\end{equation}
and the $n$-particle scattering amplitude is related to the connected components of the transfer matrix $\hat{T}$ as
\begin{equation}
\label{eq:Scattering Amplitude Def}
\mathcal{M}_n \left(2\pi\right)^4 \delta^{(4)}\left(p_1 + \dots + p_{n_{\text{in}}} - p_{n_{\text{in} + 1}} - \dots - p_n\right) = \mel{p_{n_{\text{in} + 1}} \dots p_n}{\hat{T}_{\text{conn}}}{p_1 \dots p_{n_{\text{in}}}},
\end{equation}
where $n_{\text{in}}$ is the number of ingoing particles. Since the majority of our computations involve $2\rightarrow 2$ scattering, it is helpful to define the Mandelstam variables
\begin{equation}
\label{eq:Mandelstam Def}
s \equiv -\left(p_1 + p_2\right)^2, \quad t \equiv -\left(p_2 - p_3\right)^2, \quad u \equiv -\left(p_2 - p_4\right)^2. 
\end{equation}
Since we work with massless theories, they obey the on-shell condition $s + t + u = 0$. 

\section{Unitarity Flow Equations for a Marginal Theory}
\label{s:Unitarity Flow Equations}
In this section and the next, we calculate the two- and four-particle amplitudes of the most general massless scalar EFT to all loop and power-counting order, using the bootstrap program outlined in \autoref{s:Introduction}. To accomplish this, we use the unitarity of the $S$-matrix, $S S^\dagger = \mathds{1}$. This implies for the scattering amplitude that
\label{eq:Unitarity Duo}
\begin{equation}
    \label{eq:Unitarity}
    \Im \M_{\text{in}\to\text{out}} = \frac{1}{2} \sum_X \int \M_{\text{in}\to X} \M_{\text{out}\to X}^* \dd{\Phi_X}\,,
\end{equation}
where the sum is over all kinematically allowed on-shell states, $X$, and $\dd{\Phi}_X$ is the corresponding phase space measure. Pictorially, we write this as
\begin{equation}
   \label{eq:Unitarity Diagram}
   \operatorname{Im}\left[
   \vcenter{\hbox{
      \begin{tikzpicture}[scale=0.7, line width=0.3mm]
         \draw\DressedPropagator (-1.25,1.25) -- (135:0.75)   (45:0.75) -- (1.25,1.25);
         \draw\DressedPropagator (-1.25,-1.25) -- (225:0.75)   (-45:0.75) -- (1.25,-1.25);
         \foreach \a in {155,180,205,-25,0,25} \fill (\a:1.1) circle (0.04);
         \filldraw[fill=RoyalBlue!10, draw=RoyalBlue!75!black] (0,0) circle (0.75) node {$\mathcal{M}$};
      \end{tikzpicture}\hspace{-0.45em}
   }}
   \:\: \right] = \frac{1}{2} \sumint_X \,
   \vcenter{\hbox{
      \begin{tikzpicture}[scale=0.7, line width=0.3mm]
         \draw\DressedPropagator (-1.25,1.25) -- (135:0.70)   (3,0) ++(45:0.75) -- (4.25,1.25);
         \draw\DressedPropagator (-1.25,-1.25) -- (225:0.70)   (3,0) ++(-45:0.75) -- (4.25,-1.25);
         \foreach \a in {155,180,205} \fill (\a:1.1) circle (0.04);
         \foreach \a in {-25,0,25} \fill (3,0) ++(\a:1.1) circle (0.04);
         \fill[fill=gray!40] (1.5,0) ellipse (1.25 and 0.65) node {$X$};
         \draw\DressedPropagator (1.5,0) ellipse (1.25 and 0.65);
         \filldraw[fill=RoyalBlue!10, draw=RoyalBlue!75!black] (0,0) circle (0.7) node {$\mathcal{M}$};
         \filldraw[fill=RoyalBlue!10, draw=RoyalBlue!75!black] (3,0) circle (0.75) node {$\mathcal{M}^{\ast}$};
         \fill[orange!10, opacity=0.4] (1.5,-1.75) rectangle (4.5,1.75);
         \draw\Cut (1.5,1.75) -- (1.5,-1.75);
      \end{tikzpicture} 
   }} .
\end{equation}
The bold lines indicate that the propagators and external lines are fully dressed.

Now, for a generic massless scalar EFT, the tree-level four-particle amplitude can be written as
\begin{equation}
    \label{eq:EFT Tree-level M4}
    \M_4^{\text{tree}} = \sum_{n=0}^{\infty}\sum_{2p+3q=n} (-\lambda_{p,q})\frac{(s^2+t^2+u^2)^p (s^3+t^3+u^3)^q}{M^{2n}}\,,
\end{equation}
where $\lambda_{p, q}$ are the couplings of the theory. This results from the fact that any permutation-symmetric polynomial in $s$, $t$, and $u$, subject to the on-shell condition $s + t+ u = 0$, can be written uniquely as a polynomial in $s^2 + t^2 + u^2$ and $s^3 + t^3 + u^3$ \cite{Green:2008uj}. Likewise, the two-particle amplitude is related to the inverse propagator, 
\begin{equation}
\label{eq: M2 Inverse}
\frac{-i}{\M_2} \equiv \frac{-i}{q^2 - \Sigma(q^2)}\, ,
\end{equation}
where $\Sigma$ is the self-energy. At tree-level, we will take this to be the free propagator, hence 
\begin{equation}
\label{eq:EFT Tree-level M2}
\Sigma^{\text{tree}} = 0\,,
\end{equation}
or, equivalently, $\mathcal{M}_2^{\text{tree}} = q^2$.

In this section, we derive the loop order corrections to \autoref{eq:EFT Tree-level M4} and \autoref{eq:EFT Tree-level M2} at LL and SLL order using unitarity, resulting in differential equations called the UFEs. The tree-level amplitudes will then serve as boundary conditions for these equations. We first demonstrate this for the marginal theory, $n=0$. In \autoref{s:UFEs Irrelevant}, we extend it to the first case of operator mixing at $n=2$ and subsequently to the general massless scalar EFT.

For simplicity, we begin with a theory with only a marginal coupling $\lambda_{0, 0} = \lambda$. The final results in this section match those in Refs.~\cite{Chavda:2025aqm, Chavda:2025awr}; however, the derivation presented here is streamlined and resolves questions related to the role of propagator corrections. 

\subsection{Amplitude Parameterizations}
We begin by parameterizing the self-energy, $\Sigma$. Recall that \autoref{Assumption:Large Scale Separation} of large scale separation, $\mu^2 \ll \abs{q^2}$, guarantees a power series expansion of the self-energy in terms of logarithms of $\mu^2/q^2$. Additionally, \autoref{Assumption:No IR Divergences} of no IR divergences bounds the power of the leading logarithm at each loop order. Therefore, the most general self-energy can be written as 
\begin{equation}
    \label{eq:Marginal M2 Ansatz Coefficients}
    \Sigma(q^2) = -q^2\sum_{L=0}^{\infty}\sum_{k=0}^{L} n_{L,L-k}\left(\frac{-\lambda}{16\pi^2}\right)^L\log^{L-k}\left(\frac{\mu^2}{q^2}\right)\,,
\end{equation}
where $n_{L, L - k}$ is a coefficient that remains to be fixed. Note that $n_{0, 0} = 0$ to match with \autoref{eq:EFT Tree-level M2} at tree-level. Furthermore, $k$ refers to S$^k$LL order. In other words, $n_{L, L}$ is LL order and $n_{L, L - 1}$ is SLL order.

A helpful rewriting of this expansion is accomplished by defining the generating function
   \begin{equation}
        \Gtwo_k(\z{q}) \equiv \sum_{L=k}^{\infty} n_{L,L-k} \z{q}^{L-k} \qquad \text{where} \qquad \z{q} \equiv \frac{-\lambda}{16\pi^2}\log\left(\frac{\mu^2}{q^2}\right)\,.
        \label{eq:Marginal M2 z Def}
    \end{equation}
As such, the self-energy from \autoref{eq: M2 Inverse} becomes 
\begin{equation}
    \label{eq:Marginal M2 Ansatz Generating Functions}
    \Sigma(q^2) = -q^2\left(\Gtwo_0(\z{q}) + \left(\frac{-\lambda}{16\pi^2}\right)\Gtwo_1(\z{q}) \right) + \order*{\lambda^2}\,.
\end{equation}
As we can see, $\Gtwo_k(\z{q})$ contains all the information at S$^k$LL order. Here, we implement the $\mu^2 \ll \abs{q^2}$ limit while keeping $\z{q}$ fixed, meaning large-scale separations correspond to small $\lambda$. Therefore, in the above expansion and for the rest of this section, powers of $\lambda$ keep track of logarithmic order. 

We similarly parameterize the four-particle amplitude. Using the same assumptions as in \autoref{s:Introduction} gives
\begin{equation}
    \label{eq:Marginal M4 Proto-ansatz}
    \hspace{-0.3cm}
    \M_4(s,t) = -\lambda\sum_{\substack{0\leq J \leq L \\  0\leq L\leq \infty}}
    m_{L,\{j_1,j_2,j_3\}}\left(\frac{-\lambda}{16\pi^2}\right)^L \log^{j_1}\left(\frac{\mu^2}{-s}\right)\log^{j_2}\left(\frac{\mu^2}{-t}\right)\log^{j_3}\left(\frac{\mu^2}{-u}\right)\,,
\end{equation}
where $J \equiv j_1+j_2+j_3$,  $m_{L,\{j_1,j_2,j_3\}}$ are unknown coefficients that are symmetric in the $j$ indices by permutation symmetry (\autoref{Assumption:Permutation Symmetry}), and the $-\lambda$ prefactor is to match with the tree-level $\M_4^{\text{tree}} = -\lambda$. As before (see \autoref{eq:Marginal M2 Ansatz Coefficients}), terms with $J = L$ are LL, those with $J = L-1$ are SLL, and so on.

The form of \autoref{eq:Marginal M4 Proto-ansatz} can be further simplified by using the \textit{Steinmann-like constraints}. These imply that the only non-zero coefficients are 
\begin{equation}
    \label{eq:Marginal mLL and mSL Def}
    m_{L,L-k} \equiv m_{L,\{L-k,0,0\}} = m_{L,\{0,L-k,0\}} = m_{L,\{0,0,L-k\}}\,,
\end{equation}
for $k=0,1$. When $L = k$, we have an extra factor, e.g., $m_{1, 0} = \tfrac{1}{3} m_{1, \{0, 0, 0\}}$. A demonstration of this, as well as the fact that the coefficients are real, up to SLL order is done using unitarity in \autoref{a:Steinmann-like Constraints}. This reduces the parameterization in \autoref{eq:Marginal M4 Proto-ansatz} to
\begin{equation}
    \label{eq:Marginal M4 Ansatz Coefficients}
    \M_4(s,t) = \begin{multlined}[t]
        -\lambda\sum_{L=0}^{\infty}m_{L,L}\left(\frac{-\lambda}{16\pi^2}\right)^L\left(\log^L\left(\frac{\mu^2}{-s}\right) + \perms \right) \\
        -\lambda\sum_{L=1}^{\infty}m_{L,L-1}\left(\frac{-\lambda}{16\pi^2}\right)^L\left(\log^{L-1}\left(\frac{\mu^2}{-s}\right) + \perms \right) + \cdots\,,
    \end{multlined}
\end{equation}
where the ellipsis contains further subleading terms and ``$\perms$'' contain the $t$ and $u$ logarithms. 

The $\M_4$ in \autoref{eq:Marginal M4 Ansatz Coefficients}, similar to $\Sigma$ in \autoref{eq:Marginal M2 Ansatz Generating Functions}, can be rewritten as a sum over channels
\begin{equation}
    \label{eq:Marginal M4 Ansatz Generating Functions}
    \M_4(s,t) = -\lambda \sum_{c\in\{s,t,u\}}\left[\Gfour_0(\z{c}) + \left(\frac{-\lambda}{16\pi^2}\right)\Gfour_1(\z{c})\right] + \order*{\lambda^3} \,,
\end{equation}
with the generating functions
\begin{equation}
        \label{eq:Marginal M4 Generating Functions Def}
        \Gfour_k(\z{c}) \equiv \sum_{L=k}^{\infty} m_{L,L-k} \z{c}^{L-k}\,,
\end{equation}
for $k=0,1$ with $\z{c}$ as in \autoref{eq:Marginal M2 z Def} with $-c$ in place of $q^2$, and $c\in\{s,t,u\}$.

In order to use unitarity to compute $\Gtwo_k$ and $\Gfour_k$, we must carefully take cuts of fully dressed propagators.
Recall the K\"{a}ll\'{e}n-Lehmann representation of the fully dressed propagator,
\begin{equation}
    \label{eq:Kallen-Lehmann Representation}
    \begin{gathered}
      \vspace{-0.77cm}
      \begin{tikzpicture}
         \draw\DressedPropagator (-0.75, 0) -- (0.75, 0);
         \draw[-stealth] (-0.3,-0.2) -- node[anchor=north] {$q$} (0.3,-0.2);
      \end{tikzpicture}
   \end{gathered} \:\: = \: \int_{0}^{\infty}\frac{-i}{q^2 + \KLm^2 - i\varepsilon} \rho(\KLm^2) \dd{\KLm^2}\,,
\end{equation}
and using the usual Cutkovsky prescription under the integral, we find 
\begin{equation}
\label{eq:Cutkosky Kallen-Lehmann}
\vcenter{\hbox{
        \begin{tikzpicture}
        \draw\DressedPropagator (-0.75, 0) -- (0.75, 0);
        \draw[-stealth] (-0.3,-0.2) -- node[anchor=north, xshift=-0.15cm] {$q$} (0.3,-0.2);
        \filldraw[orange!10, opacity=0.4] (0, -0.5) rectangle (0.8, 0.5);
        \draw[dashed, line width=0.5mm, orange, line cap = round] (0, 0.5) -- (0, -0.5);
    \end{tikzpicture}
   }} = \int_{0}^{\infty} \dd{\KLm^2} \rho(m^2) \left[2\pi \delta(q^2 + \KLm^2) \Step(q^0)\right]. 
\end{equation}
Therefore, outside of an overall integral against the spectral density, the usual Cutkovsky rules apply. Recall that the spectral density is related to the self-energy via \cite{Schwartz:2014sze}
\begin{equation}
    \label{eq:Spectral Density}
    \rho(-q^2) = \frac{1}{\pi}\Im\left(\frac{1}{q^2 - \Sigma(q^2) - i\varepsilon}\right)\,.
\end{equation}
We can therefore use unitarity on $\Sigma$ to determine $\rho$, as we elaborate below. 

\subsection{Leading Logarithms}
\label{sss:Marginal Leading Logs}

\paragraph{Two-particle amplitude.} We start with the LL contribution to the self-energy, $\Gtwo_0$. We can expand $\z{q}$ as
\begin{equation}
\label{eq:Marginal M2 z-bar Expansion}
\z{q} = \zb{q} + \frac{-\lambda}{16\pi^2}i\pi
\,.
\end{equation}
where $\zb{q}$ is as in \autoref{eq:Marginal M2 z Def} but with $-q^2$ in place of $q^2$. Expanding the self-energy in \autoref{eq:Marginal M2 Ansatz Generating Functions} around $\zb{q}$, which is real, we find
\begin{subequations}
    \label{eq:Marginal M2 LL z-bar Expansion Duo}
    \begin{align}
        \Sigma(q^2) & = -q^2 \Gtwo_0(\zb{q}) + \order{\lambda}\,, \label{eq:Marginal M2 LL z-bar Expansion} \\
        \Im\Sigma(q^2) & = -q^2\left(\frac{-\lambda}{16\pi^2}\right)\pi \Gtwo_0^\prime(\zb{q}) + \order*{\lambda^2}\,. \label{eq:Marginal M2 LL z-bar Expansion Im}
    \end{align}
\end{subequations}
Since $\Sigma$ is one-particle irreducible by construction, the minimal diagram respecting $\mathds{Z}_2$ symmetry consists of two $\mathcal{M}_4$ amplitudes with three exchanged particles, 
\begin{equation}
   \label{eq:Marginal M2 Unitarity}
   \Im\left[ 
   \vcenter{\hbox{
      \begin{tikzpicture}
         \draw\DressedPropagator (-1.25, 0) -- (-0.5, 0);
         \filldraw[RoyalBlue!10] circle (0.5cm);
         \draw[line width=0.3mm, RoyalBlue] circle (0.5cm);
         \draw\DressedPropagator (0.5, 0) -- (1.25, 0);
         \node at (0, 0) {$\begin{gathered} \Sigma\end{gathered}$};
      \end{tikzpicture}
   }}
   \right] = \frac{1}{2} 
   \vcenter{\hbox{
      \begin{tikzpicture}[scale=0.7]
         %%First amplitude
         \draw\DressedPropagator (-1.75, 0) -- (-0.75, 0);
         \draw\DressedPropagator (3.75, 0) -- (4.75, 0);
         \draw\DressedPropagator (0.25, 0) arc(180:-180:1.25cm and 0.65cm);
         \draw\DressedPropagator (0.75, 0) -- (2.25, 0);
         \filldraw[RoyalBlue!10] (0, 0) circle (0.75cm);
         \draw[RoyalBlue!75!black, line width=0.3mm] (0, 0) circle (0.75cm);
         \node at (0, 0) {\small $\begin{gathered} \M_4\end{gathered}$};
         \filldraw[RoyalBlue!10] (3, 0) circle (0.75cm);
         \draw[RoyalBlue!75!black, line width=0.3mm] (3, 0) circle (0.75cm);
         \node at (3, 0) {\small $\begin{gathered} \M_4\end{gathered}$};
         \filldraw[orange!10, opacity=0.4] (1.5, 1.5) rectangle (4.75, -1.5);
         \draw\Cut (1.5, 1.5) -- (1.5, -1.5);
      \end{tikzpicture}
    }} \: + \: \: \cdots\,.
\end{equation}
Notice, however, the right-hand side of the unitarity equation can only start contributing at SLL order. For example, the tree-level contribution is of order $\lambda^2$, which then leaves no contribution to match to the first term in \autoref{eq:Marginal M2 LL z-bar Expansion Im}. Hence, 
\begin{equation}
    \label{eq:Marginal M2 H0 ODE}
    \Gtwo_0^\prime(\zb{q}) = 0\,.
\end{equation}
Using the boundary condition that the self-energy vanishes at tree-level, we find $\Gtwo_0 = 0$.

An important consequence of this is that the K\"{a}ll\'{e}n--Lehmann spectral density $\rho$ is a $\delta$-distribution at LL order. Beyond this, the spectral density \autoref{eq:Spectral Density} can be expanded as
\begin{equation}
    \label{eq:Spectral Density Expansion}
    \rho(-q^2) = \delta(q^2) + \frac{\lambda}{16\pi^2} \left(\delta(q^2)\Re \Gtwo_1(\z{q}) + \frac{1}{\pi}\mathcal{P}\left(\frac{1}{q^2}\right)\Im \Gtwo_1(\z{q})\right) + \order*{\lambda^2}\,,
\end{equation}
where $\mathcal{P}$ denotes the Cauchy principal value. The subleading term is only recorded here for later use.

\paragraph{Four-particle amplitude.} 
Now we compute $\Gfour_0$ from \autoref{eq:Marginal M4 Ansatz Generating Functions}. As with the $\z{q}$ expansion in \autoref{eq:Marginal M2 z-bar Expansion}, the large scale separation assumption, $\mu^2\ll s\sim\abs{t}\sim\abs{u}$ for $\M_4$, motivates the expansion of the $\z{s}$, $\z{t}$, and $\z{u}$ as,
\begin{equation}
        \z{s} = \zb{s} + \frac{-\lambda}{16\pi^2}i\pi\,, \quad \z{c} = \zb{s} + \frac{-\lambda}{16\pi^2}\log\frac{s}{-c}
        \,,
        \label{eq:Marginal M4 z-bar Expansions} 
\end{equation}
where $c\in\{t,u\}$. Hence, we can expand the generating functions of the four-particle amplitude in \autoref{eq:Marginal M4 Ansatz Generating Functions} around $\zb{s}$ and find
\begin{subequations}
    \label{eq:Marginal M4 LL z-bar Expansion Duo}
    \begin{align}
        \M_4(s,t) & = -3\lambda\Gfour_0(\zb{s}) + \order*{\lambda^2}\,, \label{eq:Marginal M4 LL z-bar Expansion} \\
        \Im \M_4(s,t) & = -\lambda\left(\frac{-\lambda}{16\pi^2}\right)\pi\Gfour_0^\prime(\zb{s}) + \order*{\lambda^3}\,. \label{eq:Marginal M4 LL z-bar Expansion Im}
    \end{align}
\end{subequations}
The leading contribution to the unitarity equation arises from two-particle cuts, 
\begin{equation}
\label{eq:Marginal M4 Unitarity}
      \Im\left[ \:\:
      \vcenter{\hbox{
         \begin{tikzpicture}[scale=0.7]
            % External legs
            \draw\DressedPropagator (-1.25, 1.25) -- (135:0.75)   (45:0.75) -- (1.25, 1.25);
            \draw\DressedPropagator (-1.25, -1.25) -- (225:0.75)   (-45:0.75) -- (1.25, -1.25);
            % Amplitude
            \filldraw[RoyalBlue!10] (0, 0) circle (0.75cm);
            \draw[RoyalBlue!75!black, line width=0.3mm] (0, 0) circle (0.75cm);
            \node at (0, 0) {$\M_4$};
         \end{tikzpicture}
      }}
      \:\: \right] \: = \: \frac{1}{2} \:
      \vcenter{\hbox{
         \begin{tikzpicture}[scale=0.7]
            % External legs
            \draw\DressedPropagator (-1.25, 1.25) -- (135:0.75)   (3, 0) ++(45:0.75) -- (4.25, 1.25);
            \draw\DressedPropagator (-1.25, -1.25) -- (225:0.75)   (3, 0) ++(-45:0.75) -- (4.25, -1.25);
            % Two-particle exchange
            \draw\DressedPropagator (1.5, 0) ellipse (1.25 and 0.65);
            % Left amplitude
            \filldraw[RoyalBlue!10] (0, 0) circle (0.75cm);
            \draw[RoyalBlue!75!black, line width=0.3mm] (0, 0) circle (0.75cm);
            \node at (0, 0) {$\M_{4}$};
            % Right amplitude
            \filldraw[RoyalBlue!10] (3, 0) circle (0.75cm);
            \draw[RoyalBlue!75!black, line width=0.3mm] (3, 0) circle (0.75cm);
            \node at (3, 0) {$\M_{4}^{\ast}$};
            % Unitarity cut
            \filldraw[orange!10, opacity=0.4] (1.5, 1.75) rectangle (4.5, -1.75);
            \draw\Cut (1.5, 1.75) -- (1.5, -1.75);
         \end{tikzpicture}
      }}
      \: + \:\: \cdots .
\end{equation}
The ellipsis contains higher-particle cuts, which start contributing at further subleading logarithmic order as in \autoref{eq:Marginal M2 Unitarity}.

Representing the cut according to \autoref{eq:Cutkosky Kallen-Lehmann}, we find that the right-hand side is given by
\begin{equation}
\hspace{-0.3cm}
   \label{eq:Marginal M4 Cut LL 1}
   \vcenter{\hbox{
      \begin{tikzpicture}[scale=0.3]
         % External legs
         \draw\DressedPropagator (-1.25, 1.25) -- (135:0.75)   (3, 0) ++(45:0.75) -- (4.25, 1.25);
         \draw\DressedPropagator (-1.25, -1.25) -- (225:0.75)   (3, 0) ++(-45:0.75) -- (4.25, -1.25);
         % Two-particle exchange
         \draw\DressedPropagator (1.5, 0) ellipse (1.25 and 0.65);
         % Left amplitude
         \filldraw[RoyalBlue!10] (0, 0) circle (0.75);
         \draw[RoyalBlue!75!black, line width=0.3mm] (0, 0) circle (0.75);
         % Right amplitude
         \filldraw[RoyalBlue!10] (3, 0) circle (0.75);
         \draw[RoyalBlue!75!black, line width=0.3mm] (3, 0) circle (0.75);
         % Unitarity cut
         \filldraw[orange!10, opacity=0.4] (1.5, 1.75) rectangle (4.5, -1.75);
         \draw\Cut (1.5, 1.75) -- (1.5, -1.75);
      \end{tikzpicture}
   }} \: = \int \dd{\KLm_1^2} \rho(\KLm_1^2) \dd{\KLm_2^2} \rho(\KLm_2^2) \int \dd{\Phi_2} \M_4\left(s, t_L\right) \M_4\left(s, t_R\right)^\ast, 
\end{equation}
where $\dd{\Phi_n}$ is the standard $n$-particle Lorentz-invariant phase space measure, which generically depends on the external masses $\KLm_{i=1,2,\ldots,n}^2$. The (sub)amplitudes depend on the momentum of exchanged particles through $t_L$ and $t_R$. The amplitudes in the integral can similarly be expanded around $\zb{s}$ using \autoref{eq:Marginal M4 z-bar Expansions}. Keeping only the LL terms, the spectral density expansion \autoref{eq:Spectral Density Expansion} entails the calculation of the massless phase space volume $\Phi_2=1/16\pi$, a special case of \autoref{eq:2cutval}, thus yielding
\begin{equation}
   \label{eq:Marginal M4 Cut LL 2}
   \vcenter{\hbox{
      \begin{tikzpicture}[scale=0.3]
         % External legs
         \draw\DressedPropagator (-1.25, 1.25) -- (135:0.75)   (3, 0) ++(45:0.75) -- (4.25, 1.25);
         \draw\DressedPropagator (-1.25, -1.25) -- (225:0.75)   (3, 0) ++(-45:0.75) -- (4.25, -1.25);
         % Two-particle exchange
         \draw\DressedPropagator (1.5, 0) ellipse (1.25 and 0.65);
         % Left amplitude
         \filldraw[RoyalBlue!10] (0, 0) circle (0.75);
         \draw[RoyalBlue!75!black, line width=0.3mm] (0, 0) circle (0.75);
         % Right amplitude
         \filldraw[RoyalBlue!10] (3, 0) circle (0.75);
         \draw[RoyalBlue!75!black, line width=0.3mm] (3, 0) circle (0.75);
         % Unitarity cut
         \filldraw[orange!10, opacity=0.4] (1.5, 1.75) rectangle (4.5, -1.75);
         \draw\Cut (1.5, 1.75) -- (1.5, -1.75);
      \end{tikzpicture}
   }} \: = \frac{9\lambda^2}{16\pi}\left(\Gfour_0(\zb{s})\right)^2+ \order*{\lambda^3}\,.
\end{equation}
Note that the phase space integral is taken over all kinematics. In order for this to be valid according to our approximation, we must cutoff the integrals in the regime where, for example, $-t_L \ll \mu^2$. Nevertheless, the final answer is equivalent to the integral over the full volume of the massless two-particle phase space in our approximation --- see \autoref{sa:Int UFEs}.

Altogether, the unitarity equation \autoref{eq:Marginal M4 Unitarity} implies for the generating function that
\begin{equation}
   \label{eq:Marginal M4 G0 ODE}
   \Gfour_0'(\zb{s}) = \frac{9}{2}\Gfour_0(\zb{s})^2\,.
\end{equation}
In the limit as $\left\{\zb{s}, \zb{t}, \zb{u}\right\} \rightarrow 0$, the boundary condition at LL order is $\mathcal{M}_4 = -\lambda$ for (the off-shell analytic continuation of) the full amplitude. Hence, $\Gfour_0\left(0\right) = 1/3$, by \autoref{eq:Marginal M4 LL z-bar Expansion}. As a result, the solution is 
\begin{equation}
\label{eq:Marginal M4 G0 Solution}
\Gfour_0\left(\zb{s}\right) = \frac{1}{3}\frac{1}{1 - 3\zb{s}/2}\,.
\end{equation}
The generating function can be re-expressed in terms of the amplitude. For simplicity, we decompose the amplitude in terms of its three channels,
\begin{equation}
\M_4 = \M_4^s + \M_4^t + \M_4^u\,,
\end{equation}
and isolate the $s$-channel piece, 
\begin{equation}
    \label{eq:Marginal M4^s Ansatz Generating Functions}
    \M_4^s \equiv -\lambda \Gfour_0(\z{s}) + \order*{\lambda^2}\,.
\end{equation}
Therefore, the $s$-sector four-particle amplitude UFE at LL order is 
\begin{equation}
    \label{eq:Marginal M4 UFE LL}
    \mu\partial_{\mu}\M_4^s = \frac{9}{16\pi^2}(\M_4^s)^2 + \order{\text{SLL}}\, .
\end{equation}
The solution for the full amplitude is therefore
\begin{equation}
    \label{eq:Marginal M4 LL Resummed}
    \M_4(s,t) = -\frac{\lambda}{3}\left(\frac{1}{1 + \frac{3\lambda}{32\pi^2}\log\frac{\mu^2}{-s}} + \frac{1}{1 + \frac{3\lambda}{32\pi^2}\log\frac{\mu^2}{-t}} + \frac{1}{1 + \frac{3\lambda}{32\pi^2}\log\frac{\mu^2}{-u}}\right) + \cdots ,
\end{equation}
which is also the solution to the RGEs using the one-loop $\beta$ function.

\subsection{Subleading Logarithms}
\label{sss:Marginal Subleading Logs}

\paragraph{SLL two-particle amplitude.} As before, we expand $\Gtwo_1$ of the self-energy \autoref{eq:Marginal M2 Ansatz Generating Functions} around $\zb{q}$ to obtain
\begin{subequations}
    \label{eq:Marginal M2 SL z-bar Expansion Duo}
    \begin{align}
        \Sigma(q^2) & = -q^2\left(\frac{-\lambda}{16\pi^2}\right)\Gtwo_1(\zb{q}) + \order*{\lambda^2}\,,\label{eq:Marginal M2 SL z-bar Expansion} \\
        \Im \Sigma(q^2) & = - q^2\left(\frac{-\lambda}{16\pi^2}\right)^2\pi\Gtwo_1'(\zb{q}) + \order*{\lambda^3} \,,\label{eq:Marginal M2 SL z-bar Expansion Im}
    \end{align}
\end{subequations}
since $\Gtwo_0 = 0$ as found previously.

The cut prescription \autoref{eq:Cutkosky Kallen-Lehmann} applied to the three-particle cut in \autoref{eq:Marginal M2 Unitarity} yields
\begin{equation}
    \label{eq:Marginal M2 Cut SL 1}
    \vcenter{\hbox{
      \begin{tikzpicture}[scale=0.3]
         %%First amplitude
         \draw\DressedPropagator (-1.75, 0) -- (-0.75, 0);
         \draw\DressedPropagator (3.75, 0) -- (4.75, 0);
         \draw\DressedPropagator (0.25, 0) arc(180:-180:1.25cm and 0.65cm);
         \draw\DressedPropagator (0.75, 0) -- (2.25, 0);
         \filldraw[RoyalBlue!10] (0, 0) circle (0.75cm);
         \draw[RoyalBlue!75!black, line width=0.3mm] (0, 0) circle (0.75cm);
         \filldraw[RoyalBlue!10] (3, 0) circle (0.75cm);
         \draw[RoyalBlue!75!black, line width=0.3mm] (3, 0) circle (0.75cm);
         \filldraw[orange!10, opacity=0.4] (1.5, 1.5) rectangle (4.75, -1.5);
         \draw[line width=0.5mm, dashed, orange, line cap = round] (1.5, 1.5) -- (1.5, -1.5);
      \end{tikzpicture}
    }} \: = \begin{multlined}[t]
        \int \dd{\KLm^2_1} \rho(\KLm^2_1)\dd{\KLm^2_2} \rho(\KLm^2_2)\dd{\KLm^2_3} \rho(\KLm^2_3) \int \dd{\Phi_3} \M_4(s_{\inmom},t_{\inmom}) \M_4^*(s_{\inmom},t_{\inmom}) \,,
    \end{multlined}
\end{equation}
where the subscripts ``$\inmom$'' are a reminder that the $s_{\inmom}$ and $t_{\inmom}$ depend on the internal momenta and are integrated over. Expanding $\M_4$ around $\zb{q}$ gives \autoref{eq:Marginal M4 LL z-bar Expansion} with $\zb{q}$ in place of $\zb{s}$. Keeping only up to $\sim\lambda^2$, only the LL of $\rho$ contributes, thus \autoref{eq:Marginal M2 Cut SL 1} becomes
\begin{equation}
    \label{eq:Marginal M2 Cut SL 2}
    \vcenter{\hbox{
      \begin{tikzpicture}[scale=0.3]
         %%First amplitude
         \draw\DressedPropagator (-1.75, 0) -- (-0.75, 0);
         \draw\DressedPropagator (3.75, 0) -- (4.75, 0);
         \draw\DressedPropagator (0.25, 0) arc(180:-180:1.25cm and 0.65cm);
         \draw\DressedPropagator (0.75, 0) -- (2.25, 0);
         \filldraw[RoyalBlue!10] (0, 0) circle (0.75cm);
         \draw[RoyalBlue!75!black, line width=0.3mm] (0, 0) circle (0.75cm);
         \filldraw[RoyalBlue!10] (3, 0) circle (0.75cm);
         \draw[RoyalBlue!75!black, line width=0.3mm] (3, 0) circle (0.75cm);
         \filldraw[orange!10, opacity=0.4] (1.5, 1.5) rectangle (4.75, -1.5);
         \draw[line width=0.5mm, dashed, orange, line cap = round] (1.5, 1.5) -- (1.5, -1.5);
      \end{tikzpicture}
    }} \: = -q^2\frac{3\pi\lambda^2}{2(16\pi^2)^2}\Gfour_0(\zb{q})^2 + \order*{\lambda^3}\,,
\end{equation}
where we used the massless phase space volume $\Phi_3 = -\pi q^2/(6(16\pi^2)^2)$, a special case of \autoref{eq:3cutval}. With $\Im\Sigma$ of \autoref{eq:Marginal M2 SL z-bar Expansion Im} and the cut in \autoref{eq:Marginal M2 Cut SL 2}, unitarity \autoref{eq:Marginal M2 Unitarity} becomes
\begin{equation}
    \label{eq:Marginal M2 H1 ODE}
    \Gtwo_1'(\zb{q}) = \frac{3}{4}\Gfour_0(\zb{q})^2\,.
\end{equation}
The initial condition $\Gtwo_1(0) = n_{1,0}$ carries the renormalization scheme--dependent information which we leave undetermined. Using the known $\Gfour_0$ in \autoref{eq:Marginal M4 G0 Solution}, we find
\begin{equation}
   \label{eq:Marginal M2 H1 Solution}
   \Gtwo_1(\zb{q}) = \frac{1}{18}\left(\frac{1}{1 - \frac{3}{2}\zb{q}} - 1\right) + n_{1,0}\,.
\end{equation}
Once again taking the $s$-channel $\M_4^s$, we turn the differential equation \autoref{eq:Marginal M2 H1 ODE} into
\begin{equation}
    \label{eq:Marginal M2 UFE SL}
    \mu\partial_{\mu}\Sigt = \frac{3}{2\left(16\pi^2\right)^2}\left(\M_4^s\right)^2 + \order{\mathrm{S}^2 \mathrm{LL}}\, ,
\end{equation}
where $\Sigt\equiv-\Sigma/q^2$.
This is the SLL order UFE for the dimensionless self-energy.

\paragraph{SLL four-particle amplitude.}
Expanding $\Gfour_1$ around $\zb{s}$, as was previously done for $\Gfour_0$, and substituting the results to the $\M_4$ ansatz \autoref{eq:Marginal M4 Ansatz Generating Functions} yields
\begin{adjustwidth}{-0.32cm}{0cm}
\begin{subequations}
    \label{eq:Marginal M4 SL z-bar Expansion Duo}
    \begin{align}
        \M_4(s,t)
        & = -3\lambda\Gfour_0(\zb{s}) {+} \frac{\lambda^2}{16\pi^2}\left[\left(i\pi {+} \log\frac{s}{-t} {+} \log\frac{s}{-u}\right)\Gfour_0'(\zb{s}) {+} 3\Gfour_1(\zb{s})\right] \!+ \order*{\lambda^3}\,, \label{eq:Marginal M4 SL z-bar Expansion} \\
        \Im \M_4(s,t) & = \frac{\lambda^2}{16\pi^2}\pi\Gfour_0'(\zb{s}) - \lambda\left(\frac{\lambda}{16\pi^2}\right)^2 \pi \Gfour_1'(\zb{s}) + \order*{\lambda^4}\,. 
        \label{eq:Marginal M4 SL z-bar Expansion Im}
    \end{align}
\end{subequations}
\end{adjustwidth}
The two-particle cut is as in \autoref{eq:Marginal M4 Cut LL 1}. However, this time we focus on terms with $\sim\lambda^3$, yielding
\begin{equation}
    \left.\vcenter{\hbox{
        \begin{tikzpicture}[scale=0.3]
        % External legs
        \draw\DressedPropagator (-1.25, 1.25) -- (135:0.75)   (3, 0) ++(45:0.75) -- (4.25, 1.25);
        \draw\DressedPropagator (-1.25, -1.25) -- (225:0.75)   (3, 0) ++(-45:0.75) -- (4.25, -1.25);
        % Two-particle exchange
        \draw\DressedPropagator (1.5, 0) ellipse (1.25 and 0.65);
        % Left amplitude
        \filldraw[RoyalBlue!10] (0, 0) circle (0.75);
        \draw[RoyalBlue!75!black, line width=0.3mm] (0, 0) circle (0.75);
        % Right amplitude
        \filldraw[RoyalBlue!10] (3, 0) circle (0.75);
        \draw[RoyalBlue!75!black, line width=0.3mm] (3, 0) circle (0.75);
        % Unitarity cut
        \filldraw[orange!10, opacity=0.4] (1.5, 1.75) rectangle (4.5, -1.75);
        \draw\Cut (1.5, 1.75) -- (1.5, -1.75);
        \end{tikzpicture}
        }}\right\vert_{\lambda^3} \: =
        \frac{-\lambda^3}{16\pi^2}\left(6\Gfour_0(\zb{s})\left(2\Gfour_0'(\zb{s})\mathcal{I}^{(2,1)} + 3\Gfour_1(\zb{s})\mathcal{I}^{(2,0)}\right) + 9\Gfour_0(\zb{s})^2 \mathcal{J}\right)
        \,.
        \label{eq:Marginal M4 Cut SL 2}
    \end{equation}
where the phase space integrals $\mathcal{I}^{(2,r)} \equiv \mathcal{I}^{(2,r)}_{\{0\},\{0\}}$ are given in \autoref{eq:2cutval}. The term $\mathcal{J}$ comprises the contributions from SLL order of $\rho$ in \autoref{eq:Spectral Density Expansion} and is evaluated in \autoref{eq:Marginal M4 Cut SL 2 I3 Simplified App}. With \autoref{eq:Marginal M4 SL z-bar Expansion Im} for $\Im\M_4$ and the results of cut integrals, the unitarity equation becomes
\begin{equation}
    \label{eq:Marginal M4 G1 ODE}
    \Gfour_1'(\zb{s}) = 9\Gfour_0(\zb{s})\Gfour_1(\zb{s}) + 6\Gfour_0(\zb{s})\Gfour_0'(\zb{s}) - 9\Gfour_0(\zb{s})^2\left(\Gtwo_1(\zb{s}) - \Gtwo_1(0)\right)\,.
\end{equation}
Given $\Gfour_0$ and $\Gtwo_1$ from \autoref{eq:Marginal M4 G0 Solution} and \autoref{eq:Marginal M2 H1 Solution} respectively, the solution of \autoref{eq:Marginal M4 G1 ODE} for $\Gfour_1$ is
\begin{equation}
   \label{eq:Marginal M4 G1 Solution}
   \Gfour_1(\zb{s}) = \left(\frac{1}{27} + m_{1,0}\right)\mathrm{w}^2 + \frac{17}{27}\mathrm{w}^2\log\mathrm{w} - \frac{\mathrm{w}}{27}\,, \quad \mathrm{w} \equiv \frac{1}{1 - \frac{3}{2}\zb{s}}\,,
\end{equation}
with the boundary condition left undetermined, $\Gfour_1(0) = m_{1,0}$.

Finally, taking the $s$-channel of $\M_4$, as in \autoref{eq:Marginal M4^s Ansatz Generating Functions}, but keeping up to $\sim\lambda^2$ yields the SLL order four-particle amplitude UFE
\begin{equation}
    \label{eq:Marginal M4 UFE SL}
    \mu\partial_{\mu}\M_4^s = \frac{9}{16\pi^2}(\M_4^s)^2 + \frac{6}{16\pi^2}\M_4^s\mu\partial_{\mu}\M_4^s - \frac{18}{16\pi^2}\M_4^s\Sigt\M_4^s + \cdots\,,
\end{equation}
after also using the dimensionless self-energy $\tilde{\Sigma}$ and its own UFE, \autoref{eq:Marginal M2 UFE SL}.

\section{Unitarity Flow Equations with Irrelevant Operators}
\label{s:UFEs Irrelevant}
We now extend the marginal analysis of \autoref{s:Unitarity Flow Equations} to include irrelevant operators. We first treat the simplest case that exhibits operator mixing, $n=2$, in \autoref{ss:Operator Mixing}, and then summarize the results for the general massless scalar EFT in \autoref{ss:General Scalar EFT}.

\subsection{Operator Mixing}
\label{ss:Operator Mixing}

We begin with the first EFT correction, which occurs at power-counting order $n = 2$. In terms of the tree-level $\M_4^{\text{tree}}$ in \autoref{eq:EFT Tree-level M4}, the only new coupling is $\lambda_{1,0}$. As our starting point, we split the two- and four-particle amplitudes as
\begin{equation}
    \label{eq:Mixing Amplitude Split}
   \Sigma = \Sigma^{(0)} + \Sigma^{(2)} + \order{M^{-6}} \qquad \text{and} \qquad  \M_4 = \M_4^{(0)} + \M_4^{(2)} + \order{M^{-6}}\,,
\end{equation}
where $\M_4^{(0)}$ and $\Sigma^{(0)}$ are the marginal results of \autoref{s:Unitarity Flow Equations} while $\M_4^{(2)}$ and $\Sigma^{(2)}$ are proportional to $\lambda_{1,0}/M^4$.

The same assumptions that lead to the marginal self-energy ansatz \autoref{eq:Marginal M2 Ansatz Generating Functions} give
\begin{equation}
    \label{eq:Mixing M2 Ansatz Generating Functions}
    \Sigma^{(2)}(q^2) = -q^2\frac{\lambda_{1,0}}{\lambda}\frac{q^4}{M^4}\left(\Gtwo_0^{(2)}(\z{q}) + \frac{-\lambda}{16\pi^2}\Gtwo_1^{(2)}(\z{q})\right) + \order{\lambda_{1,0}\lambda}\,,
\end{equation}
with
\begin{equation}
    \label{eq:Mixing M2 Generating Functions Def}
    \Gtwo_k^{(2)}(\z{q}) = \sum_{L=k}^{\infty} n_{L,L-k}^{(2)} \z{q}^{L-k}\,.
\end{equation}
Since the right-hand side of the unitarity equation does not supply terms of the same order as $\sigma_0$, then, as before, we find
\begin{equation}
\label{eq:LL 2p vanishes}
\sigma_0^{\left(2\right)}(\z{q}) = 0\,.
\end{equation}
For the four-particle amplitude, the Steinmann-like relations (see, e.g., \autoref{eq:Marginal mLL and mSL Def} and \autoref{a:Steinmann-like Constraints}) still hold. Taking the term with the $s$-channel logarithms, permutation symmetry requires that the polynomial is symmetric under $t\leftrightarrow u$. With $s+t+u=0$, any such polynomial is thus a combination of $s^2$ and $tu$. Hence, the most general amplitude at this order takes the form
\begin{equation}
\hspace{-0.2cm}
    \label{eq:Mixing M4 Ansatz Generating Functions}
    \M_4^{(2)}(s,t) = \begin{multlined}[t]
        {-}\lambda_{1,0}\sum_{\substack{0\leq b\leq 1\\ c\in\{s,t,u\}}}\left[\frac{c^{2-2b} \bar{c}^{\, b}}{M^4}\left[\Gfour_0^{(2,b)}(\z{c}) + \frac{-\lambda}{16\pi^2}\Gfour_1^{(2,b)}(\z{c})\right]\right] + \order*{\lambda_{1,0}\lambda^2}\,,
    \end{multlined}
\end{equation}
with $\bar{c}$ being the product of non-$c$ Mandelstam variables; e.g., if $c = s$, then $\bar{c} = tu$. The generating functions for each channel $c$ given by
\begin{equation}
    \label{eq:Mixing M4 Generating Functions Def}
    \Gfour_k^{(2,b)}(\z{c}) \equiv \sum_{L=k}^{\infty}m_{L,L-k}^{(2,b)} \z{c}^{L-k}\,,
\end{equation}
for $k=0,1$. Here, the superscript $(2,b)$ labels the order in power counting and the structure $s^{2-2b}(tu)^b$. In this subsection, generating functions without an explicit superscript denote the marginal ones of \autoref{s:Unitarity Flow Equations}.

\subsubsection{Leading Logarithms}

Since the LL order of the two-particle amplitude vanishes by \autoref{eq:LL 2p vanishes}, we focus on the four-particle amplitude, generated by $\Gfour_0^{(2,b)}$.
Expanding \autoref{eq:Mixing M4 Ansatz Generating Functions} around $\zb{s}$ using \autoref{eq:Marginal M4 z-bar Expansions}, we find
\begin{subequations}
    \label{eq:Mixing M4 LL z-bar Expansion Duo}
    \begin{align}
        \M_4^{(2)}\left(s, t\right) &= -\frac{\lambda_{1,0}}{M^4}(s^2+t^2+u^2)\left[\Gfour_0^{(2,0)}(\zb{s}) - \tfrac12\Gfour_0^{(2,1)}(\zb{s})\right]+\mathcal{O}(\lambda_{1,0}\lambda)\,, 
        \label{eq:Mixing M4 LL z-bar Expansion} \\
        \Im \M_4^{(2)}(s,t) & = -\frac{\lambda_{1,0}}{M^4}\left(\frac{-\lambda}{16\pi^2}\right)\pi\left[s^2\,\Gfour_0^{(2,0)\prime}(\zb{s}) + tu\,\Gfour_0^{(2,1)\prime}(\zb{s})\right] + \order*{\lambda_{1,0} \lambda^2}\,. 
        \label{eq:Mixing M4 LL z-bar Expansion Im}
    \end{align}
\end{subequations}
Note that the on-shell condition $s+t+u=0$ was used to simplify.

The leading contribution to the right-hand side of the unitary equation again comes from the two-particle cut in \autoref{eq:Marginal M4 Unitarity}. At order $M^{-4}$, it contains one marginal subamplitude and one proportional to $\lambda_{1,0}$,
\begin{equation}
   \label{eq:Mixing M4 Cut LL 1}
   \left.
   \vcenter{\hbox{
      \begin{tikzpicture}[scale=0.3]
         % External legs
         \draw\DressedPropagator (-1.25, 1.25) -- (135:0.75)   (3, 0) ++(45:0.75) -- (4.25, 1.25);
         \draw\DressedPropagator (-1.25, -1.25) -- (225:0.75)   (3, 0) ++(-45:0.75) -- (4.25, -1.25);
         % Two-particle exchange
         \draw\DressedPropagator (1.5, 0) ellipse (1.25 and 0.65);
         % Left amplitude
         \filldraw[RoyalBlue!10] (0, 0) circle (0.75);
         \draw[RoyalBlue!75!black, line width=0.3mm] (0, 0) circle (0.75);
         % Right amplitude
         \filldraw[RoyalBlue!10] (3, 0) circle (0.75);
         \draw[RoyalBlue!75!black, line width=0.3mm] (3, 0) circle (0.75);
         % Unitarity cut
         \filldraw[orange!10, opacity=0.4] (1.5, 1.75) rectangle (4.5, -1.75);
         \draw\Cut (1.5, 1.75) -- (1.5, -1.75);
      \end{tikzpicture}
   }} \: \right|_{M^{-4}} = 2\int \M_4^{(0)}(s,t_L)\, \M_4^{(2)}(s,t_R)^{\ast} \dd{\Phi_2} + \order*{\lambda^2\lambda_{1,0}}\,,
\end{equation}
where the factor of $2$ accounts for the two sides of the cut on which $\M_4^{(2)}$ can sit, and $\dd{\Phi_2}$ is the two-particle phase space measure, massless as a consequence of $\Gtwo_0^{(2)}=0$ and the LL order of $\rho$ in \autoref{eq:Spectral Density Expansion}. Inserting the $\M_4$ and $\M_4^{(2)}$ of \autoref{eq:Marginal M4 LL z-bar Expansion} and \autoref{eq:Mixing M4 LL z-bar Expansion}, and using the integral in \autoref{eq:2cutval} yields
\begin{equation}
    \label{eq:Mixing M4 Cut LL 2}
    \left.
    \vcenter{\hbox{
      \begin{tikzpicture}[scale=0.3]
         % External legs
         \draw\DressedPropagator (-1.25, 1.25) -- (135:0.75)   (3, 0) ++(45:0.75) -- (4.25, 1.25);
         \draw\DressedPropagator (-1.25, -1.25) -- (225:0.75)   (3, 0) ++(-45:0.75) -- (4.25, -1.25);
         % Two-particle exchange
         \draw\DressedPropagator (1.5, 0) ellipse (1.25 and 0.65);
         % Left amplitude
         \filldraw[RoyalBlue!10] (0, 0) circle (0.75);
         \draw[RoyalBlue!75!black, line width=0.3mm] (0, 0) circle (0.75);
         % Right amplitude
         \filldraw[RoyalBlue!10] (3, 0) circle (0.75);
         \draw[RoyalBlue!75!black, line width=0.3mm] (3, 0) circle (0.75);
         % Unitarity cut
         \filldraw[orange!10, opacity=0.4] (1.5, 1.75) rectangle (4.5, -1.75);
         \draw\Cut (1.5, 1.75) -- (1.5, -1.75);
      \end{tikzpicture}
    }} \: \right|_{M^{-4}} = \frac{5\lambda\lambda_{1,0}}{16\pi}\frac{s^2}{M^4}\,\Gfour_0(\zb{s})\left(2\Gfour_0^{(2,0)}(\zb{s}) - \Gfour_0^{(2,1)}(\zb{s})\right) + \order{\lambda_{1,0}\lambda^2}\,,
\end{equation}
Altogether, matching the coefficients of $s^2$ and $tu$ in the unitarity equation gives
\begin{equation}
    \label{eq:Mixing M4 G0 ODE Duo}
        \Gfour_0^{(2,0)\prime}(\zb{s})  = \frac{5}{2}\,\Gfour_0(\zb{s})\left(2\Gfour_0^{(2,0)}(\zb{s}) - \Gfour_0^{(2,1)}(\zb{s})\right) 
        \qquad \text{and} \qquad
        \Gfour_0^{(2,1)\prime}(\zb{s}) = 0\,.
\end{equation}
Note that these equations are linear in $\Gfour_0^{(2,b)}$, unlike \autoref{eq:Marginal M4 G0 ODE}.

The boundary conditions are obtained by matching \autoref{eq:Mixing M4 LL z-bar Expansion} at $\zb{s}=0$ to the $n=2$ term of \autoref{eq:EFT Tree-level M4}, giving the constraint
\begin{equation}
    \label{eq:Mixing M4 Tree-level Matching}
    s^2+t^2+u^2 = (s^2+t^2+u^2)\,\Gfour_0^{(2,0)}(0) + (tu+us+st)\,\Gfour_0^{(2,1)}(0)\,.
\end{equation}
Now, since $s+t+u=0$ implies $tu+us+st= -\frac{1}{2}(s^2+t^2+u^2)$, \autoref{eq:Mixing M4 Tree-level Matching} only fixes $2\Gfour_0^{(2,0)}(0) -\Gfour_0^{(2,1)}(0)=2$, which is not an issue considering that it is the only combination the amplitude in \autoref{eq:Mixing M4 LL z-bar Expansion} the ODE \autoref{eq:Mixing M4 G0 ODE Duo} depend on. For concreteness, we choose
\begin{equation}
    \label{eq:Mixing M4 G0 Boundary Conditions}
    \Gfour_0^{(2,0)}(0) = 1\,, \qquad \Gfour_0^{(2,1)}(0) = 0\,.
\end{equation}
With the known marginal $\Gfour_0(\zb{s})$ in \autoref{eq:Marginal M4 G0 Solution}, we find
\begin{equation}
    \label{eq:Mixing M4 G0 Solution}
    \Gfour_0^{(2,0)}(\zb{s}) = \frac{1}{\left(1 - 3\zb{s}/2\right)^{10/9}}\,, \quad \text{and} \quad \Gfour_0^{(2,1)}(\zb{s}) = 0\,.
\end{equation}
The resummed four-particle amplitude at $n=2$ is then
\begin{equation}
    \label{eq:Mixing M4 LL Resummed}
    \M_4^{(2)}(s,t,u) = -\lambda_{1,0}\sum_{c\in\{s,t,u\}}\frac{c^2/M^4}{\left(1 + \frac{3\lambda}{32\pi^2}\log\frac{\mu^2}{-c}\right)^{10/9}} + \mathcal{O}\left(\text{SLL}\right)\,.
\end{equation}
By taking the $s$-channel sector of $\M_4^{(2)}$ like in the marginal case, the differential equation \autoref{eq:Mixing M4 G0 ODE Duo} can be turned into
\begin{equation}
\label{eq:Mixing M4 UFE LL}
\mu\partial_{\mu}\M_4^{(2),s} = \frac{10}{16\pi^2}\,\M_4^s\,\M_4^{(2),s} + \mathcal{O}\left(\text{SLL}\right)\,,
\end{equation}
which is the $\M_4^{(2),s}$ UFE at LL order.

\subsubsection{Subleading Logarithms}

\paragraph{Two-particle amplitude.}
Expanding \autoref{eq:Mixing M2 Ansatz Generating Functions} around $\zb{q}$ yields
\begin{equation}
    \label{eq:Mixing M2 SL z-bar Expansion Im}
    \Im \Sigma^{(2)}(q^2) = -q^2 \frac{\lambda_{1,0}}{\lambda} \frac{q^4}{M^4}\left(\frac{-\lambda}{16\pi^2}\right)^2\pi \Gtwo_1^{(2)\prime}(\zb{q}) + \order{\lambda_{1,0}\lambda^2}\,.
\end{equation}
As before, the cut contains $\M_4^{(0)}$ on one side and $\M_4^{(2)}$ on the other. Using the resulting massless three-particle phase space integrals in \autoref{eq:3cutval}, we find
\begin{equation}
    \label{eq:Mixing M2 H1 ODE}
    \Gtwo_1^{(2)\prime}(\zb{q}) = \frac{1}{8}\Gfour_0(\zb{q})\left(2\Gfour_0^{(2,0)}(\zb{q}) + \Gfour_0^{(2,1)}(\zb{q})\right)\,.
\end{equation}
The choice for the $\Gfour_0^{(2,0)}$ boundary conditions in \autoref{eq:Mixing M4 Tree-level Matching} would affect the solutions to $\Gtwo_1^{2}$. Using the choice \autoref{eq:Mixing M4 G0 Boundary Conditions}, the solution is
\begin{equation}
    \label{eq:Mixing M2 H1 Solution}
    \Gtwo_1^{(2)}(\zb{q}) = \frac{1}{20}\left[\frac{1}{\left(1 - \frac{3}{2}\zb{q}\right)^{10/9}}-1\right] + n_{1,0}^{(2)}\,,
\end{equation}
with $n_{1,0}^{(2)}$ a scheme-dependent constant.
In the $\M_4$ calculation below, it turns out that $\Gtwo_1^{(2)}$ does not enter at SLL order.

\paragraph{Four-particle amplitude.}
Now we compute $\Gfour_1^{(2,b)}$.
Expanding \autoref{eq:Mixing M4 Ansatz Generating Functions} around $\zb{s}$ to one more order and using $\Gfour_0^{(2,1)} = 0$, we find
\begin{subequations}
    \label{eq:Mixing M4 SL z-bar Expansion Duo}
    \begin{align}
        \M_4^{(2)}(s,t) & = \begin{multlined}[t]
            -\frac{\lambda_{1,0}}{M^4}\,(s^2+t^2+u^2)\left[\Gfour_0^{(2,0)}(\zb{s}) - \tfrac{1}{2}\,\Gfour_0^{(2,1)}(\zb{s})\right] \\
            + \frac{\lambda_{1,0}\lambda}{16\pi^2M^4}\bigg[\left(i\pi s^2 + t^2\log\frac{s}{-t} + u^2\log\frac{s}{-u}\right)\Gfour_0^{(2,0)\prime}(\zb{s}) \\
            + (s^2+t^2+u^2)\left(\Gfour_1^{(2,0)}(\zb{s}) - \tfrac{1}{2}\,\Gfour_1^{(2,1)}(\zb{s})\right)\bigg] + \order*{\lambda_{1,0}\lambda^2}\,,
        \end{multlined} \label{eq:Mixing M4 SL z-bar Expansion} \\
        \Im \M_4^{(2)} \,\Big|_{\lambda^2\lambda_{1,0}} & = -\frac{\lambda_{1,0}}{M^4}\left(\frac{-\lambda}{16\pi^2}\right)^2\pi\left[s^2\,\Gfour_1^{(2,0)\prime}(\zb{s}) + tu\,\Gfour_1^{(2,1)\prime}(\zb{s})\right] + \order*{\lambda_{1,0}\lambda^3}\,, \label{eq:Mixing M4 SL z-bar Expansion Im}
    \end{align}
\end{subequations}
where \autoref{eq:Mixing M4 SL z-bar Expansion Im} is the left-hand side of the unitarity equation at order $\lambda_{1,0}\lambda^2$.

On the right-hand side, the four-particle cut, which contains two six-particle amplitudes, starts at order $\lambda_{1,0}\lambda^3$ with a single $\lambda_{1,0}$ vertex.
We are left with the two-particle cut in \autoref{eq:Mixing M4 Cut LL 1}, with both subamplitudes and the spectral densities expanded to one more order in $\lambda$ as in \autoref{eq:Marginal M4 Cut SL 2}. There are three contributions, summarized below:
\begin{enumerate}[label=\textit{\arabic*.}]
\item \textit{Subleading generating functions.} We now include $\Gfour_1$ in the two-particle cut over the four-particle amplitude, which starts contributing at SLL order. These generating functions will be evaluated at $\zb{s}$. 
\item \textit{Subleading expansion of $\Gfour_0$.} Under the integral, we took $\Gfour_0$ and evaluated it at $\zb{s}$. At SLL order, we will need to include the first correction, which will involve $\Gfour_0'$ and two-particle phase space integrals with additional logarithms, such as $\log\left(s/t_L\right)$. The first two are the analog of $\mathcal{I}^{(2,r)}$ in \autoref{eq:Marginal M4 Cut SL 2}. 
\item \textit{Propagator corrections.} This is the analog of $\mathcal{J}$ in \autoref{eq:Marginal M4 Cut SL 2}. The subleading term of the spectral density in \autoref{eq:Spectral Density Expansion} with the marginal self-energy, $\Sigma^{(0)}$, gives \autoref{eq:Marginal M4 G1 ODE} with $9\left(\Gfour_0\right)^2$ replaced by $5\,\Gfour_0\left(2\Gfour_0^{(2,0)} - \Gfour_0^{(2,1)}\right)$, as in going from \autoref{eq:Marginal M4 Cut LL 2} to \autoref{eq:Mixing M4 Cut LL 2}. The contribution of $\Sigma^{(2)}$ to the spectral density, on the other hand, comes with a factor of $\KLm^4/M^4$, which removes the singularity at $\KLm^2 = 0$ and with it the logarithm that made $\mathcal{J}$ in \autoref{eq:Marginal M4 Cut SL 2} contribute at SLL order.
\end{enumerate}
Each of the integrals needed is then a special case of the integrals recorded in \autoref{eq:2cut}.

Altogether, using \autoref{eq:Marginal M4 G0 ODE} and \autoref{eq:Mixing M4 G0 ODE Duo} to eliminate $\Gfour_0^\prime$ and $\Gfour_0^{(2,0)\prime}$, the unitarity equation implies
\begin{subequations}
    \label{eq:Mixing M4 G1 ODE Duo}
    \begin{align}
        \Gfour_1^{(2,0)\prime} &= \begin{aligned}[t]
            &\frac{5}{2}\left[\Gfour_1\left(2\Gfour_0^{(2,0)} - \Gfour_0^{(2,1)}\right) + \Gfour_0\left(2\Gfour_1^{(2,0)} - \Gfour_1^{(2,1)}\right)\right] \\
            &+ \frac{113}{12}\,\Gfour_0^2\left(2\Gfour_0^{(2,0)} - \Gfour_0^{(2,1)}\right) - 5\,\Gfour_0\left(2\Gfour_0^{(2,0)} - \Gfour_0^{(2,1)}\right)\left(\Gtwo_1(\zb{s}) - \Gtwo_1(0)\right) ,
        \end{aligned} \label{eq:Mixing M4 G1 ODE} \\
        \Gfour_1^{(2,1)\prime} &= -\frac{3}{2}\,\Gfour_0^2\left(2\Gfour_0^{(2,0)} - \Gfour_0^{(2,1)}\right)\,. \label{eq:Mixing M4 G1 ODE tu}
    \end{align}
\end{subequations}
where all functions are evaluated at $\zb{s}$.

As in the marginal theory, the boundary values $\Gfour_1^{(2,b)}(0) = m^{(2,b)}_{1,0}$ are not fixed by matching at tree-level and are renormalization scheme--dependent.
Using the marginal solutions in \autoref{eq:Marginal M2 H1 Solution} and \autoref{eq:Marginal M4 G1 Solution} and the LL solutions in \autoref{eq:Mixing M4 G0 Solution}, we find
\begin{subequations}
    \label{eq:Mixing M4 G1 Solution Duo}
    \begin{align}
        \Gfour_1^{(2,0)}(\zb{s}) & = \begin{multlined}[t]
            \left(\frac{10}{3}m_{1,0} - \frac{331}{513}\right)\mathrm{w}^{19/9} + \frac{170}{81}\,\mathrm{w}^{19/9}\log\mathrm{w} \\
            + \left(m^{(2,0)}_{1,0} - \frac{1}{2}m^{(2,1)}_{1,0} - \frac{10}{3}m_{1,0} + \frac{16}{27}\right)\mathrm{w}^{10/9} + \frac{1}{2}m^{(2,1)}_{1,0} + \frac{1}{19}\,, 
        \end{multlined} \label{eq:Mixing M4 G1 Solution} \\
        \Gfour_1^{(2,1)}(\zb{s}) & = -\frac{2}{19}\left(\mathrm{w}^{19/9} - 1\right) + m^{(2,1)}_{1,0}\,,
        \label{eq:Mixing M4 G1 Solution tu}
    \end{align}
\end{subequations}
where $\mathrm{w}=(1-3\zb{s}/2)^{-1}$.
Only the combination $m^{(2,0)}_{1,0} - \frac{1}{2}m^{(2,1)}_{1,0}$ enters the amplitude, as in \autoref{eq:Mixing M4 Tree-level Matching}.
Note that $\Gfour_1^{(2,1)}$ is nonzero, so the $tu$ structure, absent at LL order, appears at SLL order. For the rest of this paper, starting at this order in power counting, we refer to the differential equations themselves, e.g., \autoref{eq:Mixing M4 G1 ODE Duo}, as the UFEs.

\subsection{General Scalar EFT}
\label{ss:General Scalar EFT}
To write the ans\"{a}tze for $\Sigma$ and $\M_4$ at general order in power counting, we first introduce bookkeeping notation. Let us introduce the multi-index $\alpha=\{\alpha_{p,q}\}$ where $p$ and $q$ are non-negative integers, not both zero and the following norms: 
\begin{equation}
        \abs{\alpha} \equiv \sum_{(p,q)\neq(0,0)} \alpha_{p,q} \qquad \text{and} \qquad
        \|\alpha\| \equiv \sum_{(p,q)\neq(0,0)} (2p+3q)\alpha_{p,q}\,.
\end{equation}
The first norm, $\abs{\alpha}$, counts the number of couplings different than the marginal coupling $\lambda_{0, 0}$, while the second norm, $\|\alpha\|$, counts the power-counting order, as we are about to see more explicitly. The possible combinations of couplings are then given by the following product: 
\begin{equation}
\label{eq:Lambda Prod}
    C^{(\alpha)} = (-\lambda_{0,0})^{-\abs{\alpha}} \prod_{(p,q)\neq(0,0)}(-\lambda_{p,q})^{\alpha_{p,q}}\,.
\end{equation}
Since each insertion of $\lambda_{p,q}$ contributes $2p+3q$ powers of $1/M^2$  by \autoref{eq:EFT Tree-level M4}, the product in \autoref{eq:Lambda Prod} has power-counting order $n=\|\alpha\|$.

With this, we can write the most general self-energy to SLL order, 
\begin{equation}
\label{eq:EFT M2 Ansatz Generating Functions}
        \Sigma(q^2) = -q^2 
        \sum_{\substack{0\leq n \leq \infty \\ \|\alpha\|=n }}
        C^{(\alpha)}\left(\frac{-q^2}{M^2}\right)^n\left[\Gtwo_0^{(\alpha)}(\z{q}) + \frac{-\lambda_{0,0}}{16\pi^2}\Gtwo_1^{(\alpha)}(\z{q}) + \order*{\lambda_{0,0}^2} \right]\,,
\end{equation}
where 
\begin{equation}
        \label{eq:EFT M2 Ansatz Generating Functions Def}
        \Gtwo_k^{(\alpha)}(\z{q}) \equiv \sum_{L=k}^{\infty} n_{L,L-k}^{(\alpha)} \z{q}^{L-k}\,.
\end{equation}
Since an $L$-loop two-particle diagram built from quartic vertices contains $L$ vertices, of which $|\alpha|$ are non-marginal, we have $n_{L,L-k}^{(\alpha)}=0$ for $L<|\alpha|$. We immediately note that as in the $n = 0$ and $n = 2$ case, 
\begin{equation}
\sigma_0^{\left(\alpha\right)}\left(z\right) = 0\,,
\end{equation}
since there are no cuts that contribute at LL order for the two-particle amplitude. 

For the four-particle amplitude, we need to take care of an additional permutation symmetry of the polynomial Mandelstam variables. With the on-shell massless condition $s+t+u=0$, the most general four-particle amplitude (as in \autoref{eq:Mixing M4 Ansatz Generating Functions}) is
\begin{equation}
\hspace{-0.4cm}
\label{eq:EFT M4 Ansatz Generating Functions}
\M_4 = {-}\lambda_{0,0} \sum_{\substack{0\leq n \\ \|\alpha\|=n }} 
            \sum_{\substack{
            0\leq b\leq \floor{\frac{n}{2}} \\ c\in\{s,t,u\}}} C^{(\alpha)} \frac{c^{n-2b}\bar{c}^{\, b}}{M^{2n}}\left[\Gfour_0^{(\alpha,b)}(\z{c}) {+} \frac{-\lambda_{0,0}}{16\pi^2}\Gfour_1^{(\alpha,b)}(\z{c})\right]{+}\order*{\lambda_{0,0}^2}\,,
    \end{equation}
where the generating functions are defined similarly as before (see \autoref{eq:Mixing M4 Generating Functions Def})
    \begin{equation}
        \label{eq:EFT M4 Ansatz Generating Functions Def}
        \Gfour_k^{(\alpha,b)}(\z{c}) \equiv \sum_{L=k}^{\infty} m_{L,L-k}^{(\alpha,b)}\z{c}^{L-k}\,.
    \end{equation}
By vertex counting, $m_{L,L-k}^{(\alpha,b)} = 0$ for $L < \abs{\alpha} - 1$ and, in particular, $\Gfour_0^{(\alpha,b)}$ has a zero of order at least $\max(\abs{\alpha}-1,0)$ at $\z{-s} = 0$. At this point, we simply need to use the unitarity equation as before to compute differential equations satisfied by $\Gfour$ and $\Gtwo$. For convenience, we have included the resulting equations and their solutions at any given power-counting order $n$ in the auxiliary file \textsc{Mathematica} notebook. 

\paragraph{Four-particle Amplitude at LL Order.}
The four-particle amplitude at leading order can be determined, just as in the $n = 0$ and $n = 2$ cases, by expanding around $\zb{s}$ and evaluating massless two-particle phase space integrals. For simplicity of notation, we define 
\begin{equation}
\label{eq:Integrand G4}
\hat{\Gfour}_0^{\left(\alpha\right)}\left(s, t, u\right) = \sum_{b = 0}^{\lfloor n/2\rfloor} \Gfour_0^{\left(\alpha, b\right)}\left(\zb{s}\right)\left(s^{n - 2b} \left(tu\right)^b + \text{ perms.}\right)\,.
\end{equation}
Additionally, the massless $2$-particle phase space can be expressed as an ``average,'' 
\begin{equation}
\label{eq:Angle Bra 2}
\langle f \rangle_{2-\text{cut}} \equiv \frac{\int f \dd{\Phi}_2}{\int \dd{\Phi}_2}\,.
\end{equation}
We then multiply a products of two $\hat{\Gfour}_0$s in \autoref{eq:Integrand G4} and perform the phase space integral and match the couplings $C^{\left(\alpha\right)}$. This yields an expression that is a polynomial in $s$ and $t u$. To obtain a specific generating function, we then need to isolate that term in the polynomial. As a result, 
\begin{equation}
\label{eq:EFT M4 G0 ODE}
\Gfour_0^{\left(\alpha, b\right)\prime}\left(\zb{s}\right) = \frac{s^{2b - n}}{2b!} \pdv[b]{\left(tu\right)} \sum_{\alpha^\prime \leq \alpha} \eval{\left\langle \hat{\Gfour}_0^{\left(\alpha^\prime\right)} \hat{\Gfour}_0^{\left(\alpha - \alpha^\prime\right)} \right\rangle_{2-\text{cut}}}_{tu = 0}\,.
\end{equation}
The solutions of the phase space integrals are given in \autoref{sa:Phase Space Integrals}. We have an infinite tower of coupled differential equations. However, each $\Gfour_0^{(\alpha,b)}$ depends only on $\Gfour_0^{(\alpha',b')}$ where $\alpha'\leq\alpha$ and $b'\leq b$. Therefore, the ODEs can be solved inductively. Moreover, all the ODEs, except for that for $\alpha=0$, are linear.

The initial conditions are obtained by matching to the tree-level amplitude. This gives $\Gfour_0^{(\alpha,b)}(0) = 0$ for $\abs{\alpha} \geq 2$, corresponding to multiple non-marginal vertices, and hence are zero at tree-level. For $\alpha$ with only one nonzero entry, the tree-level amplitude must match the $\M_4^{\text{tree}}$ quoted earlier in \autoref{eq:EFT Tree-level M4}, giving
\begin{equation}
    \label{eq:EFT M4 Tree-level Matching}
    (s^2 + t^2 + u^2)^p(s^3 + t^3 + u^3)^q = \sum_{b=0}^{\floor{\frac{n}{2}}}\left(s^{n-2b}(tu)^b + \text{perms.}\right) \Gfour_0^{(\alpha_{p,q}=1,b)}(0)\,.
\end{equation}
Solving the ODE tower, the single-insertion solutions through $n=4$ are
\begin{subequations}
    \label{eq:EFT M4 G0 Solutions}
    \begin{align}
        n & = 2 \ : & & \hspace{-2cm} \left(\Gfour_0^{(\alpha_{1,0}=1,b)}(\zb{s})\right)_{b=0,1} & & \hspace{-2.7cm} = \left(\mathrm{w}^{10/9},0\right)\,, \\
        n & = 3 \ : & & \hspace{-2cm} \left(\Gfour_0^{(\alpha_{0,1}=1,b)}(\zb{s})\right)_{b=0,1} & & \hspace{-2.7cm} = \left(\mathrm{w}^{1/3}-1,1\right)\,, \\
        n & = 4 \ : & & \hspace{-2cm} \left(\Gfour_0^{(\alpha_{2,0}=1,b)}(\zb{s})\right)_{b=0,1,2} & & \hspace{-2.7cm} = \left(2\mathrm{w}^{14/15},-2,0\right)\,,
    \end{align}
\end{subequations}
and the first double insertion, $\alpha_{1,0}=2$ at $n=4$, is
\begin{equation}
\label{eq:EFT M4 G0 Solutions mixing}
    \left(\Gfour_0^{(\alpha_{1,0}=2,b)}(\zb{s})\right)_{b=0,1,2} = \left(\frac{42}{13}\left(\mathrm{w}^{11/9} - \mathrm{w}^{14/15}\right), -\frac{2}{55}\left(\mathrm{w}^{11/9}-1\right),0\right)\,,
\end{equation}
where $\mathrm{w}=\left(1-3\zb{s}/2\right)^{-1}$ as before. Note that the tree-level constraints \autoref{eq:EFT M4 Tree-level Matching} still leave some of the $\Gfour_0^{(\alpha_{p,q}=1,b)}(0)$ undetermined. The solutions listed in \autoref{eq:EFT M4 G0 Solutions} are for a specific choice of the initial conditions. However, it can be shown that the ODEs \autoref{eq:EFT M4 G0 ODE} are independent of this choice, and thus so are their solutions modulo the constant terms.

\paragraph{Two-Particle Amplitude at SLL order.} For the $\Gtwo_1^{(\alpha)}$, the procedure is the same as above. The left-hand side of the unitarity equation extracts a derivative of the generating function while the right-hand side is the product of two four-particle amplitudes, at leading order in an expansion around $\zb{q}$, integrated over the three-particle phase space. Matching the couplings, we then obtain 
\begin{equation}
\label{eq:EFT M2 H1 ODE}
\Gtwo_1^{(\alpha)\prime}(\zb{q}) = \frac{(-q^2)^{-n}}{12}\sum_{\alpha'\leq\alpha}\left\langle \hat{\Gfour}_0^{(\alpha')} \hat{\Gfour}_0^{(\alpha-\alpha')}\right\rangle_{3-\text{cut}}\,,
\end{equation}
where we note that, by momentum conservation, the Mandelstam variables of the left and right four-particle amplitudes are the same. Additionally, the subscript $3$-cut is the $3$-particle equivalent of \autoref{eq:Angle Bra 2}. Once again, the three-particle phase space integrals needed are contained in \autoref{sa:Phase Space Integrals}.  

Using the LL solutions in \autoref{eq:EFT M4 G0 Solutions} and \autoref{eq:EFT M4 G0 Solutions mixing}, the single-insertion solutions of \autoref{eq:EFT M2 H1 ODE} through $n=4$ are
\begin{subequations}
    \label{eq:EFT M2 H1 Solutions}
    \begin{align}
        n & = 2 \ : & \Gtwo_1^{(\alpha_{1,0}=1)}(\zb{q}) & = \frac{1}{20}\left(\mathrm{w}^{10/9}-1\right) + n_{1,0}^{(\alpha_{1,0}=1)}\,, \\
        n & = 3 \ : & \Gtwo_1^{(\alpha_{0,1}=1)}(\zb{q}) & = \frac{1}{10}\left(\mathrm{w}^{1/3}-1\right) - \frac{1}{36}\log\mathrm{w} + n_{1,0}^{(\alpha_{0,1}=1)}\,, \\
        n & = 4 \ : & \Gtwo_1^{(\alpha_{2,0}=1)}(\zb{q}) & = \frac{1}{21}\left(\mathrm{w}^{14/15}-1\right) - \frac{1}{270}\log\mathrm{w} + n_{1,0}^{(\alpha_{2,0}=1)}\,,
    \end{align}
\end{subequations}
and the first double insertion, $\alpha_{1,0}=2$ at $n=4$, is
\begin{equation}
    \label{eq:EFT M2 H1 Solutions mixing}
    \Gtwo_1^{(\alpha_{1,0}=2)}(\zb{q}) = \frac{5569}{78650}\left(\mathrm{w}^{11/9}-1\right) - \frac{1}{13}\left(\mathrm{w}^{14/15}-1\right) + \frac{1}{14850}\log\mathrm{w}\,,
\end{equation}
where now $\mathrm{w} = (1 - 3 z_{-q^2}/2)^{-1}$. The single-insertion constants $n_{1,0}^{(\alpha)}$ are scheme-dependent, while for $\abs{\alpha}\geq2$ vertex counting forces $\Gtwo_1^{(\alpha)}(0)=0$. The presence of $\log\mathrm{w}$ in these solutions are an artifact of our choice of constants that cancel on-shell in $\Gfour$. Here, because the external leg carries and off-shell momentum $q^2$, the on-shell condition becomes $s + t + u = -q^2$ and so the cancellations that occurred in the case of the four-particle amplitude do not occur here. One can, however, choose a different set of constants in, for example \autoref{eq:Mixing M4 G0 Boundary Conditions}, to eliminate the $\log \mathrm{w}$ term. 

\paragraph{Four-particle Amplitude at SLL Order.}
As before, there are three contributions from the two-particle cut: inclusion of the subleading generating function $\Gfour_1$, the first correction in the expansion of $\Gfour_0$ under the integral, and the first correction to the propagator. For the first contribution, we define the equivalent of \autoref{eq:Integrand G4},
\begin{equation}
\hat{\Gfour}_1^{\left(\alpha\right)}\left(s, t, u\right) = \sum_{b = 0}^{\lfloor n/2\rfloor} \Gfour_1^{\left(\alpha, b\right)}\left(\zb{s}\right)\left(s^{n - 2b} \left(tu\right)^b + \text{ perms.}\right)\,.
\end{equation}
For the second contribution, we define the logarithmically weighted polynomial 
\begin{equation}
\label{eq:Integrand G4 Log}
\tilde{\Gfour}_0^{(\alpha)}(s,t,u) = \sum_{b=0}^{\floor{\frac{n}{2}}}\Gfour_0^{(\alpha,b)\prime}(\zb{s})\left(t^{n-2b}(su)^b\log\frac{s}{-t} + u^{n-2b}(st)^b\log\frac{s}{-u}\right),
\end{equation}
while the $i\pi$ from the $s$-channel term cancels between $\M_4$ and $\M_4^\ast$.

The first two contributions can sit on either side of the cut, which cancels the factor of $1/2$ in the unitarity equation. Isolating the coefficient of $s^{n-2b}(tu)^b$ as in \autoref{eq:EFT M4 G0 ODE}, we obtain
\begin{equation}
\label{eq:EFT M4 G1 ODE}
\begin{aligned}
\Gfour_1^{(\alpha,b)\prime}(\zb{s}) = {}& \frac{s^{2b-n}}{b!}\pdv[b]{(tu)}\sum_{\alpha'\leq\alpha}\eval{\left\langle\left(\hat{\Gfour}_1^{(\alpha')}+\tilde{\Gfour}_0^{(\alpha')}\right) \hat{\Gfour}_0^{(\alpha-\alpha')}\right\rangle_2}_{t=0} \\
& - 2\left(\Gtwo_1^{(0)}(\zb{s})-\Gtwo_1^{(0)}(0)\right)\Gfour_0^{(\alpha,b)\prime}(\zb{s})\,,
\end{aligned}
\end{equation}
where $\Gtwo_1^{(0)}$ is the marginal self-energy generating function in \autoref{eq:Marginal M2 H1 Solution}. The averages involving $\tilde{\Gfour}_0$ follow from the logarithmic integrals in \autoref{sa:Phase Space Integrals}. For $\alpha=0$ and $\alpha_{1,0}=1$, \autoref{eq:EFT M4 G1 ODE} reproduces \autoref{eq:Marginal M4 G1 ODE} and \autoref{eq:Mixing M4 G1 ODE Duo}.

As in the LL case, \autoref{eq:EFT M4 G1 ODE} can be solved inductively in $\alpha$. For $b\geq1$, the right-hand side does not involve $\Gfour_1^{(\alpha,b')}$, so these equations integrate directly; the $b=0$ equation is then linear, with the same homogeneous solution as $\Gfour_0^{(\alpha,0)}$ for $\alpha\neq0$. The initial values $\Gfour_1^{(\alpha,b)}(0)=m_{1,0}^{(\alpha,b)}$ are renormalization scheme--dependent. Using \autoref{eq:EFT M4 G0 Solutions}, the next two single insertions are, with all functions evaluated at $\zb{s}$, $m_{1,0}^{(\alpha,b)}$ referring to the $\alpha$ on the left-hand side, and $m_{1, 0} = m_{1, 0}^{\left(0, 0\right)}$ being the scheme-dependent piece in the marginal theory,
\begin{subequations}
\label{eq:EFT M4 G1 Solutions}
\begin{align}
n=3:\quad \Gfour_1^{(\alpha_{0,1}=1,0)} & = \begin{aligned}[t] & \frac{17}{27}\mathrm{w}^{\frac{4}{3}}\log\mathrm{w} + \left(m_{1,0}-\frac{67}{216}\right)\mathrm{w}^{\frac{4}{3}} \\ & + \left(m_{1,0}^{(\alpha,0)}+m_{1,0}^{(\alpha,1)}-m_{1,0}+\frac{13}{216}\right)\mathrm{w}^{\frac{1}{3}} - m_{1,0}^{(\alpha,1)} + \frac{1}{4}\,,\end{aligned} \\
\Gfour_1^{(\alpha_{0,1}=1,1)} & = \frac{1}{4}\left(\mathrm{w}^{\frac{4}{3}}-1\right) + m_{1,0}^{(\alpha,1)}\,, 
\end{align}
\end{subequations}
and 
\begin{subequations}
\begin{align}
n=4:\quad \Gfour_1^{(\alpha_{2,0}=1,0)} & = \begin{aligned}[t] & \frac{476}{135}\mathrm{w}^{\frac{29}{15}}\log\mathrm{w} + \left(\frac{28}{5}m_{1,0}-\frac{132019}{97875}\right)\mathrm{w}^{\frac{29}{15}} + \frac{1}{29} \\ & + \left(m_{1,0}^{(\alpha,0)}+\frac{1}{2}m_{1,0}^{(\alpha,2)}-\frac{28}{5}m_{1,0}+\frac{4436}{3375}\right)\mathrm{w}^{\frac{14}{15}} - \frac{1}{2}m_{1,0}^{(\alpha,2)}\,,\end{aligned} \\
\Gfour_1^{(\alpha_{2,0}=1,1)} & = -\frac{12}{29}\left(\mathrm{w}^{\frac{29}{15}}-1\right) + m_{1,0}^{(\alpha,1)}\,, \\
\Gfour_1^{(\alpha_{2,0}=1,2)} & = \frac{2}{29}\left(\mathrm{w}^{\frac{29}{15}}-1\right) + m_{1,0}^{(\alpha,2)}\,.
\end{align}
\end{subequations}
Only the on-shell combinations $m_{1,0}^{(\alpha,0)}+m_{1,0}^{(\alpha,1)}$ at $n=3$ and $2m_{1,0}^{(\alpha,0)}+m_{1,0}^{(\alpha,2)}$ at $n=4$ enter the amplitude, as in \autoref{eq:Mixing M4 G1 Solution Duo}. In the on-shell scheme, $\Gfour_1^{(\alpha,b)}(0)=0$, the first double insertion, $\alpha_{1,0}=2$ at $n=4$, is
\begin{subequations}
\label{eq:EFT M4 G1 Solutions mixing}
\begin{align}
\Gfour_1^{(\alpha_{1,0}=2,0)} & = \begin{aligned}[t] & \frac{2618}{351}\mathrm{w}^{\frac{20}{9}}\log\mathrm{w} - \frac{3332}{585}\mathrm{w}^{\frac{29}{15}}\log\mathrm{w} - \frac{2467021}{678600}\mathrm{w}^{\frac{20}{9}} + \frac{924133}{424125}\mathrm{w}^{\frac{29}{15}} \\ & + \frac{490}{117}\mathrm{w}^{\frac{11}{9}} - \frac{9243389}{3393000}\mathrm{w}^{\frac{14}{15}} - \frac{21}{2900}\,,\end{aligned} \\
\Gfour_1^{(\alpha_{1,0}=2,1)} & = -\frac{34}{405}\mathrm{w}^{\frac{20}{9}}\log\mathrm{w} - \frac{16499}{35100}\mathrm{w}^{\frac{20}{9}} + \frac{252}{377}\mathrm{w}^{\frac{29}{15}} - \frac{14}{297}\mathrm{w}^{\frac{11}{9}} - \frac{43421}{287100}\,, \\
\Gfour_1^{(\alpha_{1,0}=2,2)} & = \frac{63}{650}\mathrm{w}^{\frac{20}{9}} - \frac{42}{377}\mathrm{w}^{\frac{29}{15}} + \frac{21}{1450}\,.
\end{align}
\end{subequations}
The results to arbitrarily high power-counting order $n$ can be computed using the \textsc{Mathematica} notebook in the auxiliary files. 

\section{Deriving the Renormalization Group Equations}
\label{s:Equivalence to Renormalization}

In the previous section, we reduced the unitarity equation to a set of differential equations, called the UFEs, for the amplitudes $\mathcal{M}_n$ in the variable $\mu$. While, for simplicity, we ultimately took these amplitudes to be dimensionless by stripping off the overall momentum dependence, these same amplitudes obey another differential equation in $\mu$, the RGEs in \autoref{eq:Introduction Callan-Symanzik}. In this section, we show that the UFEs imply the RGEs. 

\subsection{UFEs Imply RGEs}
We begin by focusing on the simplest case of $\lambda \phi^4$ theory, with only the marginal coupling. The UFEs for this theory are given by \autoref{eq:Marginal M2 UFE SL} and \autoref{eq:Marginal M4 UFE SL}. The $\tilde\Sigma$ term in the second equation is then the first term in the expansion of \autoref{eq: M2 Inverse}, which suggests that we should absorb the two-particle amplitudes into a denominator: 
\begin{subequations}
\begin{align}
    \mu \partial_\mu \M_2 &= \frac{3}{2\left(16\pi^2\right)^2} \frac{\M_4^2}{\M_2^3} + \mathcal{O}\left(\text{S$^2$LL}\right), \\
    \mu\partial_{\mu}\M_4 &= \frac{9}{16\pi^2}\frac{\M_4^2}{\M_2^2} + \frac{6}{16\pi^2}\frac{\M_4\mu\partial_{\mu}\M_4}{\M_2^2} + \mathcal{O}\left(\text{S$^2$LL}\right).
\end{align}
\end{subequations}
Note that the amplitudes here are written to be dimensionless and depend on only one channel, meaning we drop the superscript $s$. As explained in the previous section, each term can be associated with a particular unitarity cut. The first equation arises from three-particle cuts, while the second equation contains the leading and subleading contributions from two-particle cuts. To further simplify this equation, we use the LL UFE in \autoref{eq:Marginal M4 UFE LL} to remove the $\mu$ derivatives that appear at SLL order, leaving us
\begin{subequations}
\begin{align}
\label{eq:UW UFE M2}
\mu \partial_\mu \mathcal{M}_2 &= \frac{3}{2\left(16\pi^2\right)^2} \frac{\mathcal{M}_4^2}{\mathcal{M}_2^3} + \mathcal{O}\left(\text{S$^2$LL}\right)\,,\\
\mu \partial_\mu \mathcal{M}_4 &= \frac{9}{16\pi^2} \frac{\mathcal{M}_4^2}{\mathcal{M}_2^2} + \frac{54}{\left(16\pi^2\right)^2} \frac{\mathcal{M}_4^3}{\mathcal{M}_2^4} + \mathcal{O}\left(\text{S$^2$LL}\right)\,.
\label{eq:UW UFE M4}
\end{align}
\end{subequations}
In this form, each term on the right-hand side carries one factor of $\mathcal{M}_n$ for each sub-amplitude and one factor of $\mathcal{M}_2^{-1}$ for each dressed internal propagator. Note that this structure is reminiscent of the holomorphic cuts of Ref.~\cite{Hannesdottir:2022bmo}, which arise from repeatedly eliminating $\mathcal{M}^\ast$ in favor of $\mathcal{M}$ on the right-hand side of \autoref{eq:Unitarity Diagram}. We now argue, using the unitarity equation, that this structure generalizes to $n$-point UFEs. 

On the left-hand side of the unitarity equation, the imaginary part only arises from the logarithm of one of the positive Mandelstam variables (e.g., $s$ at $n=4$), which decomposes as in \autoref{eq:Marginal M4 z-bar Expansions}. Taylor expanding around the real part $\zb{s}$ and resumming the series gives
\begin{equation}
\label{eq:Shift Operator}
\mathcal{M}_n(\z{s}) = \e^{\frac{-\lambda}{16\pi^2}i\pi\,\partial_{\zb{s}}}\mathcal{M}_n(\zb{s})\,,
\end{equation}
which we recognize as the dilatation operator used in Refs.~\cite{Caron-Huot:2016cwu, DeAngelis:2023bmd}. Taking the imaginary part after using \autoref{eq:Marginal M2 z Def} yields
\begin{equation}
\operatorname{Im}\mathcal{M}_n = \sin\left(\frac{\pi}{2}\mu\partial_\mu\right)\mathcal{M}_n\,,
\end{equation}
which is understood channel by channel for $n\geq4$.

For the right-hand side, we assume that the structure of \autoref{eq:UW UFE M2} and \autoref{eq:UW UFE M4} persists to all orders. That is, the $n$-point UFEs take the form
\begin{equation}
\label{eq:GeneralUFEs}
\sin\left(\frac{\pi}{2}\mu\partial_\mu\right)\mathcal{M}_n=V_n(\mathcal{M}_2,\mathcal{M}_4,\mathcal{M}_6,...)\,,
\end{equation}
with
\begin{equation}
\label{eq:Vn Def}
V_n=\sum_{k,k_4,k_6,\dots} c_{k,k_4,k_6,\dots}\frac{\mathcal{M}_4^{k_4}\mathcal{M}_6^{k_6}\cdots}{\mathcal{M}_2^{k}} \qquad \text{and} \qquad 4k_4+6k_6+\dots-2k=n\,.
\end{equation}
Here, $k_m$ is the number of $m$-particle (sub)amplitudes, $k$ is the number of internal propagators, and the coefficients $c_{k,k_4,k_6,\dots}$ are fixed by the phase space integrals.

Note that the constraint in \autoref{eq:Vn Def} has a simple combinatorial origin: it counts legs, since each of the $k$ internal propagators connects two legs of the (sub)amplitudes and the remaining $n$ legs are external. Performing with $\sum_{m\geq2} m\,\mathcal{M}_m\partial_{\mathcal{M}_m}$ on each term in $V_n$ therefore gives the same term back multiplied by $n$,
\begin{equation}
\label{eq:WeightedHomogeneity}
\sum_{m\geq2} m\,\mathcal{M}_m\frac{\partial V_n}{\partial \mathcal{M}_m} = n V_n\,.
\end{equation}
In other words, $V_n$ is (weighted in $m$) \emph{homogeneous of degree} $n$.

We now claim that the homogeneity property \autoref{eq:WeightedHomogeneity} is sufficient to show compatibility with the RGEs. To begin, define the Callan--Symanzik operator, 
\begin{equation}
\hat{D}_n \equiv \mu \partial_\mu + \beta \partial_\lambda - n \gamma\,. 
\end{equation}
Applying the sine operator and using the UFEs in \autoref{eq:GeneralUFEs} together with the fact that $V_n$ depends on $\mu$ and $\lambda$ only through the amplitudes, we find
\begin{equation}
\sin\left(\frac{\pi}{2}\mu\partial_\mu\right)\left[\hat{D}_n \mathcal{M}_n\right] = \sum_{m = 2}^{\infty} \pdv{V_n}{\mathcal{M}_m}\left[\mu\partial_\mu \mathcal{M}_m + \beta \partial_\lambda \mathcal{M}_m\right] - n\gamma V_n\,.
\end{equation}
Note that there is an additional assumption here that $\beta$ and $\gamma$ are $\mu$-independent, so that the sine operator commutes with $\hat{D}_n$. Then, using the homogeneity  property in \autoref{eq:WeightedHomogeneity}, this simplifies to
\begin{equation}
\sin\left(\frac{\pi}{2}\mu \partial_\mu\right)\left[\hat{D}_n \mathcal{M}_n\right] = \sum_{m = 2}^{\infty} \pdv{V_n}{\mathcal{M}_m}\left[\hat{D}_m \mathcal{M}_m\right]\,.
\end{equation}

This is a linear differential equation for the tower of RGEs $\hat{D}_n \mathcal{M}_n$, with amplitude-dependent coefficients $\pdv{V_n}{\mathcal{M}_m}$. Clearly, it is solved by the RGEs $\hat{D}_n \mathcal{M}_n = 0$ for any $n$. 
Once the value of each $\hat{D}_n\mathcal{M}_n$ is fixed at a reference scale, say $\zb{s}=0$, the solution is unique and takes the form 
\begin{subequations}
\label{eq:Beta Gamma}
\begin{align}
\beta &= -\eval{\frac{\mu\partial_\mu\left(\mathcal{M}_4/\mathcal{M}_2^2\right)}{\partial_\lambda\left(\mathcal{M}_4/\mathcal{M}_2^2\right)}}_{z = 0}\,,\\
\gamma &= \eval{\frac{\mu\partial_\mu \mathcal{M}_2 + \beta \partial_\lambda \mathcal{M}_2}{2\mathcal{M}_2}}_{z = 0}\,.
\label{eq:Marginal Gamma Result}
\end{align}
\end{subequations}

As a consistency check that \autoref{eq:Beta Gamma} computes the $\beta$ and $\gamma$ functions correctly in $\lambda \phi^4$ theory, we can examine the boundary data of the amplitudes in the UFEs. At this order, at $\zb{s}= 0$, 
\begin{subequations}
\begin{align}
\mathcal{M}_2 &= 1 + \order*{\lambda^3},\\
\mathcal{M}_4 &= -\frac{\lambda}{3} + m_{1, 0} \frac{\lambda^2}{16\pi^2} + \order*{\lambda^3},
\end{align}
\end{subequations}
where $m_{1, 0}$ encodes scheme dependence of the four-particle amplitude. The derivatives evaluated at $\zb{s}= 0$ can then be determined from \autoref{eq:UW UFE M2} and \autoref{eq:UW UFE M4}. Plugging this in, we find the RG functions to be
\begin{subequations}
\begin{align}
\beta &= 3 \frac{\lambda^2}{16\pi^2} - \frac{17}{3} \frac{\lambda^3}{\left(16\pi^2\right)^2} + \order*{\lambda^4}, \\
\gamma &= \frac{1}{12} \frac{\lambda^2}{\left(16\pi^2\right)^2} + \order*{\lambda^3}.
\end{align}
\end{subequations}
We have also checked that applying this method and including the kinematic dependence of the four-particle amplitude correctly reproduces the three-loop $\beta$ and $\gamma$ functions from the corresponding UFEs at subsubleading order.

\subsection{Extension to Higher Mass Dimension}

We can similarly demonstrate consistency between the UFEs and the RGEs once higher-dimension operators are included. In the previous subsection, this was accomplished by assuming $V_n$ was homogeneous of degree $n$ and that the RG functions were $\mu$-independent. The first assumption can be seen as a consequence of the combinatorics of cut diagrams. We therefore focus on verifying the second assumption in this section. In particular, we will write the $\beta$ functions for the new couplings in terms of the generating functions in \autoref{s:UFEs Irrelevant}. Then, those $\beta$ functions can be shown to be $\mu$-independent using the UFEs for the generating functions. This then allows us to evaluate the $\beta$ function from knowledge of the generating functions at $z = 0$. For simplicity, we focus on examples up to power-counting order $n = 4$, where we recall that power counting is done in orders of $1/M^{2n}$.

To begin, the RGEs are now modified to include the new couplings,
\begin{equation}
\label{eq:Higher dim RGE}
\left[\mu\partial_\mu + \sum_{p, q} \beta_{p, q} \partial_{\lambda_{p, q}} - 4\gamma\right] \M_4\left(\mu, \lambda\right) = 0\,,
\end{equation}
and their $\beta$ functions, defined by 
\begin{equation}
\beta_{p, q} \equiv \mu \partial_\mu \lambda_{p, q}\,.
\end{equation}
One subtlety that arises relative to the marginal theory is that there is no unique way to separate the channels. One option would be to simply isolate the coefficient of the $s$-logarithm in our amplitude. However, when the power of the log is zero, the coefficients of the $s$-channel logarithm may cancel against the coefficients of the other logarithms upon using the on-shell condition. For example, for power-counting order $n = 2$, we may have 
\begin{equation}
\label{eq:example os cancelation}
\left(s^2 + 2 tu\right) + \left(t^2 + 2 us\right) + \left(u^2 + 2st\right) = \left(s + t + u\right)^2 = 0\,.
\end{equation}
As a result, the $z$-independent parts of the generating functions are not uniquely determined by $\M_4$. We are therefore motivated to introduce a projection operator $P_n$ acting on the coefficient functions $f_b(z)$ of $s^{n-2b}(tu)^b$ in \autoref{eq:EFT M4 Ansatz Generating Functions},
\begin{equation}
P_n\left[f\right] = \sum_{b = 0}^{\lfloor n/2 \rfloor} p_n^{\left(b\right)} f_b\left(z\right),
\end{equation}
where the coefficients $p_n^{\left(b\right)}$ are chosen such that $P_n$ annihilates these shifts, as in \autoref{eq:example os cancelation}. In practice, we apply this projector to the RGE in \autoref{eq:Higher dim RGE} order-by-order in power counting.

As an example, we will do this for the RGEs up to and including power-counting order $n=2$. Unsurprisingly, the $n=0$ marginal theory RGEs for $\M_2$ and $\M_4$ are the same as before, and plugging in the generating functions of \autoref{eq:EFT M2 Ansatz Generating Functions}--\autoref{eq:EFT M4 Ansatz Generating Functions} and replacing $\mu$ derivatives with $z$-derivatives using \autoref{eq:Marginal M2 z Def}, we find
\begin{subequations}
\begin{align}
\left[\left(z \frac{\beta_{0, 0}}{\lambda_{0, 0}} - \frac{2\lambda_{0, 0}}{16\pi^2}\right)\partial_z + \beta_{0, 0} \partial_{\lambda_{0, 0}} - 2\gamma\right]\left(1 - \frac{\lambda_{0, 0}}{16\pi^2}\Gtwo_1\right) = 0\,,\\
\left[\left(z \frac{\beta_{0, 0}}{\lambda_{0, 0}} - \frac{2\lambda_{0, 0}}{16\pi^2}\right)\partial_z + \beta_{0, 0} \partial_{\lambda_{0, 0}} - 4\gamma\right]\left(\lambda_{0, 0}\Gfour_0^{\left(0, 0\right)} - \frac{\lambda_{0, 0}^2}{16\pi^2} \Gfour_1^{\left(0, 0\right)}\right) = 0\,,
\end{align}
\end{subequations} 
taking the coupling derivatives at fixed $z$. Note that these $n=0$ equations are sufficient to determine both $\beta_{0, 0}$ and $\gamma$ to SLL order, as we demonstrated in the previous section.

At $n = 2$, the projector selects the combination 
\begin{equation}
\bar{\Gfour}^{\left(1, 0\right)}_k \equiv P_2\left[\Gfour_k^{\left(1, 0\right)}\right] = \Gfour_k^{\left(\left(1, 0\right), 0\right)} - \frac{1}{2} \Gfour_k^{\left(\left(1, 0\right), 1\right)}\,.
\end{equation}
Therefore, applying $P_2$ to the $n=2$ part of \autoref{eq:Higher dim RGE} after inserting \autoref{eq:EFT M4 Ansatz Generating Functions}, we find 
\begin{equation}
\left[\left(z \frac{\beta_{0, 0}}{\lambda_{0, 0}} - \frac{2\lambda_{0, 0}}{16\pi^2}\right)\partial_z + \beta_{0, 0} \partial_{\lambda_{0, 0}} + \beta_{1, 0} \partial_{\lambda_{1, 0}} - 4\gamma\right] \lambda_{1, 0}\left(\bar{\Gfour}_0^{\left(1, 0\right)} - \frac{\lambda_{0, 0}}{16\pi^2} \bar{\Gfour}^{\left(1, 0\right)}_1\right) = 0\,.
\end{equation} 

We can now isolate the new RG function, $\beta_{1, 0}$ in terms of the generating functions. To simplify expressions, we expand the $\beta$ functions as 
\begin{equation}
\beta_{p, q} = \lambda_{p, q} \sum_{L = 1}^{\infty} \beta_{p, q}^{\left(L\right)} \left(\frac{\lambda_{0, 0}}{16\pi^2}\right)^L + \cdots,
\end{equation}
where the ellipsis contains potential cross terms between other couplings, which we will see become important starting at $n = 4$. As a result, we have two expressions for $\beta_{1, 0}$ at $L = 1$ and $L = 2$:
\begin{subequations}
\label{eq:Higher dim beta10}
\begin{align}
\beta_{1, 0}^{\left(1\right)} &= \left(2 - \beta_{0, 0}^{\left(1\right)} z\right) \frac{\partial_z \bar{\Gfour}_0^{\left(1, 0\right)}}{\bar{\Gfour}_0^{\left(1, 0\right)}}\,,\\
\beta_{1, 0}^{\left(2\right)} &= \frac{1}{3} - \beta_{0, 0}^{\left(2\right)}\frac{z\partial_z \bar{\Gfour}_0^{\left(1, 0\right)}}{\bar{\Gfour}_0^{\left(1, 0\right)}} - \frac{\left(2 - \beta_{0, 0}^{\left(1\right)} z\right) \partial_z \bar{\Gfour}_1^{\left(1, 0\right)} - \left(\beta_{0, 0}^{\left(1\right)} + \beta_{1, 0}^{\left(1\right)}\right)\bar{\Gfour}_{1}^{\left(1, 0\right)}}{\bar{\Gfour}_0^{\left(1, 0\right)}}\,.
\label{eq:Higher dim beta10 L2}
\end{align}
\end{subequations}
In the first term of \autoref{eq:Higher dim beta10 L2}, we plugged in the known wave function anomalous dimension from \autoref{eq:Marginal Gamma Result}. At this point, we can take a $z$-derivative of $\beta_{1, 0}$ and upon using the UFEs for $\bar{\Gfour}^{\left(1, 0\right)}_k$ (see \autoref{eq:EFT M4 G0 ODE}) as well as $\Gfour^{\left(0, 0\right)}_k$ (see \autoref{eq:Marginal M4 G0 ODE} and \autoref{eq:Marginal M4 G1 ODE}), we find that $\beta_{1, 0}$ is independent of $z$ and hence $\mu$. This implies that the UFEs are consistent with the RGEs. Moreover, we set $z = 0$ in \autoref{eq:Higher dim beta10} and compute the $\beta$ functions to find
\begin{equation}
\beta_{1, 0} = \frac{10}{3} \frac{\lambda_{1, 0} \lambda_{0, 0}}{16\pi^2} + \left(3\bar{\Gfour}_1^{\left(1, 0\right)}\left(0\right) - 10 \Gfour^{\left(0, 0\right)}_1\left(0\right) - \frac{113}{27}\right) \frac{\lambda_{1, 0} \lambda_{0, 0}^2}{\left(16\pi^2\right)^2}\,.
\end{equation}
Notice that the generating functions at $z = 0$ are boundary conditions to be fixed by our choice of scheme. One simple choice of scheme is the on-shell scheme, in which we set $\Gfour_1\left(0\right) = 0$.

This procedure carries over immediately at $n = 3$. At $n = 4$, the procedure works as well, but there is a new mixing term, $\lambda_{1, 0}^2$, that appears in the $\beta_{2, 0}$. For simplicity, we quote the resulting $\beta$ functions in the on-shell scheme up to $n = 4$,
\begin{subequations}
\begin{align}
\beta_{0, 1} &= \frac{\lambda_{0, 1}\lambda_{0, 0}}{16\pi^2} - \frac{11}{8} \frac{\lambda_{0, 1}\lambda_{0, 0}^2}{\left(16\pi^2\right)^2}\,, \\
\beta_{2, 0} &= \frac{14}{5} \frac{\lambda_{2, 0} \lambda_{0, 0}}{16\pi^2} - \frac{373}{125} \frac{\lambda_{2, 0}\lambda_{0, 0}^2}{\left(16\pi^2\right)^2} + \frac{7}{5}\frac{\lambda_{1, 0}^2}{16\pi^2} - \frac{6383}{9000} \frac{\lambda_{1, 0}^2 \lambda_{0, 0}}{\left(16\pi^2\right)^2}\,.
\end{align}
\end{subequations}
In each case, the $\beta$ functions can be expressed in terms of generating functions and then shown to be $z$-independent using the UFEs derived in the previous section. This procedure can be carried forward for higher $n$, with one new complication. At high power-counting order, there may be multiple independent symmetric polynomials. For example, at $n = 6$, there are two. We therefore needs as many projectors as there are independent symmetric polynomials.

\section{Implications of UV Unitarity}
\label{s:Implications of UV Unitarity}

We have shown through the UFEs that unitarity of an EFT computes the running of the couplings. On the other hand, it is known that unitarity, as well as boundedness and analyticity, of the EFT's UV completion imposes constraints on the numerical values of those couplings. Indeed, this was done precisely for our scalar field model at tree-level in Ref.~\cite{Caron-Huot:2020cmc}. This raises an interesting question as to how these constraints on the values of the couplings are compatible with their running. In this section, we extend the analysis of Ref.~\cite{Caron-Huot:2020cmc}, focusing, for simplicity, on the shift-symmetric theory, $\lambda_{0, 0} = 0$, at leading logarithmic order. We will find that the allowed region in parameter space of the couplings $\lambda_{0, 1}$ and $\lambda_{2, 0}$ is no longer convex and additionally demonstrate how the region is impacted, or not impacted, due to the running of the coupling constant. At the end of the section, we will discuss what happens when we relax our simplifying assumptions. 
 
\subsection{The Setup for Setting Constraints}
In order to obtain constraints on the numerical values of EFT couplings, one needs to make reasonable assumptions about its eventual UV completion. First, we assume that the amplitude is analytic in the upper half plane of the Mandelstam variable $s$ and is bounded, i.e.,  $\abs{\mathcal{M}}/s^2 \rightarrow 0$ as $s \rightarrow \infty$. As a consequence, the arc integral around $\infty$ in the complex $s$ plane is $0$, 
\begin{equation}
\label{eq:arc infinity}
\frac{1}{2\pi i }\oint_{\abs{s} = \infty} \frac{\mathcal{M}\left(s, t\right)}{\left[s\left(s + t\right)\right]^{k/2}} \frac{\dd{s}}{s} = 0, \quad \text{for} \quad k \geq 2\,.
\end{equation}
We additionally assume that the UV theory is unitary. We implement this requirement by first writing down the four-particle amplitude of the UV theory, valid above the cutoff $M^2$, in its partial wave basis,
\begin{equation}
\mathcal{M}_{\text{UV}}\left(s, t\right) = 16\pi \sum_{j\:\text{even}} \left(2j + 1\right) f_j\left(s\right) P_j\left(1 + \frac{2t}{s}\right),
\end{equation}
where $f_j$ are the partial wave amplitudes and $P_j$ are the Legendre polynomials. We only sum over even $j$ due to crossing symmetry. Unitarity of the partial wave amplitudes implies that $\operatorname{Im} f_j > 0$. Below the cutoff, the amplitude will be described by our EFT.

As mentioned earlier, we will simplify the EFT amplitude by working with the shift-symmetric, $\lambda_{0, 0} = 0$, amplitude at LL order. Up to power-counting order $M^{-8}$, with couplings defined at $\mu = M$, this amplitude is given by plugging \autoref{eq:EFT M4 G0 Solutions} and \autoref{eq:EFT M4 G0 Solutions mixing} into \autoref{eq:EFT M4 Ansatz Generating Functions} with $\lambda_{0, 0} \rightarrow 0$:
\begin{equation}
\begin{aligned}
\mathcal{M}_{\text{IR}}\left(s, t\right) &= -\lambda_{1, 0} \frac{s^2}{M^4} - \lambda_{0, 1} \frac{s^3}{M^6} - 2\lambda_{2, 0} \frac{s^4}{M^8} \\
&\quad + \frac{\lambda_{1, 0}^2}{15\left(16\pi^2\right)} \frac{s^2\left(21s^2 + s t + t^2\right)}{M^8} \log\frac{M^2}{-s} + \perms\,,
\label{eq:ssc}
\end{aligned}
\end{equation}
where ``$\perms$'' indicate permutations of $s$, $t$, and $u$, so that the full IR amplitude is permutation symmetric. We observe that unitarity of the IR theory forces the amplitude to have nonlinear dependence on the couplings as well as additional branch cuts in the IR. 

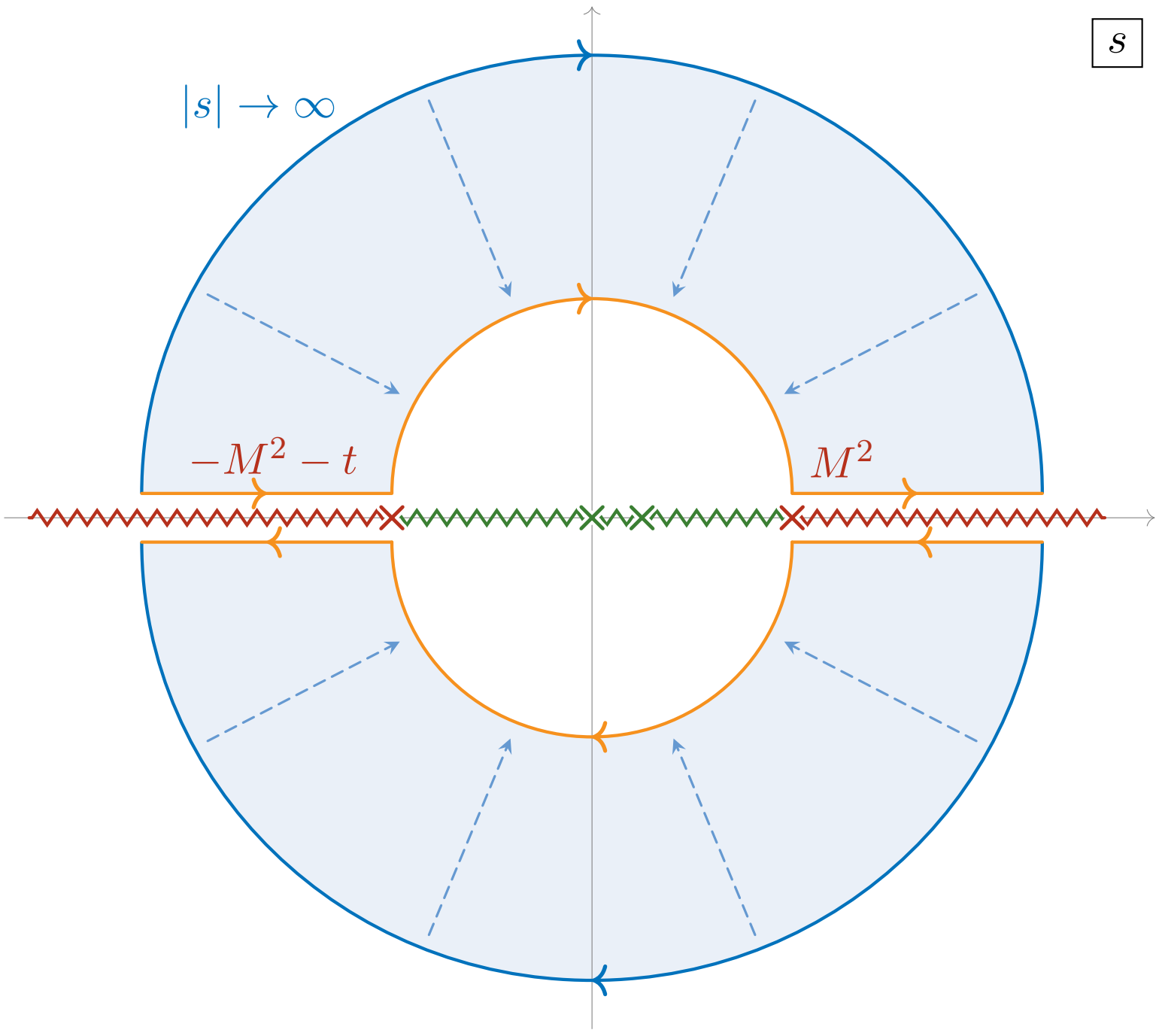
\begin{figure}[t]
\centering
\begin{tikzpicture}[
    % scale=0.9
    yscale=0.87+0.2,xscale=0.9+0.2,
    contour/.style={line width=0.8pt, postaction=decorate,
      decoration={markings, mark=at position 0.5 with {\arrow[line width=1pt]{>}}}},
    cut/.style={line width=0.8pt, decorate,
      decoration={zigzag, segment length=5pt, amplitude=1.8pt}},
    bp/.pic={
      \draw[white, line width=2.4pt, line cap=round] (-2.7pt,-2.7pt) -- (2.7pt,2.7pt) (-2.7pt,2.7pt) -- (2.7pt,-2.7pt);
      \draw[line width=0.9pt, line cap=round] (-2.7pt,-2.7pt) -- (2.7pt,2.7pt) (-2.7pt,2.7pt) -- (2.7pt,-2.7pt);
    },
    deform/.style={->, >=stealth, line width=0.6pt, RoyalBlue!60, densely dashed},
  ]

  \def\tm{0.4}      % position of s = -t
  \def\Msq{1.8}     % position of s = M^2
  \def\gap{0.2}     % offset of the contours from the real axis
  \def\Rinf{3.6}    % radius of the arcs at infinity
  \def\xmax{4.3}    % where the cuts are cut off in the drawing
  \pgfmathsetmacro{\sx}{\tm/2}        % crossing-symmetric point s = -t/2
  \pgfmathsetmacro{\rUV}{\Msq-\tm/2}  % arc through s = M^2 and s = -M^2 - t

  % ---- deformation ----
  \fill[RoyalBlue!7]
    ({\sx-\Rinf},\gap) arc[start angle=180, end angle=0, radius=\Rinf]
    -- ({\sx+\rUV},\gap) arc[start angle=0, end angle=180, radius=\rUV] -- cycle;
  \fill[RoyalBlue!7]
    ({\sx-\Rinf},-\gap) arc[start angle=180, end angle=360, radius=\Rinf]
    -- ({\sx+\rUV},-\gap) arc[start angle=360, end angle=180, radius=\rUV] -- cycle;

  % ---- axes ----
  \draw[help lines,->] (-4.5,0) -- (4.7,0) coordinate (xaxis);
  \draw[help lines,->] (0.2,-4.2) -- (0.2,4.2) coordinate (yaxis);
  \node[draw]  at (4.4,3.9) {$s$};

  % ---- branch cuts ----
  % EFT (light) loops: s-channel cut from s = 0 and u-channel cut from s = -t.
  \draw[cut, OliveGreen, line cap = round] ({\tm-\Msq},0) -- (\Msq,0);
  % heavy states: s > M^2 and u > M^2 (light-loop cuts continue underneath)
  \draw[cut, BrickRed, line cap = round] (\Msq,0)        -- (\xmax,0);
  \draw[cut, BrickRed, line cap = round] ({\tm-\Msq},0)  -- (-\xmax,0);

  % ---- poles / branch points ----
  \pic[color=OliveGreen] at (0.2,0)          {bp};
  \pic[color=OliveGreen] at (\tm+0.2,0)        {bp};
  \pic[color=BrickRed]   at (\Msq,0)       {bp};
  \pic[color=BrickRed]   at ({\tm-\Msq},0) {bp};

  \node[above=0.22cm, BrickRed]   at ({\Msq+0.4},0)        {$M^2$};
  \node[above=0.22cm, BrickRed]   at ({\tm-\Msq-0.95},0)  {$-M^2-t$};

  % ---- original contour: arcs at infinity ----
  \path[draw, contour, RoyalBlue]
    ({\sx-\Rinf},\gap) arc[start angle=180, end angle=0, radius=\Rinf];
  \path[draw, contour, RoyalBlue]
    ({\sx+\Rinf},-\gap) arc[start angle=360, end angle=180, radius=\Rinf];
  \node[RoyalBlue] at ({\sx+(\Rinf+0.55)*cos(130)},{\gap+(\Rinf+0.55)*sin(130)}) {$|s|\to\infty$};

  % ---- deformation ----
  \foreach \ang in {28,68,112,152} {
    \draw[deform, line cap = round] ({\sx+(\Rinf-0.12)*cos(\ang)},{\gap+(\Rinf-0.12)*sin(\ang)})
               -- ({\sx+(\rUV+0.14)*cos(\ang)},{\gap+(\rUV+0.14)*sin(\ang)});
    \draw[deform, line cap = round] ({\sx+(\Rinf-0.12)*cos(\ang)},{-\gap-(\Rinf-0.12)*sin(\ang)})
               -- ({\sx+(\rUV+0.14)*cos(\ang)},{-\gap-(\rUV+0.14)*sin(\ang)});
  }

  % ---- deformed contour ----
  \path[draw, contour, BurntOrange, line cap = round] ({\sx-\Rinf},\gap) -- ({\tm-\Msq},\gap);
  \path[draw, contour, BurntOrange]
    ({\tm-\Msq},\gap) arc[start angle=180, end angle=0, radius=\rUV];
  \path[draw, contour, BurntOrange, line cap = round] (\Msq,\gap) -- ({\sx+\Rinf},\gap);

  \path[draw, contour, BurntOrange, line cap = round] ({\sx+\Rinf},-\gap) -- (\Msq,-\gap);
  \path[draw, contour, BurntOrange, line cap = round]
    (\Msq,-\gap) arc[start angle=360, end angle=180, radius=\rUV];
  \path[draw, contour, BurntOrange, line cap = round] ({\tm-\Msq},-\gap) -- ({\sx-\Rinf},-\gap);
\end{tikzpicture}
\caption{\textbf{Contour Deformation.} The arcs at infinity (blue) are deformed through the shaded region, where the amplitude is analytic, onto the orange contour, which wraps the heavy cuts at $s>M^2$ and $u>M^2$ (red) and closes on arcs at $|s|\sim M^2$. The branch cuts include both EFT branch cuts (green) and branch cuts from the production of massive UV states (red). Since the arcs at infinity vanish, so does the integral along the orange contour, relating the heavy cuts to EFT-computable data near the cutoff $|s|\sim M^2$.}
\label{fig:contour_deformation_loops}
\end{figure}

To relate the UV and IR amplitudes, we deform the arc at infinity in \autoref{eq:arc infinity} as in \autoref{fig:contour_deformation_loops}. The equation neatly splits into an arc integral at $M^2$ of the EFT amplitude and an integral from $M^2$ to $\infty$ of the imaginary part of the UV amplitude. Explicitly,
\begin{equation}
\label{eq:Deformed Relationship}
\oint_{\abs{s} = M^2} \frac{\mathcal{M}_{\text{IR}}\left(s, t\right)}{\left[s\left(s + t\right)\right]^{k/2}} \frac{\dd{s}}{2\pi i s} = \expval{ \mathcal{C}_{k, t}}, 
\end{equation}
where the heavy kernel is given by Ref.~\cite{Caron-Huot:2020cmc}
\begin{equation}
\label{eq:Heavy Kernel}
\mathcal{C}_{k, t} = \frac{\left(2m^2 + t\right) P_j\left(1 + \frac{2t}{m^2}\right)}{\left(m^2 + t\right)\left[m^2\left(m^2 + t\right)\right]^{k/2}}\,,
\end{equation}
and where the angle brackets denote the heavy average
\begin{equation}
\expval{ F\left(m^2; t\right)} \equiv 16 \sum_{j\:\text{even}} \left(2j + 1\right)\int_{M^2}^{\infty} F\left(m^2; t\right) \operatorname{Im}f_j\left(m^2\right) \frac{\dd{m^2}}{m^2}\,.
\label{eq:HA}
\end{equation}
For each $k$, these sum rules give a relationship between a function of the EFT couplings and a heavy average. Constraints on the EFT couplings are then bound from the fact that the heavy average is linear in its arguments and the positivity of $\operatorname{Im} f_j$. Note that the angle bracket here should not be confused with the indexed one in \autoref{eq:Angle Bra 2}.
 
\subsection{Sample Constraints}
The arc integrals of our EFT amplitude can be done exactly (see \autoref{sa:Arc Integrals}). The results will depend both on polynomials in $t$ and $\log t$. However, the $t \rightarrow 0$ limit remains
well-defined on both sides of \autoref{eq:Deformed Relationship} since the left-hand side will always feature terms like $t^2 \log t$ as opposed to $\log t$ on its own. As an example, consider the $k = 2$ and $k = 4$ sum rules as $t \rightarrow 0$:
\begin{subequations}
\begin{align}
-\lambda_{1, 0} - \frac{\lambda_{1, 0}^2}{32\pi^2}\left(\frac{7}{5} + \frac{8}{45}\tilde{g}_3 + \frac{1}{120} \tilde{g}_3^2 + \frac{83}{35} \tilde{g}_4\right) + \dots &= \expval{\frac{M^4}{m^4}},\\
-2\tilde{g}_4 \lambda_{1, 0} - \frac{\lambda_{1, 0}^2}{32\pi^2}\left(\frac{8}{15} \tilde{g}_3 + \frac{1}{60} \tilde{g}_3^2 + \frac{166}{35}\tilde{g}_4\right) + \dots &= \expval{\frac{M^8}{m^8}}\,.
\end{align}
\end{subequations}
In the above, for better comparison with Ref.~\cite{Caron-Huot:2020cmc}, we define the ratios
\begin{equation}
\tilde{g}_3 = \frac{3\lambda_{0, 1}}{\lambda_{1, 0}} \quad \text{and} \quad \tilde{g}_4 = \frac{\lambda_{2, 0}}{\lambda_{1, 0}}\,.
\end{equation}
Since it is clear from \eqref{eq:HA} that $\expval{M^8/m^8} \leq \expval{M^4/m^4}$, we find the constraint
\begin{equation}
\label{eq:example bound}
\tilde{g}_4 \leq \frac{1}{2} - \frac{\lambda_{1, 0}}{16\pi^2}\left(\frac{\tilde{g}_3^2}{480} + \frac{4\tilde{g}_3}{45} - \frac{3}{56}\right) + \cdots. 
\end{equation}
The ellipsis indicates corrections at higher order in power counting. Notice that the tree-level bound is indeed $\tilde{g}_4 \leq 1/2$. From this constraint alone, we see the effect that the inclusion of leading logarithms will have on the eventual region of allowed $\tilde{g}_3$ and $\tilde{g}_4$. First, there is quadratic dependence on the coupling, meaning that the region of allowed parameters will \emph{not} be convex, as it was in the case where the tree-level EFT was used. Second, the constraint no longer solely depends on $\tilde{g}_3$ and $\tilde{g}_4$ as it has residual dependence on $\lambda_{1, 0}$. Hence, we will need to evaluate these constraints at different values of $\lambda_{1, 0}$ and take a union. In practice, we will include the constraints from $\lambda_{1, 0}$ ranging from $0$ to $-1$ in steps of $10^{-1}$, since this is the region in which our EFT expansion is valid and $\lambda_{1,0} < 0$. 

One option to include more constraints would be to continue the Taylor expansion in $t$, but we immediately run into additional factors of $\log t$. To circumvent this issue, we instead use the linear program proposed in Ref.~\cite{Caron-Huot:2021rmr}, which works away from the small $t$ limit. To begin, it is helpful to take linear combinations of sum rules so that, at tree level, we remove dependence on higher powers of $t$ that would become dominant away from the small $t$ limit. As an example, for $k = 2$, define 
\begin{equation}
\mathcal{C}_{2, t}^{\text{imp}} = \mathcal{C}_{2, t} - \sum_{n = 2}^{\infty} \left(n t^{2n - 2} \mathcal{C}_{2n, 0} + t^{2n - 1} \mathcal{C}^\prime_{2n, 0}\right),
\end{equation}
where the prime indicates a derivative with respect to $t$. The resulting \textit{improved sum rule} up to order $M^{-8}$ is 
\begin{equation}
-2 \lambda_{1, 0} + 3 \lambda_{0, 1} \frac{t}{M^2} + \frac{\lambda_{1, 0}^2}{16\pi^2}\left(-\frac{7}{5} + \frac{61 t}{15 M^2} + \frac{t^2}{15 M^4} \log\frac{M^2 - t}{-t} \right) = \expval{\mathcal{C}^{\text{imp}}_{2, t}},
\end{equation}
which depends, as desired, on a finite number of tree-level couplings and where 
\begin{equation}
\mathcal{C}^{\text{imp}}_{2, t} = M^4\left[\frac{\left(2m^2 + t\right) P_j\left(1 + 2t/m^2\right)}{m^2\left(m^2 + t\right)^2} - \frac{t^2}{m^6}\left(\frac{4m^2 + 3t}{\left(m^2 + t\right)^2} + \frac{2t j\left(j + 1\right)}{m^4 - t^2}\right)\right].
\end{equation}
An alternative derivation of the improved sum rules using a different kernel was discussed in Ref.~\cite{Pasiecznik:2025eqc}. Now define a smearing function $f\left(p\right)$. If we pick $f\left(p\right)$ such that 
\begin{equation}
\label{eq:heavy side positivity}
\int_{0}^{M} \mathcal{C}_{2, -p^2}^{\text{imp}} f\left(p\right) \dd{p} \geq 0\,,
\end{equation}
for all $m \geq M$ and positive even integer $j$, then
\begin{equation}
\label{eq:IR constraints}
\hspace{-0.3cm}
-\int_{0}^{M} \left[2 \lambda_{1, 0} + 3 \lambda_{0, 1} \frac{p^2}{M^2} + \frac{\lambda_{1, 0}^2}{16\pi^2}\left(\frac{7}{5} + \frac{61 p^2}{15 M^2} - \frac{p^4}{15 M^4} \log\frac{M^2 + p^2}{p^2} \right) \right] f\left(p\right) \d p \geq 0\,. 
\end{equation}
The problem now boils down to finding the function that optimizes these bounds subject to the positivity condition in \autoref{eq:heavy side positivity}. 

\subsection{Implementation Sketch and Plot}
To implement this on a computer, there are three main steps. First, we interpret the function $f\left(p\right)$ as a collection of coefficients, 
\begin{equation}
f\left(p\right) = \sum_{n \in \left\{1/2, 3/2, \dots\right\}} a_n p^n\,, 
\end{equation}
where the inclusion of $n = 1/2$ is a necessary condition for positivity \cite[App. A]{Caron-Huot:2021rmr}. The smearing integrals can then be done exactly both on the IR and UV side of the sum rules. Next, as shown in Ref.~\cite{Caron-Huot:2021rmr}, the positivity condition in \autoref{eq:heavy side positivity} can be interpreted as a positive semidefinite constraint. In order for this positivity condition to hold, it must hold in the $m \rightarrow \infty$ region of the integral. In that region, the Legendre polynomial becomes a Bessel function, meaning the smearing of the heavy side becomes the heavy average of 
\begin{equation}
f\left(b\right) = \int_{0}^{\infty} f\left(p\right) J_0\left(p\hspace{0.0833em} b\right) \dd{p}. 
\end{equation}
In order for the heavy average to be positive, $f\left(b\right)$ must be positive. Generically (see \cite[App. A]{Caron-Huot:2021rmr}), the impact parameter transform decomposes into three pieces, depending on function $A$, $B$, and $C$, which contain the coefficients $a_n$ and are strictly powers in $b$, some of which multiply oscillatory terms,
\begin{equation}
f\left(b\right) = A\left(b\right) + B\left(b\right) \cos\left(b - \frac{3\pi}{4}\right) + C\left(b\right) \sin\left(b - \frac{3\pi}{4}\right). 
\end{equation}
A stronger condition than positivity of this function is that the following matrix is positive semi-definite: 
\begin{equation}
\label{eq:SPD condition}
\begin{pmatrix}
A\left(b\right) + B\left(b\right) & C\left(b\right) \\ C\left(b\right) & A\left(b\right) - B\left(b\right)
\end{pmatrix} \succeq 0\,.
\end{equation}
The expression for $f\left(b\right)$ is recovered in the case that the matrix is multiplied on the left and right by $\left(\cos \left(\phi/2\right), \sin\left(\phi/2\right)\right)$, for $\phi = b - 3\pi/4$. With this, we have translated the constraints from the smeared improved sum rules into a semidefinite optimization program that can be implemented in a program like \verb!SDPB! \cite{Simmons-Duffin:2015qma, Landry:2019qug}. Namely, we want to optimize the constraints in \autoref{eq:IR constraints} that depend on both the couplings and $a_n$ subject to the positive semi-definite condition in \autoref{eq:SPD condition}. 

\begin{figure}
\begin{center}
\includegraphics[scale=0.75]{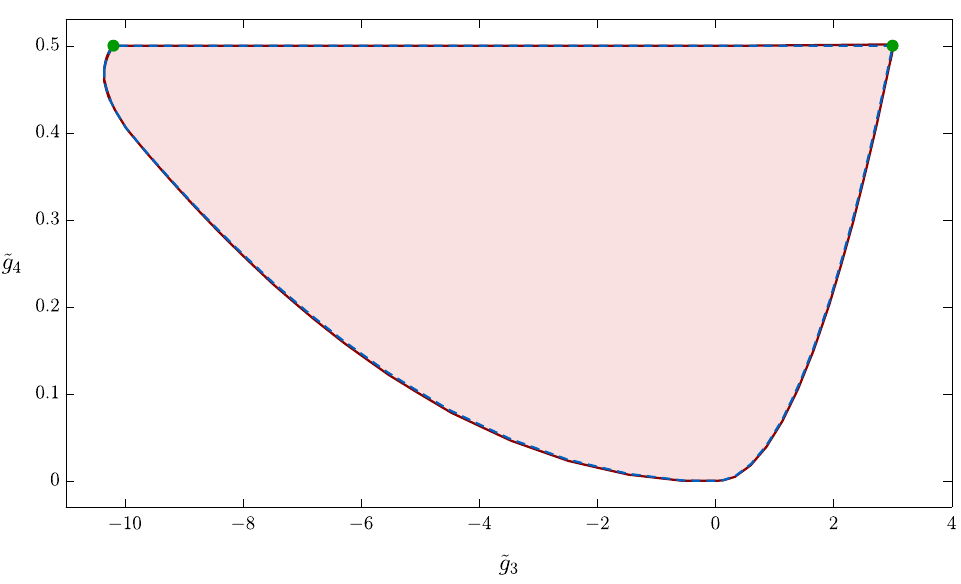} \quad \includegraphics[scale=0.75]{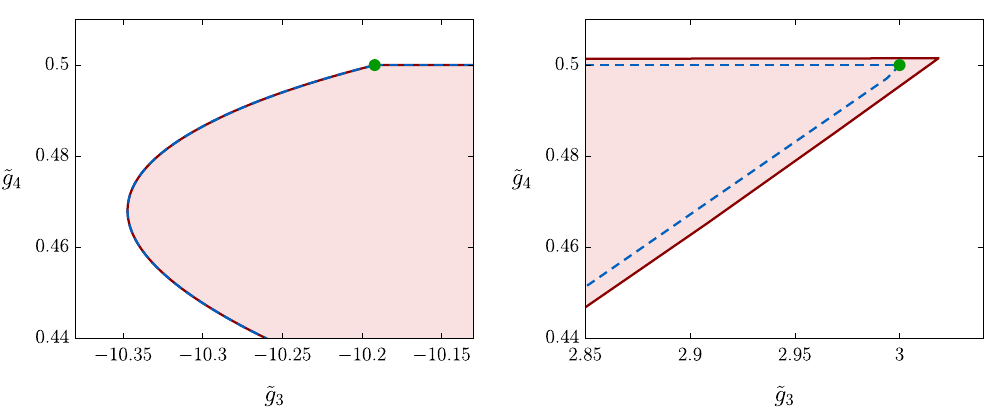}
\end{center}
\caption{\textbf{Leading Logarithm Exclusion Plot.} The top figure is the allowed region of values of $\tilde{g}_3$ and $\tilde{g}_4$ obtained from assumptions of unitarity, analyticity, and boundedness of the EFT's UV completion. In the red region, the bounds were derived using the EFT at LL order while the blue dashed line shows the bounds derived at tree level. The bottom two figures show the difference between these two regions in the top left and right regions respectively. The top left region is identical to the tree-level region as the constraints when $\lambda_{1, 0} = 0$ are the least restrictive, whereas on the right side of the plot, the constraints are least restrictive when $\lambda_{1, 0} \sim -1$. The green dots highlight known UV completions, discussed in Ref.~\cite[Sec. 5]{Caron-Huot:2020cmc}.}
\label{fig:Leading Log Exclusion Plots}
\end{figure}

To further improve bounds, we can leverage crossing symmetry in the UV. These imply that the IR side of the sum rules can equal multiple UV averages. Once the IR side is fixed to a specific UV average, the remaining UV averages can be combined into a set $\{\mathcal{X}_{k, t}\}$ of equations whose heavy average vanishes, called \textit{null constraints}, 
\begin{equation}
\expval{\mathcal{X}_{k, t}} \equiv \expval{\text{linear combination of the heavy kernels in \eqref{eq:Heavy Kernel}}} = 0\,.
\end{equation}
These can be smeared against a different set of function $h_k$ and added to the UV side in \autoref{eq:heavy side positivity} to obtain stronger constraints. Finally, we note that in implementing this in the computer program, we needed to discretize the mass $m$. While the program would then return a function that is positive on the discrete values of $m$, it may become negative at intermediate variables. We addressed this issue using the adaptive refinement procedure described in Ref.~\cite{Caron-Huot:2021rmr}.

After implementing this linear program in \verb!SDPB!, we find an allowed region of parameter space in \autoref{fig:Leading Log Exclusion Plots}, shown in red. The dashed blue line shows the exclusion plot when the EFT amplitude was its tree-level version in Ref.~\cite{Caron-Huot:2020cmc}. As expected, the correction in the tree-level region is small, since the couplings themselves are assumed to be small. Two specific portions of the region worth highlighting are the top left and top right. The top left portion of the exclusion plot exactly matches the tree-level result, meaning the inclusion of the logarithmic corrections makes that portion of the region more restrictive at a specific value of $\lambda_{1, 0}$. On the top right side, on the other hand, the logarithms make the exclusion region weaker. 

\begin{figure}
\begin{center}
\includegraphics{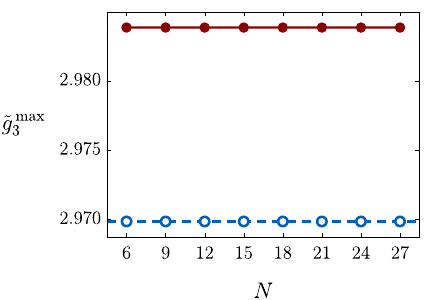} \quad \includegraphics{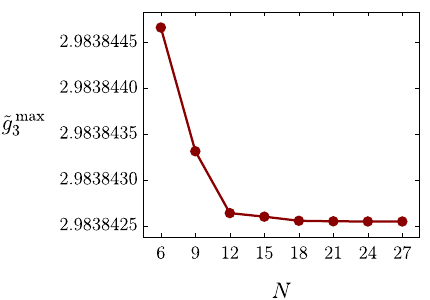}
\end{center}
\caption{\textbf{Convergence of Bound.} The left figure shows that as the number of constraints included, such as null constraints, grows, the new bound on the top right of the exclusion plot (red) does not approach the tree-level bound (blue). To ensure robustness, we show that as the number of constraints increases, the bound gets tighter, but remains different than the tree-level bound. In each case, we are plotting the maximum value of $\tilde{g}_3$ at $\tilde{g}_4 = 0.49$.}
\label{fig:Top Right Corner}
\end{figure}

The robustness against numerical instabilities of this constraint is exemplified in \autoref{fig:Top Right Corner}. As more constraints are added, enumerated by the number of smearing functions used, including null constraints, the maximum value of $\tilde{g}_3$ at fixed $\tilde{g}_4 = 0.49$ converges to a value that is different from the tree-level counterpart. 

\subsection{Relaxation of Assumptions}

We now return to our simplifying assumptions, starting with truncation at leading logarithmic order. Notice that the exclusion plots are defined specifically at $\mu = M$, near the cutoff. One might wonder then how the exclusion plots change with $\mu$. It was noticed in Ref.~\cite{Ye:2025zhs} that at one-loop order, the contributions from the $\beta$ function, i.e.,  the running of the coupling, canceled out with the effects from the logarithms present in the amplitude. In our case, this is immediate. Unitarity of the EFT is equivalent to the one-loop RGE, 
\begin{equation}
\left[\mu \partial_\mu + \beta \partial_\lambda \right]\mathcal{M}_{\text{IR}} = 0\,.
\end{equation}
In other words, taking a total derivative of the left-hand side would automatically be $0$. Therefore, the constraints are the same even at other values of the scale $\mu$ at this order. 

At SLL order, there are new contributions from the wave function anomalous dimension that would not cancel out. Therefore, starting at SLL order in this theory, the exclusion plots will also change with $\mu$ as the coupling runs. 

Next, we also assumed shift symmetry, $\lambda_{0, 0} = 0$. Including this contact term would introduce at higher loop order dependence on $\lambda_{0, 0}$ at higher powers that was not present in the tree-level sum rules. This was, however, already true for $\lambda_{2, 0}$. Therefore, we would need to also sweep order different values of $\lambda_{0, 0}$. Ultimately, we expect that if $\lambda_{0, 0}$ remains small, as is necessary for the validity of our EFT, the exclusion plots would only change minimally. The necessary arc-integrals for the non-shift-symmetric case in \autoref{eq:nssc} are also provided in \autoref{sa:Arc Integrals}. 

\section{The Non-Linear Sigma Model}
\label{s:NLSM}
The calculations we presented in \autoref{s:Unitarity Flow Equations}-\ref{s:UFEs Irrelevant} can be generalized for a wider class of scalar EFTs, such as those involving $N$ flavors. Here, we demonstrate this by computing the amplitude of the O$\left(N + 1\right)/$O$\left(N\right)$ non-linear sigma model (NLSM), a theory of a massless, shift-symmetric, scalar $\phi^i$, with $i \in \left\{1, \dots, N\right\}$, to LL and SLL order. To our knowledge, this is the first computation of the subleading logarithms to all loop and power-counting order. 

We focus on the four-particle amplitude, $\mathcal{M}_4^{ijkl}$, which carries four flavor indices. Invariance under the O$(N)$ action restricts its tensor structure to be $\delta^{ij}\delta^{kl}$, $\delta^{jk}\delta^{il}$, and $\delta^{ik}\delta^{jl}$. Crossing symmetry guarantees the amplitude is invariant under the exchange of both the flavor indices and the external momenta, relating the coefficients of these tensors to a single scalar function evaluated in each of the three four-point kinematic channels. Summing those channels over loop orders $L$, we obtain
\begin{equation}
\label{eq:TensorDecomp}
\mathcal{M}_4^{ijkl} = \sum_{L = 0}^{\infty} \left[\mathcal{M}^{\left(L\right)}\left(s; t, u\right) \delta^{ij} \delta^{kl} + \mathcal{M}^{\left(L\right)}\left(t; s, u\right) \delta^{jk} \delta^{il} + \mathcal{M}^{\left(L\right)}\left(u; s, t\right)\delta^{ik}\delta^{jl}\right],
\end{equation}
where $\mathcal{M}^{\left(L\right)}\left(s; t, u\right) = \mathcal{M}^{\left(L\right)}\left(s; u, t\right)$. The form of the unitarity equation is then adapted to account for multiple flavors. Due to shift symmetry, there is no $\lambda_{0, 0}$ contact interaction. As we can check from \autoref{sa:Int UFEs}, the contribution from the fully dressed propagator at subleading logarithmic order vanishes as $\lambda_{0, 0} \rightarrow 0$ since the integral will involve higher powers of the Mandelstam variables. Hence, we need only consider two-particle cuts involving bare propagators,   
\begin{equation}
2\, \operatorname{Im}\left[ \:\:
\begin{tikzpicture}[scale=0.6, baseline={([yshift=-0.5ex]0,0)}]
%% External legs
\draw\DressedPropagator (-1.25, 1.25) -- (-0.707*0.75, 0.707*0.75);
\draw\DressedPropagator (-1.25, -1.25) -- (-0.707*0.75, -0.707*0.75);
\draw\DressedPropagator (0.707*0.75, 0.707*0.75) -- (1.25, 1.25);
\draw\DressedPropagator (0.707*0.75, -0.707*0.75) -- (1.25, -1.25);
%% Amplitude
\filldraw[RoyalBlue!10] (0, 0) circle (0.75cm);
\draw[RoyalBlue!75!black, line width=0.3mm] (0, 0) circle (0.75cm);
\node at (0, 0) {$\mathcal{M}_4$};
%% External labels
\node[above left]  at (-1.25,  1) {$i$};
\node[below left]  at (-1.25, -1) {$j$};
\node[above right] at ( 1.25,  1) {$k$};
\node[below right] at ( 1.25, -1) {$l$};
\end{tikzpicture}
\:\: \right] = \sum_{a,b} \: \:
\begin{tikzpicture}[scale=0.6, baseline={([yshift=-0.5ex]0,0)}]
%% External legs
\draw\DressedPropagator (-1.25, 1.25) -- (-0.707*0.75, 0.707*0.75);
\draw\DressedPropagator (-1.25, -1.25) -- (-0.707*0.75, -0.707*0.75);
\draw\DressedPropagator (0.707*0.75 + 3, 0.707*0.75) -- (1.25 + 3, 1.25);
\draw\DressedPropagator (0.707*0.75 + 3, -0.707*0.75) -- (1.25 + 3, -1.25);
%% Internal legs
\draw\DressedPropagator (0.25, 0) arc(180:-180:1.25cm and 0.65cm);
%% Amplitudes
\filldraw[RoyalBlue!10] (0, 0) circle (0.75cm);
\draw[RoyalBlue!75!black, line width=0.3mm] (0, 0) circle (0.75cm);
\node at (0, 0) {$\mathcal{M}_4$};
\filldraw[RoyalBlue!10] (3, 0) circle (0.75cm);
\draw[RoyalBlue!75!black, line width=0.3mm] (3, 0) circle (0.75cm);
\node at (3, 0) {$\mathcal{M}_4^{\ast}$};
%% Cut
\filldraw[orange!10, opacity=0.4] (1.5, 1.75) rectangle (4.5, -1.75);
\draw[line width=0.5mm, dashed, orange, line cap = round] (1.5, 1.75) -- (1.5, -1.75);
%% External labels (drawn after the shading so they sit on top)
\node[above left]  at (-1.25,  1) {$i$};
\node[below left]  at (-1.25, -1) {$j$};
\node[above right] at ( 4.25,  1) {$k$};
\node[below right] at ( 4.25, -1) {$l$};
%% Internal labels
\node[above] at (1.05,  0.6) {$a$};
\node[below] at (1.05, -0.6) {$b$};
\end{tikzpicture}
\:\: + \cdots\,.
\end{equation}
Plugging in the decomposition of \autoref{eq:TensorDecomp} and matching the tensor structures, we find two independent equations,
\begin{subequations}
\begin{align}
\label{eq:Unitarity NLSM a}
\operatorname{Im} \mathcal{M}^{\left(L\right)}\left(s; t, u\right) &= \sum_{L^\prime = 0}^{L - 1} \int \bigg[\frac{N}{2}\mathcal{M}^{\left(L^\prime\right)}\left(s; t_L, u_L\right)\mathcal{M}^{\left(L - L^\prime - 1\right)}\left(s; t_R, u_R\right)^
\ast \nonumber \\
&\hspace{2cm} + \mathcal{M}^{\left(L^\prime\right)}\left(s; t_L, u_L\right) \mathcal{M}^{\left(L - L^\prime - 1\right)}\left(t_R; s, u_R\right)^\ast \nonumber \\
&\hspace{2cm} + \mathcal{M}^{\left(L^\prime\right)}\left(t_L; s, u_L\right) \mathcal{M}^{\left(L - L^\prime - 1\right)}\left(s; t_R, u_R\right)^\ast \bigg]\dd{\Phi}_2, \\
\operatorname{Im}\mathcal{M}^{\left(L\right)}\left(t; s, u\right) &= \sum_{L^\prime = 0}^{L - 1} \int \mathcal{M}^{\left(L^\prime\right)}\left(t_L; s, u_L\right) \mathcal{M}^{\left(L - L^\prime - 1\right)}\left(u_R; s, t_R\right)^\ast \dd{\Phi}_2\,,
\label{eq:Unitarity NLSM b}
\end{align}
\end{subequations}
where factor of $N$ in the first term of \autoref{eq:Unitarity NLSM a} comes from the flavor trace $\delta^{ab}\delta^{ab}$. Note that while there is a third tensor structure that we could match, this new equation would be redundant with the second equation above as a result of permutation symmetry. 

\begin{table}[t]
\centering
\small
\renewcommand{\arraystretch}{1.6}
\setlength{\tabcolsep}{4.3pt}
\begin{tabular}{@{}cccccc@{}}
\toprule
 & & \multicolumn{2}{c}{\textbf{Leading logarithms (LL)}} &\multicolumn{2}{c}{\textbf{Subleading logarithms (SLL)}}\\
\cmidrule(lr){3-4}\cmidrule(l){5-6}
$L$ & $j$ & $p_j^{(L,0)}$ & $q_j^{(L,0)}$ & $p_j^{(L,1)}$ & $q_j^{(L,1)}$\\
\midrule
$1$ & $0$& $\frac{N-2}{2}$ & $0$ & -- &--\\
 & $1$ &$N-2$ & $-\frac{1}{6}$ &-- &--\\
 &$2$ & $\frac{N-2}{2}$ & $\frac{1}{6}$ & --& --\\
\midrule
$2$ & $0$ & $-\frac{9 N^2-20 N+19}{36}$& $0$ & $-\frac{11 N-10}{108}$ & $0$\\
 &$1$ & $-\frac{9 N^2-20 N+19}{12}$ & $0$ & $-\frac{11 N-10}{36}$ & $0$\\
 &$2$ & $-\frac{9 N^2-20 N+19}{12}$& $\frac{N-3}{12}$ & $-\frac{11 N-10}{36}$ & $\frac{3 N-5}{216}$\\
 & $3$ & $-\frac{9 N^2-20 N+19}{36}$ & $-\frac{3 N+11}{72}$ & $-\frac{11 N-10}{108}$ & $-\frac{21 N-17}{432}$\\
\midrule
$3$ & $0$ & $\frac{270 N^3-885 N^2+1133 N-840}{2160}$ & $0$ & $\frac{3450 N^2-7621 N+920}{64800}$ & $0$\\
 & $1$ & $\frac{810 N^3-2655 N^2+3383 N-2500}{1620}$ & $0$ & $\frac{6900 N^2-14929 N+1505}{32400}$ & $0$\\
 & $2$ & $\frac{2430 N^3-7965 N^2+10133 N-7480}{3240}$ & $\frac{(3 N-5)^2}{3240}$ & $\frac{10350 N^2-22237 N+2090}{32400}$ & $-\frac{(3 N-5) (129 N-140)}{64800}$\\
 & $3$& $\frac{810 N^3-2655 N^2+3383 N-2500}{1620}$ & $-\frac{234 N^2-813 N+1201}{6480}$ & $\frac{6900 N^2-14929 N+1505}{32400}$ & $-\frac{1179 N^2-1668 N+1636}{64800}$\\
 &$4$ & $\frac{270 N^3-885 N^2+1133 N-840}{2160}$ & $\frac{3 N^2+11 N-7}{270}$ & $\frac{3450 N^2-7621 N+920}{64800}$ & $\frac{2304 N^2-1617 N+1439}{129600}$\\
\bottomrule
\end{tabular}
\caption{Here, we collect all the coefficients of the leading and subleading logarithms of the four-particle amplitude in the NLSM, as computed through unitarity. Note that the subleading coefficients $p_j^{(L,1)}$, $q_j^{(L,1)}$ start at $L=2$. For concreteness, we selected the on-shell scheme.}
\label{tab:NLSM_logs}
\end{table}

When the scales become largely separated, the individual flavor-ordered amplitudes admit an additional decomposition in terms of logarithms, 
\begin{equation}
\mathcal{M}^{\left(L\right)}\left(s; t, u\right) = \sum_{k = 0}^{L} \mathcal{M}^{\left(L, k\right)}\left(s; t, u\right)\,.
\end{equation}
At leading and subleading logarithmic order, $k = 0$ and $k = 1$, the amplitude obeys the Steinmann-like constraints reviewed in \autoref{a:Steinmann-like Constraints}, meaning these amplitudes become
\begin{equation}
\mathcal{M}^{(L,k)} = \frac{F^{-2(L+1)}}{(16\pi^2)^L}\left[P^{(L,k)}(t,u)\log^{L-k}\frac{\mu^2}{-s} + \left[Q^{(L,k)}(t,u)\log^{L-k}\frac{\mu^2}{-t}+(t\leftrightarrow u)\right]\right]\,,
\end{equation}
where $F$ is the equivalent of the pion decay constant, defined by the tree-level ($L=0$) amplitude,
\begin{equation}
\M^{\text{tree}}\left(s; t, u\right) = \frac{s}{F^2},
\end{equation}
and the coefficients of the logarithms are polynomials in $t$ and $u$,
\begin{equation}
\label{eq:Unitarity NLSM}
P^{\left(L, k\right)}\left(t, u\right) = \sum_{j = 0}^{L + 1} p_j^{\left(L, k\right)} t^j u^{L + 1 - j}, \qquad
Q^{\left(L, k\right)}\left(t, u\right) = \sum_{j = 0}^{L + 1} q_j^{\left(L, k\right)} t^j u^{L + 1 - j}\,.
\end{equation}
Note that we can remove $s$ using the on-shell condition. 

Using the consequences of the unitarity equation in \autoref{eq:Unitarity NLSM}, we can match powers in logarithms and coefficients of polynomials in $t$ and $u$ and find both the leading ($k = 0$) and subleading ($k = 1$) coefficients $p_j^{\left(L, k\right)}$ and $q_j^{\left(L, k\right)}$. We display the first few results in \autoref{tab:NLSM_logs}. The remaining are available in the auxiliary file \textsc{Mathematica} notebook. 

We check, upon projecting the result onto the partial wave basis that these results agree with those presented in Ref.~\cite{Koschinski:2010mr}. Since the comparison in the partial wave basis only checks particular combinations of $P$ and $Q$, we additionally checked that our results agree with explicit low-order loop computations, e.g., the chiral limit of Ref.~\cite{Gasser:1983yg} and Ref.~\cite{Bijnens:1997vq} at $N = 3$. We also check that the $N = 1$ results are consistent with what was computed in the case of a single scalar and that in the large $N$ limit, we recover the known large $N$ amplitude, such as in Ref.~\cite{Henning:2022xlj}.

\section{Discussion and Outlook}
\label{s:Discussion}

In this paper, we sharpen and extend the observation made in Refs.~\cite{Chavda:2025aqm, Chavda:2025awr}, that the leading and subleading logarithms of the scattering amplitude, normally computed from the RG functions, can instead be computed from unitarity. In particular, we demonstrate that the unitarity equation can be mapped to a set of coupled nonlinear differential equations for $n$-particle amplitudes, called the UFEs. The phase space integrals then give the numerical coefficients in those differential equations. We then use the UFEs to derive the RGEs, which encode the theory's RG flow. 

With explicit solutions to the UFEs in hand, we build on existing results in several practical ways. First, we use the program developed in Ref.~\cite{Caron-Huot:2021rmr} to find a region of allowed low-energy couplings for a shift-symmetric scalar through LL order, though the extension to non-shift-symmetric theories is straightforward (see \autoref{a:Integral Identities}). Two consequences we find are that the region of allowed low-energy couplings becomes non-convex and that at LL order, the region of allowed couplings does not change with the scale at which they are defined, $\mu$. Second, we extend the computation in Ref.~\cite{Koschinski:2010mr} of leading logarithms at all loop and power-counting orders for the NLSM to SLL order. 

The UFEs also hold promise as an alternative to the RGEs, since the coefficients in the equation can be derived from on-shell cuts and are scheme-independent. As a result, it is important to relax the assumptions used in this work and examine how they affect the relationship between the UFEs and the RGEs. With applications to theories such as QCD in mind, it would be interesting to explore incorporating mass renormalization and IR divergences into the analysis. In these directions, generalized cuts \cite{Bern:1994cg} of massive tadpole diagrams or the incorporation of rapidity logarithms \cite{Chiu:2011qc} may prove relevant. It would also be useful to extrapolate these equations to higher orders. Although the phase space integrals would become increasingly difficult, we can leverage already existing results, e.g., for $\lambda \phi^4$ theory up to seven loops \cite{Schnetz:2022nsc}.

Alternatively, it may be worthwhile to explore more general derivations of the RGEs from unitarity that may easily lend themselves to these more general theories. For example, the unitarity equation can be seen as a consequence of a combinatorial identity on local operators \cite{Britto:2024mna}. It would be interesting to see whether we could derive RG flow from this identity, perhaps making use of the flow relations in Ref.~\cite{Holland:2014ifa}. 

Even with the solutions to the UFEs in hand, there are further steps toward better understanding the relationship between UV unitarity, which places numerical bounds on EFT coefficients, and running. For example, the amplitudes we derive start from a fixed angle approximation. It may be worth exploring the use of fixed angle dispersion relations as a method of imposing constraints on EFT coefficients, such as what was explored in Ref.~\cite{DeAngelis:2023bmd}. We leave these interesting questions for future work.

\acknowledgments

We thank Roger Morales, Celina Pasiecznik, and Julia Pasiecznik for helpful discussions. N.W.A., M.G., and S.M. are supported by the U.S. Department of Energy, Office of Science, under Award Number DE-SC0011941. D.M. is supported by the US Department of Energy under award number DE-SC0024224, the Sloan Foundation, and the Mani L. Bhaumik Institute for Theoretical Physics. J.S. is supported by funds provided by the Center for Particle Cosmology at the University of Pennsylvania. Claude was used to assist in verifying results, preparing figures, and coding our semi-definite programming problems. 

\appendix

\section{Integral Identities}
\label{a:Integral Identities}
This appendix collects the integration formulas needed for the two applications of unitarity in the main text. Phase space integrals evaluate the cuts entering the UFEs, while arc integrals convert the resulting EFT amplitudes into the low-energy side of the dispersive sum rules.

\subsection{Phase Space Integrals}
\label{sa:Phase Space Integrals}

\textbf{Two-particle Cut Identities.} At LL order, the two-particle phase space integrals contain products of polynomial terms from the amplitudes on either side, left (L) and right (R), of the cut. At SLL order, we also need integrals in which the same polynomial product is multiplied by $\log[1/\sin^2(\theta/2)]$ coming from logarithms of $-t_L/s=\sin^2(\theta/2)$, where the angle $\theta$ is the scattering angle on the left side of the cut. We denote the integral without this factor by $r=0$ and the integral with this factor by $r=1$ as follows:
\begin{equation}
\label{eq:2cut}
\mathcal{I}^{(2,r)}_{\{k_L\},\{k_R\}}= \frac{1}{M^{2n}}\int \mathcal{P}_L\mathcal{P}_R \left[-\log{\sin^2(\theta/2)}\right]^r\dd{\Phi}_2, \qquad r\in\{0,1\}\,,
\end{equation}
where 
\begin{equation}
\label{eq:Phi2}
\dd{\Phi}_2\equiv\frac{1}{2!}(2\pi)^4 \delta^{(4)}(\ell_1+\ell_2-p)\frac{\d^3 \boldsymbol{\ell}_1}{(2\pi)^3 2\omega_1} \frac{\d^3 \boldsymbol{\ell}_2}{(2\pi)^3 2\omega_2}\,,
\end{equation}
$\mathcal{P}_A\equiv s_A^{k_A^{(1)}}t_A^{k_A^{(2)}}u_A^{k_A^{(3)}}$, with $k_A^{(1)}\geq 0$ for $A=L,R$, and $n\equiv\sum_{i=1}^{3}(k_L^{(i)}+k_R^{(i)})$. 

For fixed $\{k_L\}$ and $\{k_R\}$, the $r=0$ and $r=1$ integrals expand in the same external monomials $s^{n-p-q}t^pu^q$, namely
\begin{equation}
\label{eq:2cutval}
\mathcal{I}^{(2,r)}_{\{k_L\},\{k_R\}}=\frac{(-1)^{n-k_L^{(1)}{-}k_R^{(1)}}}{16\pi M^{2n}} \sum_{\substack{p,q\geq0\\p{+}q\leq K_R}} \frac{(-1)^q\binom{p{+}q}{p}^{\!2}}{2(p{+}q)+1}C_{p{+}q}^{(k_L^{(2)},k_L^{(3)};r)} c_{p+q}^{(k_R^{(2)},k_R^{(3)})}\,s^{n-p-q}t^pu^q\,,
\end{equation}
where $K_R\equiv k_R^{(2)} + k_R^{(3)}$. Defining $C_\ell^{(a,b;0)}=c_\ell^{(a,b)}$ and $C_\ell^{(a,b;1)}=d_\ell^{(a,b)}$, their coefficients on the left contain
\begin{equation}
\label{eq:cmom}
c_{\ell}^{\left(a, b\right)} = \frac{\left(2\ell+ 1\right) a!b!}{\left(a + b + \ell + 1\right)!}\sum_{j = \operatorname{max}\left(0,\ell-b\right)}^{\operatorname{min}\left(\ell, a\right)} \frac{\left(-1\right)^j \left(a + \ell -j\right)!\left(b + j\right)!}{j!\left(\ell - j\right)!\left(a -j\right)!\left(b-\ell+j\right)!}\,,
\end{equation}
for $r=0$ and
\begin{equation}
\label{eq:dmom}
d_\ell^{\left(a, b\right)} = \left(2\ell + 1\right)\sum_{k = 0}^{\ell} \left(-1\right)^k \binom{\ell}{k} \binom{\ell +k}{k} \frac{\left(a+k\right)! b!}{\left(a+ b +k + 1\right)!}\left[H_{a +b +k+1} - H_{a + k}\right]\,,
\end{equation}
for $r=1$, where $H_m=\sum_{j=1}^{m}j^{-1}$ is a harmonic number, with $H_0\equiv 0$.

\textbf{Three-particle Cut Identities.} The two-particle amplitude instead receives its first nonzero discontinuity from cutting a three-particle intermediate state, as shown in \autoref{eq:Marginal M2 Unitarity}. Its polynomial cut integrals reduce to
\begin{equation}
\label{eq:Three Cut}
\mathcal{I}^{\left(3\right)}_{k_1 k_2 k_3} = \int s_L^{k_1} t_L^{k_2} u_L^{k_3} \dd{\Phi}_3\,,
\end{equation}
where, analogously to \autoref{eq:Phi2},
\begin{equation}
\d{\Phi_3}\equiv \frac{1}{3!}(2\pi)^4\delta^4(\ell_1+\ell_2+\ell_3-p)\frac{\dd[3]{\vb*{\ell}_1}}{\left(2\pi\right)^3 2\omega_1} \frac{\dd[3]{\vb*{\ell}_2}}{\left(2\pi\right)^3 2\omega_2} \frac{\dd[3]{\vb*{\ell}_3}}{\left(2\pi\right)^3 2\omega_3}\,.
\label{eq:Phi3}
\end{equation}
Writing $p$ for the total timelike momentum through the cut, the massless three-body phase space integral gives
\begin{equation}
\label{eq:3cutval}
\mathcal{I}^{\left(3\right)}_{k_1 k_2k_3} = \frac{\pi}{3\left(16\pi^2\right)^2} \frac{\Gamma\left(k_1+ 1\right)\Gamma\left(k_2+1\right)\Gamma\left(k_3 + 1\right)}{\Gamma\left(k_1 +k_2+k_3 + 3\right)}\left(-p^2\right)^{k_1 +k_2 + k_3 +1}\,.
\end{equation}
Note that, by momentum conservation, the Mandelstam variables from the right amplitude are the same as those from the left amplitude and hence \autoref{eq:dmom} is the most general three-particle phase space integral we need.

\subsection{Phase Space Integrals with IR Cutoff}
\label{sa:Int UFEs}

\paragraph{Subtlety at the boundary.} Throughout the main text and \autoref{sa:Phase Space Integrals}, we compute the unitarity cuts by integrating over the full phase space. In doing so, we skipped over a subtlety in the forward region where the scale separation behind \autoref{eq:Marginal M4 z-bar Expansions} fails. To see why this subtlety is harmless within the approximations we make here, we present an explicit example to illustrate the argument, which generalizes to all the phase-space integrals encountered in this paper (see, in particular, the discussion around \autoref{eq:Marginal M4 Cut SL 2 I3Delta} below).

For illustrative purposes, we consider the simplest example of the $t_L$-channel term of the LL subamplitude $\Gfour_0(\z{t_L})$ in \autoref{eq:Marginal M4 Ansatz Generating Functions}. Here, the amplitudes inside the cuts (see e.g., \autoref{eq:Marginal M4 Cut LL 1}) are evaluated at $-t_L=s\sin^2(\theta/2)$ and, technically, we should thus only integrate over $-t_L>\Delta$, where $\Delta$ is an auxiliary IR cutoff with $\mu^2\ll\Delta\ll s$, and similarly near $u_L=0$. Concretely, our goal is to argue that we could have started with $\Delta=0$. 

Introducing the shorthand $x\equiv \sin^2(\theta/2)=-t_L/s$, we can write $\z{t_L}=\zb{s}+\frac{\lambda}{16\pi^2}\log x$ and expanding around $\zb{s}$ using
\begin{equation}
\int_{\Delta/s}^1\log^kx \dd{x}=(-1)^kk!+\order{\tfrac{\Delta}{s}\log^k\tfrac{s}{\Delta}}\,,
\end{equation}
we get that 
\begin{equation}
16\pi\int_{-t_L>\Delta}\Gfour_0(\z{t_L})\dd{\Phi}_2
=\Gfour_0(\zb{s})-\frac{\lambda}{16\pi^2}\Gfour_0'(\zb{s})+\order*{\lambda^2,\tfrac{\Delta}{s}}\,,
\end{equation}
so that each power of $\log x$ integrates to a power of $\lambda$ without a large logarithm. 

In contrast, in the forward region, $x<\Delta/s$, the integrand grows at most like a power of $\log x$, its contribution being bounded by 
\begin{equation}
	\int_0^{\Delta/s}|\log x|^k\dd{x}=\order{\tfrac{\Delta}{s}\log^k\tfrac{s}{\Delta}}\,.
\end{equation}
Since $\Delta\ll s$, we see that this is a power correction we are free to neglect, as we do with corrections in $\mu^2/s$ throughout.

\paragraph{An example from the main text.}
Here we calculate the $\mathcal{J}$ term of \autoref{eq:Marginal M4 Cut SL 2} the main text.
From the SLL order contributions of $\rho$ in \autoref{eq:Spectral Density Expansion}, that is
\begin{equation}
    \label{eq:Marginal M4 Cut SL 2 I3}
    \mathcal{J} = -\begin{multlined}[t]
        \int \left(\delta(\KLm^2_1)\Re \Gtwo_1(\z{-\KLm_1^2}) - \frac{1}{\pi}\mathcal{P}\left(\frac{1}{\KLm^2_1}\right)\Im \Gtwo_1(\z{-\KLm_1^2})\right)\delta(\KLm^2_2) \\
        + \delta(\KLm^2_1)\left(\delta(\KLm^2_2)\Re \Gtwo_1(\z{-\KLm_2^2}) - \frac{1}{\pi}\mathcal{P}\left(\frac{1}{\KLm^2_2}\right)\Im \Gtwo_1(\z{-\KLm_2^2})\right) \dd{\Phi_2}\dd{\KLm^2_2}\dd{\KLm^2_1}\,.
    \end{multlined}
\end{equation}
Here, the real variable $\zb{-\KLm_i^2}$ is defined according to \autoref{eq:Marginal M2 z Def} with $q^2=-\KLm_i^2$.

Recall that the spectral density expansion in \autoref{eq:Spectral Density Expansion} is valid only under the large scale separation assumption $\KLm^2_1,\KLm^2_2 \gg \mu^2$. As suggested in the beginning of this subsection, we introduce an IR-like cutoff, $\Delta$ such that $\mu^2 \ll \Delta \ll s$, to the mass integrals whose integrands should only be valid in that region. In particular, we keep $\int_0^{\infty}\delta(\KLm^2)\dd{\KLm^2} = 1$ and $\int_{\Delta}^{\infty}\delta(\KLm^2)\Re \Gtwo_1(\zb{\KLm})\dd{\KLm^2} = 0$, since $\delta(\KLm^2)$ has no support on the integration domain of the latter.
The remaining two terms of \autoref{eq:Marginal M4 Cut SL 2 I3} give
\begin{equation}
    \label{eq:Marginal M4 Cut SL 2 I3Delta}
    \mathcal{J}_{\Delta} \equiv \begin{multlined}[t]
        \frac{1}{\pi}\sum_{i=1}^2
\int_{\Delta}^{\infty}\left(\int\dd{\Phi_2}\right)\Im\Gtwo_1(\z{-\KLm_i^2})\dd{\log(\KLm^2_i)}\,,
    \end{multlined}
\end{equation}
where the two-particle phase space volume in \eqref{eq:Phi2} to calculate now is massive. In the rest frame $p=(\sqrt{s},\mathbf{0})$, the spatial delta function sets $\boldsymbol{\ell}_2=-\boldsymbol{\ell}_1$ and the energies reduce to $\omega_1=\sqrt{|\boldsymbol{\ell}_1|^2+\KLm^2}$ and $\omega_2=|\boldsymbol{\ell}_1|$. Performing the solid-angle integral gives $4\pi$, leaving
\begin{equation}
\Phi_2 =\frac{1}{8\pi}\int_0^\infty \d |\boldsymbol{\ell}_1| \frac{|\boldsymbol{\ell}_1|}{\sqrt{|\boldsymbol{\ell}_1|^2+\KLm^2}} \delta\!\left(\sqrt{|\boldsymbol{\ell}_1|^2+\KLm^2}+|\boldsymbol{\ell}_1|-\sqrt{s}\right)\,,
\end{equation}
which evaluates to $\Phi_2 = (1/16\pi)(1-\KLm^2/s)\Step(s-\KLm^2)$. We then get
\begin{equation}
    \label{eq:Marginal M4 Cut SL 2 I3Delta 2}
    \mathcal{J}_{\Delta} = \frac{2}{16\pi^2} \int_{\Delta}^s \left(1 - \frac{\KLm^2}{s}\right)\Im\Gtwo_1(\z{\KLm}) \dd{\log(\KLm^2)}\,.
\end{equation}
Expanding $\Gtwo_1(\z{\KLm})$ around $\zb{\KLm}$, gives $\Im\Gtwo_1(\z{\KLm}) = -(\lambda/16\pi)\Gtwo_1^\prime(\zb{\KLm}) + \order{\lambda^2}$ before applying the change of variables $\KLm^2 = \mu^2\e^{\frac{16\pi^2}{\lambda}\zb{\KLm}}$ with $\mu^2 \ll s$, the integrand in \autoref{eq:Marginal M4 Cut SL 2 I3Delta 2} becomes a total derivative $\Gtwo_1'$, and the integral immediately evaluates to
\begin{equation}
    \label{eq:Marginal M4 Cut SL 2 I3Delta 3}
    \mathcal{J}_{\Delta} = -\frac{1}{16\pi^2}2\pi\left(\Gtwo_1(\zb{s}) - \Gtwo_1(\zb{\Delta})\right) + \order{\lambda}\,,
\end{equation}
where $\zb{\Delta}$ is also defined according to \autoref{eq:Marginal M2 z Def} and thus real. We can further expand $\Gtwo_1(\zb{\Delta}) = \Gtwo_1(0) - (\lambda/16\pi^2)\log(\mu^2/\Delta) \Gtwo_1^\prime(0) + \order{\lambda^2}$ and, since $\mu^2 \ll \Delta \ll s$, we have that the $\lambda\log(\mu^2/\Delta)$ term is subleading log order.
So for $\mu^2 \ll \Delta \ll s$, we can drop the $\Delta$-dependence of \autoref{eq:Marginal M4 Cut SL 2 I3Delta 3} to finally get
\begin{equation}
    \label{eq:Marginal M4 Cut SL 2 I3 Simplified App}
    \mathcal{J} = -\frac{1}{16\pi^2}2\pi\left(\Gtwo_1(\zb{s}) - \Gtwo_1(0)\right) + \order{\lambda}\,,
\end{equation}
as quoted in the main text in \autoref{eq:Marginal M4 G1 ODE}.

\subsection{Arc Integrals for the Sum Rules}
\label{sa:Arc Integrals}

In \autoref{s:Implications of UV Unitarity}, there is one non-trivial integral family that needs to be computed, namely the one spanning the left-hand side of \eqref{eq:Deformed
Relationship}
\begin{equation}
\oint\limits_{\abs{s}\approx M^2}\mathcal{I}_{X}^{(\alpha,\beta)}\equiv\oint\limits_{\abs{s}\approx M^2}\frac{w_X^{\alpha}\log^{\beta}(w_X^{-1})}{s^{n_1}\left(s + t\right)^{n_2}}
 \frac{\dd{s}}{2\pi i} \quad \text{where} \quad w_X^{-1} = 1 + \frac{3\lambda_{0, 0}}{32\pi^2}\log\left(\frac{\mu^2}{-X}\right)\,,
 \label{eq:defCI}
\end{equation}
for $X\in\{s,t,u\}$. Note that evaluating \autoref{eq:defCI}, with arbitrary $\alpha$ and $\beta$ parameters, is sufficient for both $\mathcal{M}_{\text{IR}}$ in the shift-symmetric (see \autoref{eq:ssc}) \emph{and} the (more general) non-shift-symmetric case, which we quote here to power-counting order $M^{-8}$:
\begin{equation}
\begin{aligned}
    \mathcal{M}_{\text{EFT}}\left(s, t\right) &= -\frac{\lambda_{0, 0}}{3}w_s - \lambda_{1, 0}w_s^{10/9}\frac{s^2}{M^4}- \lambda_{0, 1}w_s^{1/3}\frac{s^3}{M^6} - 2\lambda_{2, 0} w_s^{14/15}\frac{s^4}{M^8} \\
    &\quad - \frac{\lambda_{1, 0}^2}{\lambda_{0, 0}} \frac{42}{13}\left(w^{11/9}_s - w^{14/15}_s\right)\frac{s^4}{M^8} + \frac{2\lambda_{1, 0}^2}{55\lambda_{0, 0}}w_s^{11/9} \frac{s^2 t u}{M^8} +\text{perms}\,.
    \label{eq:nssc}
\end{aligned}
\end{equation}
Using the Schwinger parameterization trick on $w_s^{\alpha}$ introduces an integral over an intermediate variable $x$, but it makes it possible, after parameterizing $s=M^{2}\e^{i\theta}$ with $\theta\in(-\pi,\pi)$, to perform the contour integral in $s$. After this is done, we recognize the subtraction of two hypergeometric functions in the integrand with different phases:
\begin{align}
    &\hspace{-0.4cm}
    \oint\limits_{\abs{s}\approx M^2}\mathcal{I}_{s}^{(\alpha,\beta)}=\frac{(-1)^{\beta{+}1}(M^{2})^{1{-}n}}{\Gamma(\alpha)}\int_{0}^{\infty}\mathrm{d}x\;\frac{x^{\alpha{-}1}\text{e}^{x(b\Lambda_{0}-1)}}{n{-}1{-}bx}
 \left[\left(\frac{x^{\alpha{-}1}}{\Gamma(\alpha)}\right)^{-1}\left(\frac{\partial}{\partial\alpha}\right)^\beta\frac{x^{\alpha-1}}{\Gamma(\alpha)}\right]
 \label{eq:int1}
 \\&\times \bigg[\frac{\sin(\pi bx)}{\pi}\,{}_2F_1\big(n_{2},\,n-1-bx,\,n-bx,\,\xi\big)+\frac{\sin(\pi n)}{\pi}\,{}_2F_1\big(n_{2},\,n-1-bx\,,n-bx,\,-\xi\big)\bigg]\,. \notag
\end{align}
Above, we used the shorthands 
\begin{equation}
b \equiv \frac{3\lambda_{0, 0}}{32\pi^2}\,, \quad n \equiv n_1 + n_2\,, \quad \xi \equiv -\frac{t}{M^2}\,, \quad \text{and} \quad \Lambda_X \equiv \log \frac{M^2 + X}{\mu^2}\,.
\end{equation}
We also assumed that $\text{Re}(\alpha)>0$, $\beta\in \mathbb{Z}_{\geq 0}$, $|\xi|<1 $ and $\text{Re}(1-b\Lambda_{0})>0$ for the integral to converge. The operator in square bracket serves as a generator for the cases where $\alpha-1,\beta\neq 0$.

We can explicitly check (e.g., numerically or using a version of the method of regions) that, after rewriting $s^{-n_1}(s+t)^{-n_2}=s^{-n}(1-\xi M^2/s)^{-n_2}$ in \autoref{eq:int1}, the operation of expanding the integrand in $\xi$ commutes with integration. Hence, to evaluate the integral as an infinite sum in $\xi$, it will be sufficient to know its leading order term and obtain subleading terms through derivatives. The leading order term evaluates to
\begin{align}
\oint\limits_{\abs{s} \approx M^2} \mathcal{I}_{s}^{\left(\alpha, \beta\right)} & = \! \left(-\pdv{\alpha}\right)^{\beta}\left\{\frac{\left(M^2\right)^{1 - n}}{\pi b\left(\alpha - 1\right)}\left[\sin\left(\pi n\right) \mathcal{F}\left(\alpha, b, \Lambda_0\right) \! - \! \operatorname{Im}\mathcal{F}\left(\alpha, b, \Lambda_0 - i\pi\right)\right]\right\} + \order*{\xi}\,,\notag
\\
& \text{where} \qquad \mathcal{F}(\alpha,b,\ell)\equiv (1-b\ell)^{1-\alpha}{}_1F_1\Big(1,\,2-\alpha\,,-\frac{(n-1)(1-b\ell)}{b}\Big)\,.
\label{eq:int2}
\end{align}
Note that we can also write the (confluent) hypergeometric function, 
\begin{equation}
{}_1F_1(1,X,Y)=\text{e}^{Y}Y^{1-X}(X-1)[\Gamma(X-1)-\Gamma(X-1,Y)]\,,
\end{equation}
in terms of the incomplete gamma function. From this representation, it is also not hard to see that the pole at $\alpha=1$ cancels with the numerator. The $u$-channel analog, $\mathcal{I}_{u}^{(\alpha,\beta)}\equiv\mathcal{I}_{s}^{(\alpha,\beta)}|_{\log(\mu^2/-s)\to\log(\mu^2/-u)}$, yields the same results in \autoref{eq:int1} and \autoref{eq:int2}, but with the simultaneous maps $n_1 \leftrightarrow n_2$, $M^2\mapsto M^2-t$ and $\xi\mapsto \xi/(1+\xi)$.

The full $\xi$-expansions for the $X\in\{s,t,u\}$ integrals are thus, respectively, given by
\begin{equation}
  \begin{split}
   &\hspace{-0.6cm}
   \oint\limits_{|s|\approx M^2}\!\!\!\!\!\mathcal I_X^{(\alpha,\beta)}
   =
    \begin{sqcases}
    \displaystyle
    \left(-\partial_\alpha\right)^\beta
   \Bigg[\frac{(M^2)^{1-n}}{\pi b(\alpha-1)}
   \sum_{k=0}^{\infty}\frac{(n_2)_k}{k!}\xi^k\mathscr{F}_{k,n}(\alpha,b,\Lambda_{0})
   \Bigg]\,,
    \\
    \displaystyle
    \delta_{n,1}\,w_t^{\alpha}\log^\beta w_t^{-1}\,,
    \\
    \displaystyle
  (-1)^{1-n}\left(-\partial_\alpha\right)^\beta
   \Bigg[\frac{(M^2-t)^{1-n}}{\pi b(\alpha-1)}
   \sum_{k=0}^{\infty}\frac{(n_1)_k}{k!}\left(\frac{\xi}{1+\xi}\right)^k
   \mathscr{F}_{k,n}(\alpha,b,\Lambda_{-t})
   \Bigg]\,,
    \end{sqcases}
    \end{split}
    \end{equation}
where $(a)_k$ is the standard Pochhammer symbol and
\begin{equation}
      \mathscr{F}_{k,n}(\alpha,b,\ell)\equiv(-1)^k\sin(\pi n)\mathcal F_k(\alpha,b,\ell)-\text{Im}[\mathcal F_k(\alpha,b,\ell- i\pi)]\,,
\end{equation}
with $\mathcal F_k(\alpha,b,\ell)\equiv(1-b\ell)^{1-\alpha}\, {}_1F_1\left(1, 2-\alpha, -\frac{(n+k-1)(1-b\ell)}{b}\right)$. In particular, $\mathcal{F}$ in \autoref{eq:int2} is just $\mathcal{F}_0$. 

Note that for the $t$-channel integral, for $n_1,n_2\geq1$ and $|t|<M^2$ (i.e., $|\xi|<1$), the contour encloses both poles at $s=0$ and $s=-t$. Their residues cancel, and hence the $t$-channel contribution vanishes. When $n=n_1+n_2=1$, only one of these poles is present, and the integral instead gives $w_t^\alpha \log^\beta w_t^{-1}$. For $n\geq2$, a nonzero result can arise only if the contour encloses one of the two poles but not the other.

\section{Steinmann-like Constraints and Reality of the Coefficients}
\label{a:Steinmann-like Constraints}

In this appendix, we justify the reduction of the general parameterization in \autoref{eq:Marginal M4 Proto-ansatz} to the sum over channels in \autoref{eq:Marginal M4 Ansatz Coefficients}, with real coefficients, through SLL order. For the reader's convenience, we reproduce \autoref{eq:Marginal M4 Proto-ansatz} here:
\begin{equation}
\label{eq:M4_appendix_B}
\hspace{-0.3cm}
\M_4(s,t,u) = -\lambda\sum_{L = 0}^{\infty}
\left(\frac{-\lambda}{16\pi^2}\right)^L \M_4^{(L)}\,,
\end{equation}
where
\begin{equation}
\label{eq:M4_proto_ansatz_appendix_B}
\M_4^{(L)} \equiv \sum_{0\leq J\leq L} m_{L|J} \log^{j_1}\left(\frac{\mu^2}{-s}\right)\log^{j_2}\left(\frac{\mu^2}{-t}\right)\log^{j_3}\left(\frac{\mu^2}{-u}\right)\,,
\end{equation}
with $J\equiv j_1+j_2+j_3$. 
To make the expressions more compact in this appendix, we use the shorthands $m_{L|J}\equiv m_{L,\{j_1,j_2,j_3\}}$, which are possibly complex numbers through SLL order. For the same reason, we also define $l \equiv \log(\mu^2/s)$ and parameterize the scattering angle by $v \equiv -t/s$, so that $-u/s = 1-v$ and $0<v<1$. In the physical region of the $s$-channel, $s>0$ and $-s<t,u<0$, so that
\begin{equation}
\label{eq:Steinmann Physical Logs}
\log\left(\frac{\mu^2}{-s}\right) = l + i\pi\,, \qquad
\log\left(\frac{\mu^2}{-t}\right) = l - \log v\,, \qquad
\log\left(\frac{\mu^2}{-u}\right) = l - \log(1-v)\,,
\end{equation}
where only the $s$-channel logarithm is complex.

Hermitian analyticity (see e.g.,~\cite{Eden:1966dnq}) states that the amplitude on the lower side of the $s$-channel cut is the complex conjugate of the amplitude on the upper side, at fixed real $t$,
\begin{equation}
\label{eq:HermitianAnalyticity}
\mathcal{M}_{4}(s-i\varepsilon,t)=[\mathcal{M}_{4}(s+i\varepsilon,t)]^{*}\,.
\end{equation}
This property was used implicitly throughout the main text: in evaluating the left-hand side of \autoref{eq:Unitarity}, we computed $\operatorname{Im}\mathcal{M}_4$ as the discontinuity across the $s$-channel cut of a single analytic function, described by the same coefficients on both sides. For massless kinematics there is no region in which $s$, $t$ and $u$ are all negative, so \autoref{eq:HermitianAnalyticity} cannot be obtained from the reality of the amplitude in a Euclidean region; we take it as an assumption, which holds order by order in perturbation theory with real couplings. Inserting \autoref{eq:M4_appendix_B} into \autoref{eq:HermitianAnalyticity} and rearranging gives
\begin{equation}
\label{eq:Reality Condition}
\sum_{0\leq J \leq L}\left[m_{L|J} - m^\ast_{L|J}\right](l - i\pi)^{j_1}(l - \log v)^{j_2}(l - \log(1-v))^{j_3} 
= 0\,,
\end{equation}
for all $l$ and $v$. Since $l$, $\log v$ and $\log(1-v)$ are algebraically independent, the functions multiplying the square brackets in \autoref{eq:Reality Condition} are linearly independent, so \autoref{eq:HermitianAnalyticity} is equivalent to the reality condition
\begin{equation}
\label{eq:Reality}
 m_{L|J}\in\mathbb{R}\,,
\end{equation}
for every coefficient in \autoref{eq:M4_appendix_B}. Starting at SSLL order, this argument is complicated by the fact that the $m$ coefficients begin to have $v$-dependence, hence we only claim reality up to SLL order. 

In gapped theories with stable asymptotic states, the double discontinuity in partially overlapping channels vanishes in physical kinematics, a result known as the Steinmann relations \cite{Steinmann1960a,Steinmann1960b}. They are not applicable to massless theories, for which there are known violations (see e.g., \cite{Britto:2024mna}). Nevertheless, we now show instead that unitarity implies, through SLL order, that the amplitude contains no mixed-channel logarithms \cite{Chavda:2025awr}, reminiscent of the Steinmann relations. Furthermore, we show that the reality property of \autoref{eq:Reality} carries over to the coefficients in the resulting channel-sum reparameterization.

We first consider the left-hand side of the unitarity equation and take the imaginary part of \autoref{eq:M4_proto_ansatz_appendix_B}, now with real coefficients. Only the $s$-channel logarithm contributes and, up to order $\order*{l^{J-3}}$, we find 
\begin{equation}
\label{eq:Steinmann Monomial Im}
\operatorname{Im}\Big[(l{+}i\pi)^{j_1}(l{-}\log v)^{j_2}(l{-}\log(1{-}v))^{j_3}\Big]
= j_1\pi\,l^{J-1} {-} j_1\pi\big(j_2\log v {+} j_3\log(1{-}v)\big)l^{J{-}2}\,.
\end{equation}
Summing over $J$ at $L$ loops, permutation symmetry (\autoref{Assumption:Permutation Symmetry}) gives
\begin{subequations}
\begin{equation}
\sum j_1 m_{L|J}=\sum j_2 m_{L|J}=\sum j_3 m_{L|J}=\tfrac{J}{3}\sum m_{L|J}\,,
\end{equation}
\begin{equation}
\sum j_1 j_2\, m_{L|J} = \sum j_1 j_3\, m_{L|J} = \sum j_2 j_3\, m_{L|J}\,.
\end{equation}
\end{subequations}
We now define 
\begin{equation}
m_{L,J} \equiv \tfrac13 \sum_{1\leq J \leq L} m_{L|J}\,,
\end{equation}
which inherits the reality of the individual $m_{L|J}$ and reduces to \autoref{eq:Marginal mLL and mSL Def} once cross terms are absent. Then, at $L$ loops and up to order $\order*{l^{L-3}}$, the imaginary part of \autoref{eq:M4_proto_ansatz_appendix_B} takes the form 
\begin{equation}
\label{eq:Steinmann Im Top Slots}
\hspace{-0.3cm}
\operatorname{Im}\mathcal{M}_4^{(L)}
{=} L\pi\,m_{L,L}\,l^{L-1} 
{+}\pi\Big[(L{-}1)\,m_{L,L{-}1} {-} \!\!\sum_{0\leq J \leq L} j_1 j_2\, m_{L|J}\left(\log v{+}\log(1{-}v)\right)\Big]l^{L-2}\,.
\end{equation}

We now consider the right-hand side of the unitarity equation, a sum over cuts of the amplitude, and match order-by-order in the coupling and logs. Each amplitude inside the cut is a polynomial in the logarithms \autoref{eq:Steinmann Physical Logs} evaluated at its own internal angle, $v_{L} \equiv -t_L/s$ for $\M_{4}(s,t_{L})$ and $v_{R} \equiv -t_R/s$ for $\M_{4}(s,t_{R})^{\ast}$. Its highest power of $l$ comes with no logarithm of the angle, and every factor of $\log v_{L}$ or $\log(1-v_{L})$ is paid for with one power of $l$. Through SLL order, products in which the angle logarithms come from one side of the cut only are the $r=1$ integrals of \autoref{eq:2cut}. Explicit evaluation with no polynomial prefactor gives
\begin{equation}
\mathcal I^{(2,1)}_{\{0\},\{0\}}=\mathcal I^{(2,0)}_{\{0\},\{0\}}\,,
\end{equation}
a number. 
Furthermore, the propagator-correction term $\mathcal J$ of \autoref{eq:Marginal M4 Cut SL 2 I3 Simplified App} depends on $z_{s}$ only. Dependence on the external angle therefore requires an angle logarithm from \emph{each} side of the cut, which costs two powers of $l$ relative to the maximum $l^{L-1}$, so it first appears at $\order*{l^{L-3}}$, i.e., at SSLL order. As a result, the $v$-dependent term in \autoref{eq:Steinmann Im Top Slots} that appears on the left-hand side of the unitarity equation has nothing to match on the right-hand side. Consequently, unitarity sets the corresponding mixed-channel coefficient to zero. This is the Steinmann-like constraint referred to in the main text: through SLL order the cross terms drop out and only the sum over individual channels survives, leaving \autoref{eq:Marginal M4 Ansatz Coefficients} (with real coefficients).

The derivation above treats the coefficients as pure numbers, as in the marginal theory of \autoref{s:Unitarity Flow Equations}. For the EFT amplitudes of \autoref{s:UFEs Irrelevant} and \autoref{s:NLSM}, the coefficients are instead polynomials in $s$, $t$ and $u$. We do not present that case in detail, but similar logic applies there. The key observation is that an angle logarithm on one side of the cut, integrated against a polynomial on the other, yields a polynomial in the external angle. This follows because the polynomial side contains only finitely many partial waves, as explicitly done in \autoref{eq:2cutval}. The argument then goes through with ``angle-independent'' read as ``free of logarithms of the angle,'' with permutation symmetry acting on the coefficient polynomials as well as on the indices $j_i$ (and, for the NLSM of \autoref{s:NLSM}, separately for each flavor structure).

\bibliographystyle{JHEP}
\bibliography{bibliography.bib}

\end{document}